\documentclass[format=acmsmall, review=false, 11pt]{acmart} 
\usepackage{acm-ec-26}

\usepackage{booktabs} 
\startPage{1}

\setcitestyle{acmnumeric}
\usepackage{cleveref}
\usepackage[most]{tcolorbox} 
\usepackage{threeparttable}
\usepackage{tabularx, booktabs} 
  
 \usepackage{pdfpages}
 \usepackage{mathtools}
\usetikzlibrary{positioning}

\usepackage[normalem]{ulem} 
\usepackage{placeins}
\usepackage{threeparttable}
\usepackage{tabularx, booktabs} 
\usepackage{multirow}
\usepackage{color, colortbl}
\definecolor{Gray}{gray}{0.9}

\makeatletter
\newcommand{\thickhline}{%
    \noalign {\ifnum 0=`}\fi \hrule height 1pt
    \futurelet \reserved@a \@xhline
}
\newcolumntype{"}{@{\hskip\tabcolsep\vrule width 1pt\hskip\tabcolsep}}
\makeatother

\tcbset{
    colback=blue!3,
    colframe=blue!60!black,
    coltitle=white,
    colbacktitle=blue!70!black,
    fonttitle=\bfseries
}

\usepackage{macros_pan}
\author{Pan Xu}
\authornote{Email: \texttt{tcs.enthusiast@gmail.com}}
\email{tcs.enthusiast@gmail.com}

\title{Online Stochastic Matching: Balanced Flows and Improved Integral-Rate Bounds}

\begin{abstract}
\normalsize
We study unweighted online stochastic matching with known Poisson
arrival rates. D\"utting, Feldman, and Molina established an equivalent
scheduling model: each online type $j$ of arrival rate $\lam_j$ becomes
a static server with service capacity $\lam_j$, and each offline vertex
$i$ becomes a job with an independent exponential demand of mean one.
Their information-theoretic posterior allocation policy
($\mathsf{PA}$) attains the optimal general-rate competitiveness
$\rho=1-e^{1-e}\approx0.820626$.

We identify two conditions in this model. The \emph{shortfall
condition} bounds, at every time, the expected sum of positive
shortfalls in service rates relative to unfinished jobs' conditional
mean total demands by the expected demand left unserved by the
offline optimum. The \emph{full-capacity condition} requires every
server with an unfinished neighbor to use its entire capacity.
We develop a whole-system analysis of total service and server
activity, showing that the shortfall condition alone suffices
for the optimal general-rate competitiveness $\rho$, while
the two conditions together yield an improved competitiveness
of at least $\rho+0.000867$ for integral arrival rates.

We realize both conditions through completion-only balanced flow
($\mathsf{CBF}$), which computes a routing at initialization and
updates it only after successful matches. With $m$ offline vertices,
$\mathsf{CBF}$ computes at most $m+1$ routings, each in polynomial
time in the real-arithmetic model, thereby achieving both guarantees
efficiently. We also introduce virtual posterior augmentation
($\mathsf{VPA}$), which distributes unused capacity to augment a
simulated execution of $\mathsf{PA}$. It achieves the same
competitiveness guarantees as $\mathsf{CBF}$ for both general and
integral rates, while establishing \emph{instancewise dominance}
over $\mathsf{PA}$ in expected matching size. In contrast,
$\mathsf{PA}$ has worst-case competitiveness exactly $\rho$
even for unit rates.

We further construct unit-rate instances showing that the optimal
integral-rate competitiveness is strictly below $1-e^{-2}$.
Finally, we give a new coupling proof of the offline identity of
D\"utting, Feldman, and Molina, equating the expected offline matching
and scheduling values through optional stopping.
\end{abstract}

\begin{document}

%
%
%
%
%


\pagenumbering{roman}

\maketitle

\setcounter{tocdepth}{1}
\tableofcontents

\clearpage

\pagenumbering{arabic}


\section{Introduction}
\label{sec:introduction}

Online stochastic matching studies irrevocable resource allocation when the distribution of future requests is known. In the classical known independent and identically distributed (KIID) model, a fixed number of requests arrive independently from a known distribution over types. Each request must be matched irrevocably to an available compatible offline vertex or discarded. The objective is to maximize the expected matching size, measured against the expected size of a maximum matching chosen after all requests are known. Feldman et al.~\cite{bib:Feldman} showed that distributional information permits competitiveness exceeding $1-1/e$, initially under integral expected arrival counts. Subsequent work developed algorithms for both general and integral arrival rates~\cite{bib:Manshadi,bib:Haeupler,bib:Jaillet,brubach2020online}.

We study the \emph{unweighted} problem in the known-rate Poisson arrival model. Huang and Shu~\cite{huang2021online} developed a Poissonization approach that transfers competitive guarantees from Poisson arrivals to fixed-length KIID, with an asymptotically vanishing loss for the policies covered by their reduction.\footnote{In fixed-length KIID, exactly $k$ requests arrive independently with known type probabilities $\pi_j$. The corresponding Poisson model has independent type processes of rates $k\pi_j$, so the total number of requests has distribution $\Pois(k)$ and each type has the same expected arrival count as in KIID. Huang and Shu's transfer theorem gives an $O(k^{-1/2})$ loss for policies satisfying their constant-factor approximate monotonicity condition.} They also introduced a natural LP relaxation with subset constraints and a polynomial-time separation algorithm. All exact finite-instance guarantees in this paper are stated for Poisson arrivals.

\xhdr{Model and benchmark.}
Let $G=(I,J,E)$ be a known bipartite graph, with offline vertices $I$ and online types $J$. Write $m=|I|$, $n=|J|$, and
\[
 I_j:=\{i\in I:(i,j)\in E\},\qquad
 J_i:=\{j\in J:(i,j)\in E\},\qquad
 J(A):=\bigcup_{i\in A}J_i\quad\forall A\subseteq I.
\]
Type $j$ generates arrivals according to an independent Poisson process of known rate $\lam_j>0$ on $[0,1]$. The algorithm observes each arrival's type and time. It can match the arrival to one unmatched vertex in $I_j$, and each offline vertex can be matched at most once. Let $\boldsymbol\lambda=(\lam_j)_{j\in J}$ and $\lam(B):=\sum_{j\in B}\lam_j$ for $B\subseteq J$. Write $\mathbf N=(N_j)_{j\in J}$, where $N_j\sim\Pois(\lam_j)$ is the number of type-$j$ arrivals. If $H_G(\mathbf N)$ denotes the maximum matching size in the realized graph, with $N_j$ distinct copies of each type $j$, our offline benchmark is
\begin{equation}
 \nu=\nu(G;\boldsymbol\lambda):=\E[H_G(\mathbf N)].
 \label{eq:intro-benchmark}
\end{equation}
Write $\OPT(G;\boldsymbol\lambda)$ for the maximum expected matching size attainable by an admissible online policy, with unrestricted computation.\footnote{Such a policy exists by finite-horizon dynamic programming over the unmatched set and remaining time.} We omit the rate vector from $\nu(G;\boldsymbol\lambda)$ and $\OPT(G;\boldsymbol\lambda)$ when it is understood.

\emph{General rates} allow arbitrary positive $\lam_j$; \emph{integral rates} require $\lam_j\in\mathbb Z_{>0}$. For analysis, an integral-rate type can be replaced by $\lam_j$ independent unit-rate copies with the same neighborhood. Poisson superposition preserves the arrival law after the copy labels are erased, and the labels can be generated by independent randomization. Thus integral rates reduce to \emph{unit rates}, where $\lam_j=1$ for every $j$.

\xhdr{General-rate optimality and the integral-rate question.}
D\"utting, Feldman, and Molina~\cite{dfm26} established the optimal competitiveness
\begin{equation}
 \rho:=1-e^{1-e}=0.8206259212\ldots
 \label{eq:intro-rho}
\end{equation}
for unweighted Poisson matching. Their posterior allocation policy matches the upper bound of Chierichetti et al.~\cite{icalp25}, which applies even to randomized algorithms with unrestricted computation. D\"utting et al.'s jobwise analysis also gives $\rho$ for offline vertex-weighted matching, where each offline vertex carries a fixed nonnegative weight. For fixed-length KIID, D\"utting et al. obtain the unweighted guarantee up to an additive term vanishing with the number of arrivals~\cite{dfm26}.

\emph{Integral rates leave room for a stronger guarantee.} This case has been studied extensively alongside general rates~\cite{bib:Haeupler,bib:Jaillet,brubach2020online}. Before the result of D\"utting et al., the best known integral-rate guarantee was $0.7341$, due to Xu~\cite{xu2025online}, for offline vertex-weighted matching. The general-rate result raises this integral-rate guarantee to $\rho$. For the unweighted problem studied here, the classical integral-rate upper bound is $1-e^{-2}$, due to Manshadi, Oveis Gharan, and Saberi~\cite{bib:Manshadi}.

\subsection{The exponential scheduling representation}

Our algorithms use the exact correspondence between Poisson matching and exponential scheduling established by D\"utting et al.~\cite{dfm26}. In this representation, $I$ is a set of jobs with mutually independent demands $Z_i\sim\operatorname{Exp}(1)$, and $J$ is a set of static servers. Write $\Z=(Z_i)_{i\in I}$ for the random demand vector. Each server $j$ has service capacity $\lam_j$ and can serve the jobs in $I_j$.

\xhdr{Admissible policies.}
Let $\cF_t$ denote the scheduler's observed history through time $t$, including job completions, past allocations, and internal randomization revealed up to time $t$. The demand of an unfinished job remains hidden. An \emph{admissible policy} may adapt its service decisions to $\cF_t$ but must be nonanticipating: it has no additional information about unfinished demands or future events.

Let $\chi_i(t)$ be the indicator that job $i$ has completed by time $t$, and let $U_t:=\{i\in I:\chi_i(t)=0\}$ be the set of unfinished jobs. A policy specifies nonnegative instantaneous edge rates $S_{ij}(t)$, with job and server rates
\[
 S_i(t):=\sum_{j\in J_i}S_{ij}(t),\qquad
 S_j(t):=\sum_{i\in I_j}S_{ij}(t).
\]

Admissibility further requires that, for every $t\in[0,1]$,\footnote{For readability, instantaneous-rate conditions and differential identities are understood to hold for almost every time, even when we write ``for every $t$''; pathwise statements hold with probability one. We suppress these qualifications throughout. Changing rates at isolated update times does not affect cumulative service.}
\begin{equation}
 S_j(t)\le\lam_j,\quad\forall j\in J,\qquad
 S_i(t)=0,\quad\forall i\in I\setminus U_t.
 \label{eq:intro-admissibility}
\end{equation}
Thus completed jobs receive no further service. Let $\Gamma_i(t)$ denote job $i$'s cumulative service and $\gamma_i(t)$ its expectation:
\[
 \Gamma_i(t):=\int_0^t S_i(u)\,du,\qquad
 \gamma_i(t):=\E[\Gamma_i(t)].
\]
Job $i$ completes once its cumulative service reaches $Z_i$. Rates used to determine event intensities are evaluated just before the event and may be updated immediately afterward.

\xhdr{Online identity.}
Write
\[
 \Gamma(t):=\sum_{i\in I}\Gamma_i(t),\quad S(t):=\sum_{i\in I}S_i(t),\quad \gamma(t):=\E[\Gamma(t)],\quad s(t):=\E[S(t)].
\]
With a slight abuse of notation, we use $\alg$ both for an admissible policy and for its expected number of completed jobs by time $1$. By exponential memorylessness, each unfinished job has completion intensity $S_i(t)$, which gives
\begin{equation}
 \gamma(t)=\E\!\left[\sum_{i\in I}\chi_i(t)\right],
 \qquad \alg=\gamma(1).
 \label{eq:intro-reward}
\end{equation}
Thus expected total service equals the expected number of completions. The online correspondence of D\"utting et al.~\cite{dfm26} transfers this performance to Poisson matching: at a type-$j$ arrival, select an available neighbor $i$ with probability $S_{ij}(t)/\lam_j$, evaluated just before the arrival, and reject with the remaining probability. Simulating matches as completions gives each available vertex matching intensity $S_i(t)$, equal to its scheduling completion intensity. Hence $\alg$ also denotes the expected matching size of the induced online algorithm in the original Poisson matching problem.

\xhdr{Offline identity.}
For a realized demand vector $\z=(z_i)_{i\in I}$, let $V_G(\z)$ be the maximum total service allocable under the demand and server-capacity constraints:
\begin{equation}
\begin{aligned}
 V_G(\z):=\max_{\y\ge\mathbf0}\quad
   &\sum_{(i,j)\in E}y_{ij}\\
 \text{subject to}\quad
   &y_i:=\sum_{j\in J_i}y_{ij}\le z_i &&\forall i\in I,\\
   &y_j:=\sum_{i\in I_j}y_{ij}\le\lam_j &&\forall j\in J.
\end{aligned}
\label{eq:intro-offline-lp}
\end{equation}
The offline identity of D\"utting et al.~\cite{dfm26} states that
\begin{equation}
 \E[H_G(\mathbf N)]=\E[V_G(\Z)]=\nu.
 \label{eq:intro-offline-identity}
\end{equation}
We therefore analyze scheduling policies against $\nu$ and transfer their guarantees to matching. A policy has \emph{competitiveness at least $c$} on a class of instances if $\alg\ge c\nu$ on every instance in that class. For demand and service quantities, uppercase letters denote random variables and lowercase letters their realizations or expectations. We suppress the subscript $G$ when the graph is clear.

\subsection{Shortfall and full-capacity conditions}
\label{subsec:intro-conditions}

For every admissible policy, the residual demands $(Z_i-\Gamma_i(t))_{i\in U_t}$ are mutually independent unit-exponential random variables conditional on $\cF_t$. The demands of completed jobs are known exactly. Thus
\begin{equation}
 \widehat Z_i(t):=\E[Z_i\mid\cF_t]
 =\Gamma_i(t)+1-\chi_i(t),\quad\forall i\in I.
 \label{eq:intro-posterior-mean}
\end{equation}
Write $\widehat{\Z}(t):=(\widehat Z_i(t))_{i\in I}$. We compare each unfinished job's actual service rate with its posterior mean total demand. Define the \emph{positive shortfall set} and \emph{total shortfall} by
\begin{equation}
 D_t:=\{i\in U_t:S_i(t)<\widehat Z_i(t)\},\qquad
 Q(t):=\sum_{i\in D_t}(\widehat Z_i(t)-S_i(t)).
 \label{eq:intro-shortfall}
\end{equation}

\xhdr{Shortfall condition (SC).}
An admissible policy satisfies the shortfall condition if
\begin{equation}
 \E[Q(t)]\le m-\nu\qquad\forall t\in[0,1].
 \tag{\textbf{SC}}\label{eq:intro-shortfall-condition}
\end{equation}
The condition bounds expected aggregate online shortfall by the expected demand left unallocated by the offline optimum. Indeed, writing $z(A):=\sum_{i\in A}z_i$, max-flow/min-cut gives the \emph{offline deficit}
\begin{equation}
 d_G(\z):=\sum_{i\in I}z_i-V_G(\z)
 =\max_{A\subseteq I}\{z(A)-\lam(J(A))\},\qquad
 \E[d_G(\Z)]=m-\nu.
 \label{eq:intro-deficit}
\end{equation}

\xhdr{Full-capacity condition (FC).}
A server is \emph{active} if it has at least one unfinished neighbor. An admissible policy satisfies the full-capacity condition if, for every $t\in[0,1]$,
\begin{equation*}
 S_j(t)=\lam_j,\qquad\forall j\in J(U_t).
 \tag{\textbf{FC}}\label{eq:intro-full-capacity}
\end{equation*}

\subsection{Two limitations of posterior allocation}

Unless otherwise specified, fix before execution a measurable rule selecting an optimal allocation in~\eqref{eq:intro-offline-lp}. Write its random output as $\Y(\Z)=(Y_{ij}(\Z))$, with $Y_i(\Z)=\sum_{j\in J_i}Y_{ij}(\Z)$. Define each job's posterior reference allocation by
\begin{equation}
 P_i(t):=(1-\chi_i(t))\E[Y_i(\Z)\mid\cF_t],
 \quad\forall i\in I.
 \label{eq:intro-posterior}
\end{equation}
The \emph{posterior allocation} policy of D\"utting et al.~\cite{dfm26}, abbreviated $\mathsf{PA}$, sets $S_i(t)=P_i(t)$ for all $i\in I$.

\xhdr{Computational complexity.}
D\"utting et al.~\cite{dfm26} present $\mathsf{PA}$ as an information-theoretic policy. Two features complicate its implementation: its rates generally evolve continuously between completions, and their exact evaluation generally involves integration over $|U_t|$ independent exponential residual demands. Polynomial-time solvability of the offline LP for a fixed demand vector does not imply polynomial-time computability of these posterior integrals. We measure running time in the instance size and the number of arrivals; in the Poisson model, the latter has expectation $\lam(J)$.

\xhdr{No additional gain for integral rates.}
The general-rate guarantee of $\mathsf{PA}$ remains tight even on unit-rate instances.

\begin{lemma}[Integral-rate tightness of posterior allocation; Appendix~\ref{app:pa-tightness}]
\label{lem:pa-integral-tightness}
The competitiveness of $\mathsf{PA}$ on integral-rate instances is exactly $\rho$.
\end{lemma}

Tightness already occurs with one job adjacent to $k$ unit-rate servers (equivalently, one server of capacity $k$). As $k\to\infty$, the offline benchmark $\nu=1-e^{-k}$ approaches $1$, whereas $\mathsf{PA}$ completes the job with probability approaching $\rho$.

These limitations motivate the following question: can a polynomial-time allocation policy attain the optimal general-rate competitiveness $\rho$ and uniformly improve on it for integral rates?

\section{Main Contributions}
\label{sec:contributions}

We develop a whole-system analysis that relates aggregate shortfall
and server activity to competitiveness. It yields a polynomial-time
policy with optimal general-rate competitiveness and a uniform
improvement for integral rates, as well as guarantees for two
posterior-based constructions. We also strengthen the integral-rate
upper bound and give a coupling proof of the offline identity. 

\subsection{Two sufficient conditions for competitiveness}
\label{subsec:contribution-analysis}

The framework identifies two policy-independent sufficient
conditions:~\eqref{eq:intro-shortfall-condition} alone yields the
optimal general-rate guarantee, while adding
\eqref{eq:intro-full-capacity} gives a strict improvement for
integral rates.

\begin{theorem}[General rates; Section~\ref{sec:sc-general}]
\label{thm:sc-general}
Any admissible policy satisfying~\eqref{eq:intro-shortfall-condition}
retains the optimal competitiveness of $\rho$ for general rates.
\end{theorem}

\begin{theorem}[Integral rates; Section~\ref{sec:sc-fc-integral}]
\label{thm:sc-fc-integral}
Any admissible policy satisfying~\eqref{eq:intro-shortfall-condition}
and~\eqref{eq:intro-full-capacity} has competitiveness at least
$\rho+\delta$ for integral rates, where $\delta:=867/10^6=0.000867$.
\end{theorem}

\xhdr{A guarantee from aggregate shortfall.}
Theorem~\ref{thm:sc-general} requires only a bound on expected
aggregate positive shortfall, without prescribing an allocation rule
or a jobwise posterior guarantee. Under integral rates, adding full
utilization of every active server improves the guarantee to
\begin{equation}
 \rho+\delta=0.8214929212\ldots.
 \label{eq:main-improvement}
\end{equation}
These conditions separate the analysis of competitiveness from
the construction of allocation policies.

\begin{lemma}[Posterior allocation; Appendix~\ref{app:pa-shortfall}]
\label{lem:pa-shortfall}
$\mathsf{PA}$ satisfies~\eqref{eq:intro-shortfall-condition}.
\end{lemma}

\xhdr{Relation to posterior allocation.}
Applying Theorem~\ref{thm:sc-general} to the aggregate shortfall
bound in Lemma~\ref{lem:pa-shortfall} recovers the optimal
competitiveness $\rho$ of $\mathsf{PA}$ established by
D\"utting et al.~\cite{dfm26}.
Since $\rho$ remains tight for $\mathsf{PA}$ under integral rates
(Lemma~\ref{lem:pa-integral-tightness}),
Theorem~\ref{thm:sc-fc-integral} identifies a sufficient structural
condition for improving its worst-case competitiveness.

\subsection{Full-capacity policies with improved competitiveness}
\label{subsec:contribution-policies}

We realize both~\eqref{eq:intro-shortfall-condition} and
\eqref{eq:intro-full-capacity} through jobwise posterior dominance
and completion-only balanced flow. A third construction, virtual
posterior augmentation, uses full capacity and dominates the expected
matching size of $\mathsf{PA}$ on every instance.

\subsubsection{Full capacity with jobwise posterior dominance}
\label{subsec:contribution-jobwise}

We introduce a policy class combining full capacity with jobwise
dominance of the posterior reference from~\eqref{eq:intro-posterior}.

\begin{definition}[Full-capacity jobwise posterior dominance]
\label{def:job-class}
Let $\cA_{\mathrm{job}}(\Y)$ be the class of admissible policies that
satisfy~\eqref{eq:intro-full-capacity} and, for every $t\in[0,1]$,
\begin{equation}
 S_i(t)\ge P_i(t)
 =(1-\chi_i(t))\E[Y_i(\Z)\mid\cF_t],
 \qquad\forall i\in I.
 \label{eq:job-dominance}
\end{equation}
The conditional expectation uses the implemented policy's own
history. We write $\cA_{\mathrm{job}}$ when the reference is understood.
\end{definition}

\begin{lemma}[Jobwise posterior dominance; Appendix~\ref{app:jobwise-sc}]
\label{lem:jobwise-sc}
Every policy in $\cA_{\mathrm{job}}$ satisfies
\eqref{eq:intro-shortfall-condition} and~\eqref{eq:intro-full-capacity}.
Consequently, it retains the optimal competitiveness of $\rho$ for
general rates and has competitiveness at least $\rho+\delta$ for
integral rates.
\end{lemma}

Two realizations distribute unused posterior capacity among
unfinished jobs. Recall that $J(U_t)=\bigcup_{i\in U_t}J_i$ is the
set of active servers, and write $U_{j,t}:=I_j\cap U_t$ for the
unfinished neighbors of server $j$. Define the posterior edge
allocations and server totals by
\begin{equation}
 P_{ij}(t):=(1-\chi_i(t))\E[Y_{ij}(\Z)\mid\cF_t],
 \qquad P_j(t):=\sum_{i\in U_{j,t}}P_{ij}(t).
 \label{eq:job-edge-posterior}
\end{equation}
Offline feasibility gives $0\le P_j(t)\le\lam_j$ for all $j\in J$.

\xhdr{Uniform additive redistribution.}
Divide each active server's unused posterior capacity equally
among its unfinished neighbors:
\begin{equation}
 S_{ij}(t)=P_{ij}(t)+\frac{\lam_j-P_j(t)}{|U_{j,t}|},
 \qquad\forall j\in J(U_t),\quad\forall i\in U_{j,t}.
 \label{eq:job-uniform}
\end{equation}

\xhdr{Proportional normalization.}
Allocate each active server's capacity proportionally to its
posterior edge allocations. To ensure that $P_j(t)>0$ for every
$j\in J(U_t)$, choose the offline reference as follows: for each
$i\in I$, select an optimal allocation in~\eqref{eq:intro-offline-lp}
maximizing $y_i$, using a fixed measurable tie-breaking rule,
and average these $m$ optimal allocations.\footnote{An arbitrary
optimal reference can allocate a server's capacity only to completed
jobs, leaving its posterior total zero even when it remains active.
Write $C_i:=\sum_{j\in J_i}\lam_j$. When $Z_i\ge C_i$, maximizing
$y_i$ among optimal allocations assigns every neighboring server's
full capacity to $i$: reallocating this capacity to $i$ cannot reduce
total service. Exponential memorylessness therefore gives
$P_{ij}(t)\ge(\lam_j/m)e^{-C_i}>0$ for every unfinished neighbor $i$
of $j$ under the averaged reference. Thus $P_j(t)>0$ exactly when
$j\in J(U_t)$.}
The resulting allocation rule is
\begin{equation}
 S_{ij}(t)=\frac{\lam_j P_{ij}(t)}{P_j(t)},
 \qquad\forall j\in J(U_t),\quad\forall i\in U_{j,t}.
 \label{eq:job-normalization}
\end{equation}

In both constructions, all other edges receive zero service.
Both rules are admissible, satisfy~\eqref{eq:intro-full-capacity},
and have $S_{ij}(t)\ge P_{ij}(t)$ on every edge, hence
$S_i(t)\ge P_i(t)$ for every job. Thus both belong to
$\cA_{\mathrm{job}}$. They remain information-theoretic because
they require exact posterior evaluations.

\subsubsection{Completion-only balanced flow}
\label{subsec:contribution-cbf}

Our next construction addresses both computational obstacles of
$\mathsf{PA}$ identified in Section~\ref{sec:introduction}: it computes
allocations by deterministic flow optimizations and updates them only
at initialization and upon job completions.

\begin{theorem}[Completion-only balanced flow; Section~\ref{sec:balanced-flow}]
\label{thm:main-balanced-flow}
There is an admissible completion-only balanced flow policy, denoted
by $\mathsf{CBF}$, satisfying~\eqref{eq:intro-shortfall-condition}
and~\eqref{eq:intro-full-capacity}.
It retains the optimal competitiveness of $\rho$ for general rates
and has competitiveness at least $\rho+\delta$ for integral rates.
\end{theorem}

\xhdr{Finite updates, polynomial computation, and uniqueness.}
$\mathsf{CBF}$ answers the motivating question of
Section~\ref{sec:introduction} with three implementation guarantees.
\begin{enumerate}
 \item \textbf{At most $m+1$ allocations are computed.}
 The policy solves its balanced-flow program at initialization and
 at most once after each completion.
 \item \textbf{Each update uses polynomially many flow computations.}
 A balanced-flow program is solved by $O(m^2)$ max-flow/min-cut
 computations on networks of polynomial size in $G$.
 No posterior integration is required.
 \item \textbf{The optimal job-rate vector is unique.}
 The edge routing need not be unique; a fixed deterministic rule
 selects one optimal routing.
\end{enumerate}

\subsubsection{Virtual posterior augmentation}
\label{subsec:contribution-vpa}

To obtain an instancewise guarantee, we augment a virtual execution
of $\mathsf{PA}$ with additional physical service.

\begin{theorem}[Instancewise posterior dominance; Section~\ref{sec:virtual-posterior}]
\label{thm:main-virtual}
There is an admissible virtual posterior augmentation policy,
denoted by $\mathsf{VPA}$, that satisfies~\eqref{eq:intro-full-capacity}
and has expected matching size at least that of $\mathsf{PA}$ on
every instance. It retains the optimal competitiveness of $\rho$
for general rates and has competitiveness at least $\rho+\delta$
for integral rates.
\end{theorem}

\xhdr{Instancewise versus worst-case guarantees.}
We couple the physical $\mathsf{VPA}$ process ($\mathrm{ph}$) and
the virtual $\mathsf{PA}$ process ($\mathrm v$) on a common demand
vector so that
\begin{equation}
 \Gamma_i^{\mathrm{ph}}(t)\ge\Gamma_i^{\mathrm v}(t),\qquad
 \chi_i^{\mathrm{ph}}(t)\ge\chi_i^{\mathrm v}(t)
 \quad\forall i\in I,\quad\forall t\in[0,1].
 \label{eq:main-virtual-dominance}
\end{equation}
This jobwise completion dominance gives an instancewise comparison
with $\mathsf{PA}$; our guarantees for $\mathsf{CBF}$ and
$\cA_{\mathrm{job}}$ concern worst-case competitiveness.
The two-job, four-server counterexample in
Appendix~\ref{app:vpa-sc-counterexample} shows that an admissible
$\mathsf{VPA}$ top-up rule can violate~\eqref{eq:intro-shortfall-condition},
placing the resulting policy outside $\cA_{\mathrm{job}}(\Y)$ for
every optimal reference $\Y$.
Its integral-rate analysis transfers the virtual process's aggregate
comparisons to the physical process, extending the whole-system
framework to these realizations.
Like $\mathsf{PA}$, $\mathsf{VPA}$ remains information-theoretic.
Table~\ref{tab:main-algorithms} summarizes the guarantees.


\begin{table}[h!]
\centering
\caption{Competitiveness and computation for unweighted matching on
arbitrary bipartite graphs, where $\rho=1-e^{1-e}\approx0.8206259212$
and $\delta=0.000867$. The general-rate guarantee is optimal. 
$\mathsf{VPA}$ additionally dominates the expected matching size of
$\mathsf{PA}$ on every instance.}
\label{tab:main-algorithms}
\small
\setlength{\tabcolsep}{5pt}
\renewcommand{\arraystretch}{1.12}
\begin{tabular}{@{}lccccc@{}}
\toprule
Policy or class & \eqref{eq:intro-shortfall-condition} & \eqref{eq:intro-full-capacity} & General rates & Integral rates & Computation\\
\midrule
$\mathsf{PA}$~\cite{dfm26} & Yes & Not always & $\rho$ & $\rho$ (tight) & Information-theoretic\\
$\cA_{\mathrm{job}}$ & Yes & Yes & $\rho$ & $\rho+\delta$ & Information-theoretic\\
$\mathsf{CBF}$ & Yes & Yes & $\rho$ & $\rho+\delta$ & Polynomial time\\
$\mathsf{VPA}$ & Not always & Yes & $\rho$ & $\rho+\delta$ & Information-theoretic\\
\bottomrule
\end{tabular}
\end{table}
\FloatBarrier

\xhdr{Interpreting the results in Table~\ref{tab:main-algorithms}.}
\begin{enumerate}
 \item \textbf{Scope of the displayed bounds.}
 All bounds in the table concern unweighted matching. The guarantees
 for $\cA_{\mathrm{job}}$ and $\mathsf{CBF}$ under both general and
 integral rates, and the improvement to $\rho+\delta$ for
 $\mathsf{VPA}$, follow from our whole-system analysis of aggregate
 service, shortfall, and server activity.

 \item \textbf{Vertex-weighted posterior allocation.}
 For offline vertex-weighted matching, $\mathsf{PA}$ attains $\rho$
 by choosing a weighted-optimal reference and summing the jobwise
 guarantees of D\"utting et al.~\cite{dfm26} with the nonnegative
 vertex weights. Its general-rate optimality and integral-rate
 tightness carry over because unweighted instances are included.

 \item \textbf{Vertex-weighted virtual augmentation.}
 With weighted $\mathsf{PA}$ as the virtual execution, summing the
 completion inequalities in~\eqref{eq:main-virtual-dominance} with
 nonnegative vertex weights shows that $\mathsf{VPA}$ also attains
 $\rho$ for offline vertex-weighted matching under general
 rates.\footnote{The same general-rate vertex-weighted guarantee holds for a weighted
 version of $\cA_{\mathrm{job}}$: choose a weighted-optimal reference
 and apply the jobwise argument of~\cite{dfm26}, which remains valid
 under $S_i(t)\ge P_i(t)$. Uniform additive redistribution provides
 an admissible realization.}
\end{enumerate}

\subsection{A stricter upper bound for integral rates}
\label{subsec:contribution-hardness}

We strengthen the classical upper bound $1-e^{-2}$ of Manshadi et
al.~\cite{bib:Manshadi}, even when all arrival rates are one.
Recall that $\OPT(G)$ is the maximum expected matching size
attainable by an admissible online policy, and $\nu(G)$ is the
expected offline optimum.

\begin{theorem}[Integral-rate hardness; Section~\ref{sec:integral-hardness}]
\label{thm:main-integral-hardness}
There exists a sequence of unit-rate instances $G_\ell$ such that
\begin{equation}
 \limsup_{\ell\to\infty}
 \frac{\OPT(G_\ell)}{\nu(G_\ell)}
 <1-e^{-2}-e^{-421}.
 \label{eq:main-hardness}
\end{equation}
Thus no online algorithm, even with unrestricted computation, can
achieve competitiveness $1-e^{-2}-e^{-421}$ for integral rates.
\end{theorem}

The improvement is numerically small, but it rules out $1-e^{-2}$
as the optimal integral-rate competitiveness. Our construction uses
private arrival types for individual jobs, local types for individual
groups, and universal types for all jobs. Once every job in a group
is matched, later local arrivals are wasted even while other groups
remain nonempty. This loss persists under the optimal online policy,
although the expected fraction of jobs matched by the offline
optimum approaches one. The optimal integral-rate competitiveness
therefore lies in $
 [\,\rho+\delta,\ 1-e^{-2}-e^{-421}\,)$.
 
The numerical certificates for
Theorems~\ref{thm:sc-fc-integral} and~\ref{thm:main-integral-hardness},
along with the source code and reproduction instructions, are publicly
available in our
\href{https://drive.google.com/drive/folders/1lTPguQHi6Gzo208wU8UFvhG-cvEC__cU?usp=sharing}{\textcolor{blue}{\textbf{online repository}}}.

\subsection{A coupling proof of the offline identity}
\label{subsec:contribution-offline}

We give a coupling proof of~\eqref{eq:intro-offline-identity} based
on Doob's optional stopping theorem. The idea is to represent the
scheduling value $V_G(\Z)$ as elapsed time and the matching value
$H_G(\mathbf N)$ as arrival count in a single Poisson exploration.

\begin{theorem}[Poisson stopping-time representation; Appendix~\ref{sec:oi}]
\label{thm:main-offline-identity}
There exist a unit-rate Poisson process $\mathcal N$ and a stopping
time $T\in[0,\lam(J)]$ for its natural filtration such that
\begin{equation}
 T\overset{d}{=}V_G(\Z),\qquad
 \mathcal N(T)\overset{d}{=}H_G(\mathbf N),
 \label{eq:main-offline-coupling}
\end{equation}
where $\overset{d}{=}$ denotes equality in distribution.
\end{theorem}

Since $\mathcal N(s)-s$ is a martingale and $T$ is bounded, optional
stopping gives
\[
 \E[H_G(\mathbf N)]
 =\E[\mathcal N(T)]
 =\E[T]
 =\E[V_G(\Z)].
\]

\xhdr{Relation to D\"utting et al.}
D\"utting et al.~\cite{dfm26} derive the identity through supermodular
deficiency functions and comparisons along nested chains.\footnote{Our
construction treats the unweighted case; D\"utting et al.'s offline
identity extends to nonnegative edge weights.}
The main combinatorial step in our proof is to show that the arrival
count at termination has the matching optimum's distribution;
Appendix~\ref{sec:oi} establishes this through a finite correspondence.

\section{Overview of the Whole-System Analysis}
\label{sec:main-techniques}

Our whole-system analysis tracks total service and server activity
through a scalar comparison surplus. The shortfall condition
\eqref{eq:intro-shortfall-condition} makes the surplus nondecreasing,
giving the general-rate guarantee. For integral rates,
\eqref{eq:intro-full-capacity} converts persistent server activity
into an improvement. The same framework also applies to
$\mathsf{VPA}$ through a surplus constructed from its virtual
execution. Our whole-system perspective is motivated by the whole-match
analysis of Top Half Sampling due to Huang, Shu, and
Yan~\cite{huang2022power}, which controls the expected total matching
value through a differential inequality. Appendix~\ref{app:related-work} discusses this connection and other
related KIID results.

\subsection{From aggregate shortfall to a monotone surplus}
\label{subsec:tech-shortfall}

We aggregate the exponential-demand comparison potential of
D\"utting et al.~\cite{dfm26} to analyze total shortfall.

\xhdr{Comparison potential.}
Consider an unfinished job with cumulative service $g$ at time $t$.
As a hypothetical continuation, serve it at a rate equal to its
posterior mean total demand until completion, without imposing
server-capacity constraints. Along the trajectory without completion,
the additional service available by time $1$ is
$(g+1)(e^{1-t}-1)$.\footnote{Along this trajectory, cumulative
service $x(u)$ satisfies $dx(u)/du=1+x(u)$ with $x(t)=g$,
yielding $x(u)=(g+1)e^{u-t}-1$.}
Exponential memorylessness gives the completion probability
$q(t,g)$ below. For $t\in[0,1]$ and $g\ge0$, define
\begin{equation}
 \omega(t):=e^{1-t},\qquad
 q(t,g):=1-e^{-(g+1)(\omega(t)-1)},\qquad
 w(t,g):=\omega(t)(1-q(t,g)).
 \label{eq:ws-functions}
\end{equation}
Write $q_0(t):=q(t,0)$ and $w_0(t):=w(t,0)$.
For unit-exponential residual demand, $q(t,g)$ is also the expected
additional service under this continuation. The auxiliary weight
$w(t,g)$ will relate a job's service shortfall to potential loss.

\xhdr{Aggregate potential and surplus.}
We combine the service already received with the expected additional
service under the comparison continuation. Define the resulting
random potential $\Phi(t)$ and the surplus $v(t)$ by
\begingroup
\allowdisplaybreaks
\begin{align}
 \Phi(t)&:=\sum_{i\in I}
   \bigl[\Gamma_i(t)+(1-\chi_i(t))q(t,\Gamma_i(t))\bigr],\nonumber\\
 v(t)&:=\E[\Phi(t)]-q_0(t)(m-\nu)-\rho\nu.
 \label{eq:ws-surplus}
\end{align}
\endgroup
Thus $\Phi(t)$ is the expected total service by time $1$, conditional
on $\cF_t$, if every unfinished job follows this hypothetical
continuation. In particular, $\Phi(0)=m\rho$ and $\Phi(1)=\Gamma(1)$.

The surplus accounts for the loss permitted by
\eqref{eq:intro-shortfall-condition}. As we prove in
Section~\ref{sec:sc-general}, this condition bounds the rate at
which $\E[\Phi(t)]$ can decrease by $w_0(t)(m-\nu)$.
Deducting this allowed loss from the initial value $m\rho$, using
$\frac{dq_0}{dt}=-w_0(t)$, gives the baseline
$\rho\nu+q_0(t)(m-\nu)$; $v(t)$ measures the excess over this baseline.
In particular, $v(0)=0$ and $v(1)=\alg-\rho\nu$.

The bound $0\le w(t,g)\le w_0(t)$ ensures that each unit of
positive shortfall contributes at most $w_0(t)$ to the expected
potential loss. Consequently,
\begin{equation}
 \frac{dv(t)}{dt}
 \ge w_0(t)\bigl(m-\nu-\E[Q(t)]\bigr)\ge0.
 \label{eq:tech-shortfall-drift}
\end{equation}
The final inequality uses~\eqref{eq:intro-shortfall-condition},
so the nondecreasing surplus proves competitiveness $\rho$.
The analysis in~\cite{dfm26} compares jobs separately; our bound
controls their total positive shortfall and permits individual
rates below their posterior reference allocations.

\subsection{From stability to additional server activity}
\label{subsec:tech-activity}

The general-rate argument gives $v(1)\ge0$; the integral-rate
improvement requires $v(1)\ge\delta\nu$.
Integral-rate servers can be split into unit-rate copies for analysis,
so we consider a unit-rate instance. Each active server contributes
one unit of service rate under
\eqref{eq:intro-full-capacity}, so
\begin{equation}
 \frac{d\gamma(t)}{dt}=s(t)
 =\sum_{j\in J}\Pr[I_j\cap U_t\ne\varnothing].
 \label{eq:ws-activity-identity}
\end{equation}
Since $\gamma(1)=\alg$, persistent activity increases expected
completions. We show that a small terminal surplus would leave
enough demand unfinished to force more service than the stability
bound allows.

\xhdr{What a small surplus implies.}
The comparison continuation from Section~\ref{subsec:tech-shortfall},
started at time zero without completion, receives cumulative service
$a(t)$ below. Define
\begin{equation}
 a(t):=e^t-1,\qquad u(t):=1-e^{-a(t)},\qquad
 \eta(t):=e^{e-e^t}.
 \label{eq:ws-stability-functions}
\end{equation}
Here $u(t)=\Pr[Z_i\le a(t)]$ is the probability that a demand fits
within this comparison budget. The factor $\eta(t)$ converts surplus
into the following bounds from Lemma~\ref{lem:ws-sc-stability}:
\begin{equation}
 \gamma(t)\le u(t)\nu+\eta(t)v(t),\qquad
 \sum_{i\in I}\Pr[\chi_i(t)=1,\ Z_i>a(t)]\le\eta(t)v(t).
 \label{eq:ws-stability}
\end{equation}
If $v(1)$ is small relative to $\nu$, monotonicity keeps $v(t)$ small
throughout the horizon. The first bound then limits accumulated
service to $u(t)\nu$ plus a small excess. The second bounds the
expected number of completed jobs with demands above $a(t)$:
completing such a job requires
progress beyond the comparison trajectory. Thus a demand above
$a(t)$ certifies that its job is unfinished, except for a controlled
number of early completions in expectation.

\xhdr{Witnesses for unfinished demand.}
For each server $j$, select a small random subset
$\mathcal W_j\subseteq I_j$, independent of the demands and the
policy's internal randomization. A witness of size $r$ contains
a demand above $a(t)$ with probability $1-u(t)^r$. Such a job keeps
the server active unless it has already completed.

The difficulty is that one early completion could be counted against
many servers. We control this overlap through an auxiliary optimal
offline allocation. For a parameter $c\ge0$, bound each job's
selection probability at a server by $c$ times its expected offline
edge allocation. A job's total expected offline allocation is at
most $\E[Z_i]=1$, so its selection probabilities across all servers
sum to at most $c$. The second bound in~\eqref{eq:ws-stability}
therefore limits the total loss from early completions to
$c\eta(t)v(t)$, giving
\begin{equation}
 \frac{d\gamma(t)}{dt}
 \ge\sum_{j\in J}\E[1-u(t)^{|\mathcal W_j|}]
       -c\eta(t)v(t).
 \label{eq:tech-witness-activity}
\end{equation}
This argument uses independent demands without requiring independent
completion events or disjoint neighborhoods.

Unit capacity restricts how concentrated the offline allocations can
be, which guarantees sufficiently large witnesses under these
selection bounds. For example, a unit-rate server can allocate at
most $\E[\min\{1,Z_i\}]=1-e^{-1}$ expected offline service to one
job. A server with expected load close to one must therefore distribute
its expected allocation across several jobs.
Section~\ref{subsec:ws-witnesses} turns these
restrictions into explicit witness sizes.

\xhdr{Forcing a positive surplus.}
Integrating~\eqref{eq:tech-witness-activity} gives a lower bound on
$\gamma(T)$, whereas~\eqref{eq:ws-stability} gives the upper bound
$u(T)\nu+\eta(T)v(T)$. We choose the witnesses and $c$ over time so
that, at a suitable $T<1$, these bounds are incompatible with too
small a surplus.

Near time zero, we sharpen the comparison by bounding $v(t)$ through
service already delivered. Each unit-rate server has supplied at
most $t$ units by time $t$; an auxiliary offline optimum with balanced
server loads gives an explicit service bound under these truncated
capacities. Section~\ref{sec:sc-fc-integral} then reduces the
integrated comparison to a scalar inequality for
each server's expected offline load. A uniform positive margin in
that inequality sums to a gain proportional to $\nu$, since the
expected loads sum to $\nu$. Witnesses of at most four jobs, a
piecewise choice of $c$, and a finite certificate yield
$v(1)\ge\delta\nu$.
Theorem~\ref{thm:ws-activity} isolates the properties needed for this
argument:~\eqref{eq:intro-full-capacity} and a nondecreasing surplus
with the required endpoints and aggregate bounds. We next construct
such a surplus for $\mathsf{VPA}$.

\subsection{Virtual dominance and a transferable surplus}
\label{subsec:tech-virtual}

\xhdr{An instancewise benchmark.}
$\mathsf{VPA}$ preserves virtual $\mathsf{PA}$ rates on physically
unfinished jobs and distributes each active server's spare capacity
among them. On the same demands, every job completes no later
physically than virtually. The simulator reports each completion
to the virtual controller only when virtual service reaches the
revealed demand, preserving the law of $\mathsf{PA}$. Thus
$\mathsf{VPA}$ satisfies~\eqref{eq:intro-full-capacity} and achieves
at least $\mathsf{PA}$'s expected number of completions on each instance.

\xhdr{The completion lead.}
The physical process may violate
\eqref{eq:intro-shortfall-condition}, so we construct its comparison
surplus from the virtual execution. The correction must account
for both extra physical service and physical completions with demand
above $a(t)$. Both are controlled by the \emph{completion lead}: the number
of jobs completed physically but not virtually.
By~\eqref{eq:intro-reward}, its expectation equals
$\gamma^{\mathrm{ph}}(t)-\gamma^{\mathrm v}(t)$, the extra expected
service delivered physically.

Virtual cumulative service at time $t$ is at most $a(t)=e^t-1$
per job.\footnote{Posterior allocation serves each unfinished job
$i$ at rate at most
$\E[Z_i\mid\cF_t^{\mathrm v}]=1+\Gamma_i^{\mathrm v}(t)$.
Since $\Gamma_i^{\mathrm v}(0)=0$, Gronwall's inequality gives
$\Gamma_i^{\mathrm v}(t)\le e^t-1$.}
Thus a physically completed job with demand above $a(t)$ remains
virtually unfinished and contributes to the lead; jobs with smaller
demands may contribute as well. The expected lead therefore also
bounds the completion term in~\eqref{eq:ws-stability}.

\xhdr{Transferring the surplus.}
The service bound in~\eqref{eq:ws-stability} multiplies the surplus
by $\eta(t)$. We therefore add the expected lead divided by $\eta(t)$
to the virtual surplus $v^{\mathrm v}(t)$, obtaining the physical
comparison surplus~\eqref{eq:vpa-surplus}:
\[
 v^{\mathrm{ph}}(t)=v^{\mathrm v}(t)
   +\frac{\gamma^{\mathrm{ph}}(t)-\gamma^{\mathrm v}(t)}{\eta(t)}.
\]
The same correction covers the completion bound because
$v^{\mathrm v}(t)\ge0$.

A job leaves the lead when its virtual copy also completes.
To show that the discounted expected lead is nondecreasing, compare
expected service rates. Physical rates dominate on physically unfinished
jobs, so the expected lead can decrease only through virtual service
to jobs already completed physically. Each such rate is at most
$e^t$, bounding the rate of decrease by $e^t$ times the expected lead.
Since $d\eta(t)/dt=-e^t\eta(t)$, dividing the expected lead by
$\eta(t)$ makes the correction nondecreasing.

Both terms of the resulting surplus are nondecreasing and start at
zero. Since $\eta(1)=1$, their sum ends at
$\alg_{\mathsf{VPA}}-\rho\nu$; it also satisfies the stability and
early-service bounds. Section~\ref{subsec:vpa-gap} verifies these
properties. Together with~\eqref{eq:intro-full-capacity}, they let
Theorem~\ref{thm:ws-activity} give the integral-rate improvement
without a physical shortfall bound.

\section{General Rates: The Shortfall Condition}
\label{sec:sc-general}

Using the comparison functions and surplus introduced in
Section~\ref{subsec:tech-shortfall}, we prove
Theorem~\ref{thm:sc-general} by showing that the surplus is
nondecreasing under~\eqref{eq:intro-shortfall-condition}.

\begin{proof}[Proof of Theorem~\ref{thm:sc-general}]
Fix an admissible policy satisfying~\eqref{eq:intro-shortfall-condition}.
Differentiating~\eqref{eq:ws-functions} gives
\begin{equation}
 \frac{\partial q}{\partial t}=-(g+1)w,\qquad
 1+\frac{\partial q}{\partial g}-q=w,\qquad
 \frac{dq_0}{dt}=-w_0,
 \label{eq:ws-potential-identities}
\end{equation}
and $0\le w(t,g)\le w_0(t)$.
To control the weighted shortfall in the potential drift, observe
that any $\cF_t$-measurable weights $0\le W_i(t)\le w_0(t)$ satisfy
\[
 \sum_{i\in U_t}W_i(t)(S_i(t)-\widehat Z_i(t))
 \ge\sum_{i\in D_t}W_i(t)(S_i(t)-\widehat Z_i(t))
 \ge-w_0(t)Q(t).
\]
Taking expectations and applying~\eqref{eq:intro-shortfall-condition}
gives
\begin{equation}
 \E\!\left[\sum_{i\in U_t}W_i(t)
 (S_i(t)-\widehat Z_i(t))\right]+w_0(t)(m-\nu)\ge0.
 \label{eq:ws-weight-bounds}
\end{equation}

Consider the contribution of an unfinished job $i$ to $\Phi(t)$.
Between completions, its continuous evolution contributes a drift
of $S_i(t)(1+\partial q/\partial g)+\partial q/\partial t$,
with $q$ and its derivatives evaluated at $(t,\Gamma_i(t))$.
Upon completion, $\chi_i$ changes from zero to one, causing
a downward jump of magnitude $q(t,\Gamma_i(t))$ in the potential.
Since job $i$ completes at conditional intensity $S_i(t)$,
this jump contributes an expected drift of
$-S_i(t)q(t,\Gamma_i(t))$.
Combining the continuous evolution and the jump contribution,
\eqref{eq:ws-potential-identities} gives the conditional expected drift
\[
 S_i(t)\left(1+\frac{\partial q}{\partial g}-q\right)
 +\frac{\partial q}{\partial t}
 =w(t,\Gamma_i(t))(S_i(t)-\widehat Z_i(t)),
\]
where we use $\widehat Z_i(t)=1+\Gamma_i(t)$ for $i\in U_t$.

Completed jobs contribute no further drift. Summing over unfinished
jobs, taking expectations, and differentiating the correction in
\eqref{eq:ws-surplus} gives
\begin{equation}
 \frac{dv(t)}{dt}
 =w_0(t)(m-\nu)+
 \E\!\left[\sum_{i\in U_t}w(t,\Gamma_i(t))
 (S_i(t)-\widehat Z_i(t))\right]\ge0,
 \label{eq:ws-surplus-derivative}
\end{equation}
where the inequality follows from~\eqref{eq:ws-weight-bounds}
with $W_i(t)=w(t,\Gamma_i(t))$.
Bounded service rates and completion intensities ensure that
$v(t)$ is absolutely continuous. Thus $v(t)$ is nondecreasing,
which gives $\alg-\rho\nu=v(1)\ge v(0)=0$.
\end{proof}

\xhdr{Recovering the posterior-allocation guarantee.}
Since $\mathsf{PA}$ satisfies~\eqref{eq:intro-shortfall-condition}
by Lemma~\ref{lem:pa-shortfall}, Theorem~\ref{thm:sc-general}
recovers its optimal competitiveness $\rho$~\cite{dfm26}
through a whole-system analysis.

\section{Integral Rates: Full Capacity and Server Activity}
\label{sec:sc-fc-integral}

We prove Theorem~\ref{thm:sc-fc-integral} using the activity identity
\eqref{eq:ws-activity-identity} and the comparison functions introduced
in Section~\ref{subsec:tech-activity}. We first work with unit rates;
the final step extends the result to integral rates.

\subsection{Aggregate stability from shortfall}
\label{subsec:ws-shortfall-stability}

The stability bounds in~\eqref{eq:ws-stability} quantify what a small
surplus permits. We also need an upper bound on the surplus in terms
of service already delivered. Write $k(t):=\rho-q_0(t)$ for the
decrease in the zero-service comparison value by time $t$.

\begin{lemma}[Aggregate stability; Appendix~\ref{app:proof-ws-stability}]
\label{lem:ws-sc-stability}
For every admissible policy satisfying~\eqref{eq:intro-shortfall-condition},
the surplus~\eqref{eq:ws-surplus} satisfies the two stability bounds
in~\eqref{eq:ws-stability} and
\begin{equation}
 v(t)\le w_0(t)\gamma(t)-k(t)\nu,
 \label{eq:ws-early-service}
\end{equation}
for every $t\in[0,1]$. These bounds hold for general rates.
\end{lemma}

The two stability bounds control accumulated service and early
completions through the same surplus. The additional
bound~\eqref{eq:ws-early-service} is useful near time zero, when
little service has been delivered: it will sharpen the loss term
in the activity integral.

\subsection{A whole-system activity theorem}
\label{subsec:ws-common-theorem}

The remaining argument uses~\eqref{eq:intro-full-capacity} and the
aggregate comparisons above. We state it for any surplus satisfying
these comparisons, so it also applies to the different surplus used
for $\mathsf{VPA}$ in Section~\ref{sec:virtual-posterior}.

\begin{theorem}[Whole-system activity theorem]
\label{thm:ws-activity}
Consider an admissible policy satisfying~\eqref{eq:intro-full-capacity}
on a unit-rate instance with $\nu>0$. Suppose a nondecreasing function
$v:[0,1]\to\mathbb R$ satisfies $v(0)=0$,
$v(1)=\alg-\rho\nu$, and~\eqref{eq:ws-stability} for every
$t\in[0,1]$. If~\eqref{eq:ws-early-service} also holds for
$0\le t\le t_0:=0.033037$, then
\[
 \alg\ge(\rho+0.00086704118)\nu>(\rho+\delta)\nu.
\]
\end{theorem}

We use one auxiliary optimal offline allocation for two purposes:
its server loads bound early service, and its edge allocations
determine witness selection probabilities. Choose an optimal allocation
$\Y^{\mathrm b}(\Z)$ minimizing $\sum_{j\in J}B_j^2$, where
$B_j:=\sum_{i\in I_j}Y^{\mathrm b}_{ij}(\Z)$ is the load of server $j$.
Use a fixed measurable rule to select its edge routing. Write
\[
 p_{ij}:=\E[Y^{\mathrm b}_{ij}(\Z)],\qquad
 p_j:=\sum_{i\in I_j}p_{ij},\qquad
 p_i:=\sum_{j\in J_i}p_{ij}.
\]
Offline feasibility and optimality give $\sum_{j\in J}p_j=\nu$,
$0\le p_j\le1$, and $0\le p_i\le1$.
This auxiliary allocation need not coincide with the policy's
posterior reference. Its balanced server loads give the following
upper bound on service accumulated by time $t$.

\begin{lemma}[Truncating balanced server loads;
Appendix~\ref{app:proof-ws-truncation}]
\label{lem:ws-capacity-truncation}
For every demand realization and $t\in[0,1]$, reducing every server's
capacity to $t$ gives an offline optimum of value
$\sum_{j\in J}\min\{t,B_j\}$. Consequently, every admissible policy
on the unit-rate instance satisfies
\begin{equation}
 \gamma(t)\le\sum_{j\in J}\min\{t,p_j\}.
 \label{eq:ws-capacity-profile}
\end{equation}
\end{lemma}

Thus the expected load profile $(p_j)_{j\in J}$ bounds the service
of every admissible policy. Combining~\eqref{eq:ws-capacity-profile}
with~\eqref{eq:ws-early-service} bounds the surplus near time zero
without using its eventual value.

\subsection{Witnesses for server activity}
\label{subsec:ws-witnesses}

We now construct the witnesses described in
Section~\ref{subsec:tech-activity}. Write
$d_i(t):=\Pr[\chi_i(t)=1,\ Z_i>a(t)]$ for the probability that job
$i$ has completed despite exceeding the comparison budget.
To obtain a large witness while respecting the selection bounds,
we use the following restriction on how much offline work can be
concentrated on a few neighbors.
For any subset $A\subseteq I_j$ of size $\ell$, offline feasibility
gives $\sum_{i\in A}p_{ij}\le b_\ell$, where
$b_\ell:=\E[\min\{1,Z_1+\cdots+Z_\ell\}]$. In particular,
\[
 b_0=0,\qquad b_1=1-e^{-1},\qquad
 b_2=2-3e^{-1},\qquad b_3=3-\frac{11}{2}e^{-1}.
\]
To describe the expected witness size guaranteed by
Lemma~\ref{lem:ws-witness}, define, for a selection multiplier
$c\ge0$ and expected server load $p\in[0,1]$,
\begin{equation}
 \kappa(p,c):=\min_{\ell\in\{0,1,2,3\}}
                 \{\ell+c(p-b_\ell)_+\}.
 \label{eq:ws-witness-size}
\end{equation}
An integer witness size $r$ detects a demand above $a(t)$ with
probability $1-u(t)^r$. To handle noninteger expected sizes,
let $\ell_t$ be the piecewise-linear interpolation of
$\ell_t(0)=0$ and $\ell_t(r)=1-u(t)^r$ at positive integers $r$.
This function is nondecreasing and concave.

\begin{lemma}[Witness activity bound;
Appendix~\ref{app:proof-ws-witness}]
\label{lem:ws-witness}
Fix $c\ge0$ such that $\kappa(p,c)<4$ for every $p\in[0,1]$.
For each server $j$, there is a random subset
$\mathcal W_j\subseteq I_j$, independent of the demands and the
policy's internal randomization, whose size belongs to
$\{\lfloor\kappa(p_j,c)\rfloor,\lceil\kappa(p_j,c)\rceil\}$ and satisfies
\[
 \E[|\mathcal W_j|]=\kappa(p_j,c),\qquad
 \Pr[i\in\mathcal W_j]\le cp_{ij}\quad\forall i\in I_j.
\]
Under the hypotheses of Theorem~\ref{thm:ws-activity},
\begin{equation}
 s(t)\ge\sum_{j\in J}\ell_t(\kappa(p_j,c))-c\eta(t)v(t),
 \qquad\forall t\in[0,1].
 \label{eq:ws-witness-activity}
\end{equation}
\end{lemma}

The first term in~\eqref{eq:ws-witness-activity} is the expected number
of servers whose witnesses contain a job with demand above $a(t)$.
The loss term accounts for such jobs having already completed.
Although a job may belong to many witnesses, its total inclusion
weight is at most $cp_i\le c$, so the aggregate completion bound
in~\eqref{eq:ws-stability} controls this loss even with overlapping
neighborhoods. Increasing $c$ can enlarge the witnesses, but also
increases the loss coefficient. The integration step chooses $c$
over time to balance these effects.

\subsection{Integration and the integral-rate conclusion}
\label{subsec:ws-certificate}

We now compare the accumulated activity lower bound with the
service upper bound in~\eqref{eq:ws-stability}. The early-service
estimate~\eqref{eq:ws-early-service} controls the initial loss term;
monotonicity of $v$ controls the rest.

\begin{proof}[Proof of Theorem~\ref{thm:ws-activity}]
Set $T=0.768731$ and use the piecewise-constant coefficient $c(t)$
on the five intervals specified in Appendix~\ref{app:ws-certificate}.
It satisfies $\kappa(p,c(t))<4$ for every $p\in[0,1]$ and
$t\in[0,T]$. Write $r(t):=c(t)\eta(t)$ for the coefficient of
the surplus loss in~\eqref{eq:ws-witness-activity}.
For $t\le t_0$, combining~\eqref{eq:ws-early-service} with
\eqref{eq:ws-capacity-profile} gives
\[
 v(t)\le\sum_{j\in J}
       [w_0(t)\min\{t,p_j\}-k(t)p_j].
\]
For $t_0\le t\le T$, use $v(t)\le v(T)$.
Let $f(p)$ be the integrated witness contribution for load $p$
after subtracting the early-time correction, and let $d_\star$
collect the coefficients of $v(T)$:
\begingroup
\allowdisplaybreaks
\begin{align}
 f(p)&:=\int_0^T\ell_t(\kappa(p,c(t)))\,dt
       -\int_0^{t_0}r(t)[w_0(t)\min\{t,p\}-k(t)p]\,dt,
       \label{eq:ws-scalar-f}\\
 d_\star&:=\eta(T)+\int_{t_0}^T r(t)\,dt.
       \label{eq:ws-scalar-denominator}
\end{align}
\endgroup
Integrating~\eqref{eq:ws-witness-activity} then yields
\[
 \gamma(T)\ge\sum_{j\in J}f(p_j)
              -v(T)\int_{t_0}^T r(t)\,dt.
\]
Compare this lower bound with $\gamma(T)\le u(T)\nu+\eta(T)v(T)$.
Because $\sum_{j\in J}p_j=\nu$, a uniform bound on $f(p)/p$
converts the summed witness contribution into a bound proportional
to $\nu$. Using $f(0)=0$ and $v(T)\le v(1)$ gives
\begin{equation}
 \frac{\alg-\rho\nu}{\nu}
 \ge\frac{v(T)}{\nu}
 \ge\frac{\displaystyle\inf_{0<p\le1}\frac{f(p)}p-u(T)}{d_\star}.
 \label{eq:ws-scalar-certificate}
\end{equation}
Piecewise concavity gives a lower bound on the infimum using five
evaluations, at $t_0,b_1,b_2,b_3,1$, and a uniform estimate for
$0<p\le t_0$.
The interval certificate in Appendix~\ref{app:ws-certificate}
bounds the right-hand side of~\eqref{eq:ws-scalar-certificate}
strictly above $0.00086704118$, proving the theorem.
\end{proof}

\begin{proof}[Proof of Theorem~\ref{thm:sc-fc-integral}]
The conclusion is immediate if $\nu=0$. For unit rates with $\nu>0$,
the proof of Theorem~\ref{thm:sc-general} and
Lemma~\ref{lem:ws-sc-stability} supply the surplus and comparisons
required by Theorem~\ref{thm:ws-activity}, which gives the claimed bound.
For integral rates, replace each server $j$ by $\lam_j$ unit-capacity
copies with the same neighbors and give each copy edge rates
$S_{ij}(t)/\lam_j$. This preserves the job-rate process, the offline
benchmark, and both~\eqref{eq:intro-shortfall-condition}
and~\eqref{eq:intro-full-capacity}.
The unit-rate result therefore applies to the original policy.
This splitting is used only for analysis.
\end{proof}

\section{Completion-Only Balanced Flow}
\label{sec:balanced-flow}
\label{sec:cbf}

The \emph{completion-only balanced flow} policy, abbreviated
$\mathsf{CBF}$, computes a routing at initialization and after each
completion, keeping it fixed between updates.
The challenge is to preserve~\eqref{eq:intro-shortfall-condition}
between completions: posterior mean demands increase, and the
positive shortfall set can change even while the routing stays fixed.
The balanced routing ensures that every such set receives the full
capacity of its neighboring servers, which controls its total
shortfall. The program's server constraints directly enforce
\eqref{eq:intro-full-capacity}.

\subsection{Policy definition}
\label{subsec:cbf-definition}

\xhdr{Phases.}
While unfinished jobs remain, a \emph{phase} is a half-open interval
$[\tau,\sigma)$, where $\tau<1$ is an allocation-update time and
$\sigma$ is the next completion time or time $1$, whichever comes
first. Jobs completing at $\tau$ are removed before the routing for
this phase is computed.

Condition on the observed history $\cF_\tau$ at the start of a phase.
Write $U=U_\tau$, $U_j=U\cap I_j$, and
$E_U=\{(i,j)\in E:i\in U\}$. For each $i\in U$, set
$b_i:=\widehat Z_i(\tau)=1+\Gamma_i(\tau)$, its conditional mean
total demand. To balance service relative to these means, we use
a quadratic objective with marginal cost $y_i/b_i$ for job $i$.
This gives the following \emph{balanced-flow program}, denoted by
$\mathsf{BF}(U,\mathbf b)$.

\begin{tcolorbox}[title={Balanced-Flow Program $\mathsf{BF}(U,\mathbf b)$}]
\begin{equation}
\begin{aligned}
 \min_{\y\in\mathbb R_+^{E_U}}\quad
 &\sum_{i\in U}\frac{y_i^2}{2b_i}\\
 \text{subject to}\quad
 &y_i:=\sum_{j\in J_i}y_{ij} &&\forall i\in U,\\
 &\sum_{i\in U_j}y_{ij}=\lam_j &&\forall j\in J(U).
\end{aligned}
\label{eq:cbf-program}
\end{equation}
\end{tcolorbox}

Fix the deterministic measurable routing-selection rule supplied by
the flow implementation in Appendix~\ref{app:cbf-proofs}.
We formally state $\mathsf{CBF}$ in Algorithm~\ref{alg:cbf}.

\begin{algorithm}[ht!]
\caption{Completion-Only Balanced Flow ($\mathsf{CBF}$)}
\label{alg:cbf}
\DontPrintSemicolon
Initialize $\tau\gets0$, $U\gets I$, and $\Gamma_i(0)\gets0$
for every $i\in I$.\;
\While{$\tau<1$ \textbf{and} $U\ne\varnothing$}{
 Set $U_j\gets U\cap I_j$, $E_U\gets\{(i,j)\in E:i\in U\}$,
 and $b_i\gets1+\Gamma_i(\tau)$ for every $i\in U$.\;
 Solve $\mathsf{BF}(U,\mathbf b)$ and select an optimal routing
 $(y_{ij})_{(i,j)\in E_U}$ using the fixed rule.\;
 Allocate $S_{ij}(t)=y_{ij}$ on $E_U$ and zero on all other edges
 until the next completion or time $1$; denote this time by $\sigma$.\;
 Record $\Gamma_i(\sigma)\gets\Gamma_i(\tau)+(\sigma-\tau)y_i$
 for every $i\in U$.\;
 Remove all jobs completing at $\sigma$ from $U$ and set
 $\tau\gets\sigma$.\;
}
If $U=\varnothing$ before time $1$, use zero rates for the rest
of the horizon.\;
\end{algorithm}

\xhdr{Finite updates, polynomial-time computation, and uniqueness.}
$\mathsf{CBF}$ satisfies~\eqref{eq:intro-full-capacity} throughout
each phase and solves at most $m+1$ balanced-flow programs,
including initialization.
Each program can be solved exactly with $O(m^2)$ max-flow/min-cut
computations on networks of polynomial size in $G$, giving polynomial
running time in the real-arithmetic model
(Appendix~\ref{app:cbf-proofs}). The feasible set of job-rate vectors
is convex, and the objective is strictly convex in $(y_i)_{i\in U}$.
Hence the optimal job-rate vector is unique, although the edge routing
need not be.\footnote{For two jobs and two unit-rate servers forming
a complete bipartite graph, with $b_1=b_2=1$, the unique optimal
job-rate vector is $(1,1)$, whereas either perfect matching gives
an optimal edge routing.}

In the Poisson matching model, a type-$j$ arrival is matched to an
available neighbor $i$ with probability $y_{ij}/\lam_j$, and is
discarded if none exists. The routing is recomputed only after a
successful match.

\subsection{The shortfall and full-capacity conditions}
\label{subsec:cbf-verification}

Fix a phase $[\tau,\sigma)$ and condition on $\cF_\tau$, retaining
the state $U$, sets $U_j$, and weights $\mathbf b$ from
Section~\ref{subsec:cbf-definition}.
To control shortfall, we identify job sets receiving all the capacity
of their neighboring servers. For a routing feasible
for~\eqref{eq:cbf-program}, write $y(A):=\sum_{i\in A}y_i$ for
$A\subseteq U$. We call $A$ \emph{tight} if
$y(A)=\lam(J(A))$: every server incident to $A$ devotes its full
capacity to jobs in $A$.
Define the normalized job rates and their nested sublevel sets by
\begin{equation}
 r_i:=\frac{y_i}{b_i}\quad\forall i\in U,\qquad
 L_c:=\{i\in U:r_i<c\}\quad\forall c>0.
 \label{eq:cbf-sublevels}
\end{equation}

\begin{lemma}[Nested tight sets; Appendix~\ref{app:cbf-nested}]
\label{lem:cbf-nested}
A routing $\y$ feasible for~\eqref{eq:cbf-program} is optimal if
and only if, for every $j\in J(U)$ and every $i\in U_j$,
\begin{equation}
 y_{ij}>0\quad\Longrightarrow\quad
 r_i=\min_{k\in U_j}r_k.
 \label{eq:cbf-min-ratio}
\end{equation}
Consequently, every $L_c$, $c>0$, is tight for an optimal routing.
\end{lemma}

The local minimum-ratio rule yields a global capacity certificate:
every server incident to $L_c$ directs its entire capacity to $L_c$.
To see why this controls shortfall between completions, note that
the fixed routing gives, for $t\in[\tau,\sigma)$,
\begin{equation}
 \widehat Z_i(t)=b_i+(t-\tau)y_i\quad\forall i\in U,\qquad
 D_t=L_{1/(1-(t-\tau))}.
 \label{eq:cbf-phase-sublevel}
\end{equation}
The phase-start ratios $r_i$ remain fixed while the threshold
increases. Thus every positive shortfall set arising during the
phase is tight, even though that set can change. This is why the
routing needs no update before the next completion.

\begin{lemma}[Shortfall and full capacity; Appendix~\ref{app:cbf-sc}]
\label{lem:cbf-sc}
$\mathsf{CBF}$ is admissible and satisfies
\eqref{eq:intro-shortfall-condition} and~\eqref{eq:intro-full-capacity}.
Its total shortfall obeys the stronger conditional bound
\begin{equation}
 Q(t)\le d_G(\widehat{\Z}(t))
 \le\E[d_G(\Z)\mid\cF_t].
 \label{eq:cbf-conditional-sc}
\end{equation}
\end{lemma}

Tightness turns the total shortfall into the demand-capacity deficit
of $D_t$, one of the deficits maximized in $d_G(\widehat{\Z}(t))$.
The conditional bound therefore gives
$\E[Q(t)]\le\E[d_G(\Z)]=m-\nu$.
The routing uses only the observed unfinished set and cumulative
service, and the server constraints ensure full capacity.

\begin{corollary}[Competitiveness of $\mathsf{CBF}$]
\label{cor:cbf-competitiveness}
$\mathsf{CBF}$ attains the optimal competitiveness of $\rho$ for
general rates and competitiveness at least $\rho+\delta$ for
integral rates.
\end{corollary}
\begin{proof}
Apply Theorems~\ref{thm:sc-general} and~\ref{thm:sc-fc-integral}
to Lemma~\ref{lem:cbf-sc}.
\end{proof}

\section{Virtual Posterior Augmentation}
\label{sec:virtual-posterior}

\emph{Virtual posterior augmentation}, abbreviated $\mathsf{VPA}$,
enforces full capacity while achieving at least the expected number
of completions of $\mathsf{PA}$ in~\cite{dfm26} on every instance.
The idea is to run a virtual $\mathsf{PA}$ execution, preserve its
service rates on physically unfinished jobs, and distribute the
remaining capacity among them. Under this coupling, every job
completes no later in the physical execution than in the virtual
one.

\subsection{Policy definition}
\label{subsec:vpa-definition}

Use the fixed optimal reference $\Y(\Z)$ for the virtual execution.
Superscripts $\mathrm{ph}$ and $\mathrm v$ distinguish the physical
and virtual processes. The virtual controller uses only its own
completion and allocation history $\cF_t^{\mathrm v}$, with rates
\begin{equation}
 P_{ij}^{\mathrm v}(t)
 :=(1-\chi_i^{\mathrm v}(t))
     \E[Y_{ij}(\Z)\mid\cF_t^{\mathrm v}],\qquad
 P_i^{\mathrm v}(t):=\sum_{j\in J_i}P_{ij}^{\mathrm v}(t).
 \label{eq:vpa-virtual-rates}
\end{equation}
The physical controller adds nonnegative rates on physically
unfinished jobs to exhaust each active server's spare capacity.
It uses an admissible top-up rule based on its observed history and
simulator state.\footnote{The rule defines a nonanticipating service
process using only physical observations, simulator state, and
internal randomization.}
To preserve the law of $\mathsf{PA}$, the simulator withholds each
physical completion from the virtual controller until virtual
service reaches that job's revealed demand.
We formally state the policy in Algorithm~\ref{alg:vpa}.

\begin{algorithm}[ht!]
\caption{Virtual Posterior Augmentation ($\mathsf{VPA}$)}
\label{alg:vpa}
\DontPrintSemicolon
Initialize physical and virtual service at zero, with all jobs
unfinished in both processes.\;
Run the virtual controller with rates
$P_{ij}^{\mathrm v}(t)$ from~\eqref{eq:vpa-virtual-rates}
throughout $[0,1]$.\;
At each time $t$, allocate physical service as follows.\;
\ForEach{$j\in J(U_t^{\mathrm{ph}})$}{
 Put $B_j(t)\gets
   \sum_{i\in I_j\cap U_t^{\mathrm{ph}}}P_{ij}^{\mathrm v}(t)$.\;
 Use the chosen admissible top-up rule to select nonnegative
 $R_{ij}(t)$ supported on $I_j\cap U_t^{\mathrm{ph}}$, with
 $\sum_{i\in I_j}R_{ij}(t)=\lam_j-B_j(t)$.\;
 Use $S_{ij}^{\mathrm{ph}}(t)
   =(1-\chi_i^{\mathrm{ph}}(t))P_{ij}^{\mathrm v}(t)+R_{ij}(t)$
 for every $i\in I_j$.\;
}
Use zero physical rates at inactive servers.\;
At a physical completion of job $i$, retain its revealed demand
$Z_i=\Gamma_i^{\mathrm{ph}}$ in the simulator. Release its virtual
completion only when virtual cumulative service reaches $Z_i$;
until then, continue its virtual service.\;
\end{algorithm}

\xhdr{Features and computation.}
A fixed priority order gives a simple top-up rule: assign each active
server's spare capacity to its first physically unfinished neighbor.
Once the virtual rates are available, these assignments take
$O(|E|)$ time. The virtual rates generally evolve continuously
between completions and require exact posterior expectations, so
$\mathsf{VPA}$ remains information-theoretic. The dominance and
competitiveness guarantees below hold for every admissible top-up rule.

 The two-job example in Appendix~\ref{app:vpa-sc-counterexample}
(see Figure~\ref{fig:vpa-counterexample}) illustrates $\mathsf{VPA}$
and shows why enforcing full capacity need not preserve
\eqref{eq:intro-shortfall-condition}.

\begin{lemma}[Full capacity and a shortfall counterexample;
Appendix~\ref{app:vpa-sc-counterexample}]
\label{lem:vpa-scope}
\leavevmode
\begin{enumerate}
\item[(1)] For every admissible top-up rule, the physical rates of
$\mathsf{VPA}$ are feasible and satisfy~\eqref{eq:intro-full-capacity}.
\item[(2)] There exist a unit-rate instance and an admissible top-up
rule for which the physical process violates
\eqref{eq:intro-shortfall-condition}, regardless of the optimal
reference chosen for the virtual execution.
\end{enumerate}
\end{lemma}

An unfinished job that has received extra physical service has a
larger physical posterior mean demand. If its top-up is withdrawn,
its rate falls back to a posterior computed from the virtual history,
which can leave a large physical shortfall. We therefore analyze
$\mathsf{VPA}$ through its relation to the virtual execution.

\subsection{Instancewise dominance and general rates}
\label{subsec:vpa-dominance}

\begin{theorem}[Instancewise posterior dominance;
Appendix~\ref{app:proof-vpa-dominance}]
\label{thm:vpa-dominance}
On every general-rate instance, $\mathsf{VPA}$ is admissible and
admits a scheduling coupling with $\mathsf{PA}$ on the same demand
vector such that
\begin{equation}
 \Gamma_i^{\mathrm{ph}}(t)\ge\Gamma_i^{\mathrm v}(t),\qquad
 \chi_i^{\mathrm{ph}}(t)\ge\chi_i^{\mathrm v}(t)
 \quad\forall i\in I,\quad\forall t\in[0,1].
 \label{eq:vpa-pathwise}
\end{equation}
The virtual process has exactly the law of $\mathsf{PA}$. Hence
$\mathsf{VPA}$ has at least the expected reward of $\mathsf{PA}$ on
each instance, both in scheduling and in Poisson matching.
\end{theorem}

Every job completes at least as early physically as virtually.
Thus the instancewise comparison also transfers the general-rate
guarantee of $\mathsf{PA}$.

\begin{corollary}[General-rate competitiveness]
\label{cor:vpa-general}
$\mathsf{VPA}$ attains the optimal competitiveness of $\rho$ for
general rates.
\end{corollary}
\begin{proof}
Virtual $\mathsf{PA}$ satisfies~\eqref{eq:intro-shortfall-condition}
by Lemma~\ref{lem:pa-shortfall}. Apply Theorem~\ref{thm:sc-general}
to this execution and Theorem~\ref{thm:vpa-dominance} to compare rewards.
\end{proof}

\subsection{The completion gap and integral-rate competitiveness}
\label{subsec:vpa-gap}

To obtain an improvement from full capacity, we transfer the aggregate
comparisons from virtual $\mathsf{PA}$ to physical $\mathsf{VPA}$.
The expected completion lead measures the extra expected service
that this transfer must accommodate. Define
\begin{equation}
 N_{\mathrm{gap}}(t):=
   \sum_{i\in I}\bigl(\chi_i^{\mathrm{ph}}(t)-\chi_i^{\mathrm v}(t)\bigr),
 \qquad
 n_{\mathrm{gap}}(t):=\E[N_{\mathrm{gap}}(t)]
      =\gamma^{\mathrm{ph}}(t)-\gamma^{\mathrm v}(t).
 \label{eq:vpa-gap-definition}
\end{equation}
Here $N_{\mathrm{gap}}(t)$ counts physically completed jobs that
remain virtually unfinished. The final equality applies
\eqref{eq:intro-reward} separately to the two executions: in each,
expected cumulative service equals the expected number of completions.
Thus $n_{\mathrm{gap}}(t)$ measures both the expected completion lead
and the extra expected service. Retain $a,u,\eta$ from
\eqref{eq:ws-stability-functions}.

\begin{lemma}[Completion-gap stability; Appendix~\ref{app:proof-vpa-gap}]
\label{lem:vpa-gap}
The discounted lead $n_{\mathrm{gap}}(t)/\eta(t)$ is nondecreasing.
Moreover, for every $t\in[0,1]$,
\begin{equation}
 \sum_{i\in I}\Pr[\chi_i^{\mathrm{ph}}(t)=1,\ Z_i>a(t)]
 \le n_{\mathrm{gap}}(t).
 \label{eq:vpa-large-completions}
\end{equation}
\end{lemma}

The virtual process can reduce the gap as it catches up. Its rates
are at most $e^t$ per job, which limits how quickly the expected lead
can disappear. In particular,
$n_{\mathrm{gap}}(t)\le\eta(t)n_{\mathrm{gap}}(1)$: an intermediate
lead forces a terminal reward improvement over the virtual execution.
Also, virtual service never exceeds $a(t)$ per job, so every physical
completion with demand above $a(t)$ still contributes to the gap.
This gives the second bound.

Let $v^{\mathrm v}(t)$ be the surplus~\eqref{eq:ws-surplus} evaluated
on the virtual execution. In the service comparison
\eqref{eq:ws-stability}, the surplus is multiplied by $\eta(t)$.
To account for the extra service $n_{\mathrm{gap}}(t)$, we therefore
add the discounted lead to the virtual surplus:
\begin{equation}
 v^{\mathrm{ph}}(t):=v^{\mathrm v}(t)
       +\frac{n_{\mathrm{gap}}(t)}{\eta(t)}.
 \label{eq:vpa-surplus}
\end{equation}
This constructs a comparison surplus for the physical process with
the scaling required by~\eqref{eq:ws-stability}.

\begin{lemma}[Physical comparison surplus;
Appendix~\ref{app:proof-ws-vpa-surplus}]
\label{lem:ws-vpa-surplus}
The function $v^{\mathrm{ph}}$ is nondecreasing, starts at zero,
and has endpoint $v^{\mathrm{ph}}(1)=\alg_{\mathsf{VPA}}-\rho\nu$.
It satisfies~\eqref{eq:ws-stability} and~\eqref{eq:ws-early-service}
with the physical process's expected service and completion
probabilities.
\end{lemma}

The lemma supplies all aggregate comparisons required by
Theorem~\ref{thm:ws-activity}. Together with
\eqref{eq:intro-full-capacity}, they give the improved guarantee.

\begin{theorem}[Integral-rate competitiveness]
\label{thm:vpa-integral}
$\mathsf{VPA}$ has competitiveness at least $\rho+\delta$ on
integral-rate instances for every admissible top-up rule.
\end{theorem}
\begin{proof}
The case $\nu=0$ is immediate. For unit rates with $\nu>0$,
Lemma~\ref{lem:vpa-scope} gives~\eqref{eq:intro-full-capacity}, and
Lemma~\ref{lem:ws-vpa-surplus} verifies the surplus hypotheses of
Theorem~\ref{thm:ws-activity}. Apply that theorem to the physical
process.

For integral rates, split each server $j$ into $\lam_j$ unit-rate
copies with the same neighbors. Divide each reference allocation
and each virtual, physical, and top-up rate equally among the copies.
Aggregation and equal splitting preserve the offline optimum, so the
split reference remains optimal. Both processes retain their job
rates, histories, and rewards, and every active copy uses full
capacity. The unit-rate conclusion therefore applies. This splitting
is used only for analysis.
\end{proof}

Thus the same activity theorem covers $\mathsf{VPA}$, including
realizations whose physical process violates
\eqref{eq:intro-shortfall-condition}.

\section{A Strict Integral-Rate Hardness Bound}
\label{sec:integral-hardness}

We prove Theorem~\ref{thm:main-integral-hardness} using unit-rate
instances with three levels of service: private servers for individual
jobs, local servers for disjoint blocks, and universal servers shared
by all jobs. A local server becomes unusable when its block empties,
even if jobs remain elsewhere. We choose the universal capacity so
that the expected offline matched fraction approaches one, yet the
optimal online policy loses enough local capacity to fall strictly
below $1-e^{-2}$.

The proof identifies the optimal online policy and compares its
discounted loss of local capacity with the correction due to
offline local waste. The resulting bound applies to all admissible
online algorithms, without a computational restriction.

\subsection{The construction and its offline benchmark}
\label{ih:construction}

\begin{figure}[htbp]
\centering
\begin{tikzpicture}[
  x=1cm,y=1cm,font=\small,
  job/.style={circle,draw=black!75,fill=white,minimum size=7mm,
              inner sep=1pt},
  private/.style={rectangle,draw=black!75,fill=black!6,
                  minimum size=5.5mm,inner sep=1pt},
  local/.style={rectangle,rounded corners=1.5pt,draw=black!75,
                fill=black!6,minimum width=17mm,minimum height=6mm},
  universal/.style={rectangle,rounded corners=2pt,draw=blue!65!black,
                    fill=blue!5,minimum width=72mm,minimum height=8mm,
                    align=center},
  service/.style={draw=black!65,line width=.6pt},
  universal edge/.style={draw=blue!65!black,densely dashed,line width=.8pt}
]
  \draw[rounded corners=3pt,draw=black!35,fill=black!2]
    (-6.2,-1.65) rectangle (-1.0,1.75);
  \draw[rounded corners=3pt,draw=black!35,fill=black!2]
    (1.0,-1.65) rectangle (6.2,1.75);
  \node[font=\small\bfseries] at (-3.6,1.48) {Block $1$};
  \node[font=\small\bfseries] at (3.6,1.48) {Block $\ell$};
  \node at (0,.3) {$\cdots$};

  \draw[rounded corners=2pt,draw=blue!35,fill=white]
    (-5.8,-.45) rectangle (-1.4,.45);
  \draw[rounded corners=2pt,draw=blue!35,fill=white]
    (1.4,-.45) rectangle (5.8,.45);
  \node[job] (j11) at (-5.0,0) {$1$};
  \node[job] (j1h) at (-2.2,0) {$h$};
  \node at (-3.6,0) {$\cdots$};
  \node[job] (jl1) at (2.2,0) {$1$};
  \node[job] (jlh) at (5.0,0) {$h$};
  \node at (3.6,0) {$\cdots$};

  \node[private] (p11) at (-5.0,.95) {};
  \node[private] (p1h) at (-2.2,.95) {};
  \node[font=\footnotesize] at (-3.6,.95) {private servers};
  \node[private] (pl1) at (2.2,.95) {};
  \node[private] (plh) at (5.0,.95) {};
  \node[font=\footnotesize] at (3.6,.95) {private servers};
  \draw[service] (p11)--(j11);
  \draw[service] (p1h)--(j1h);
  \draw[service] (pl1)--(jl1);
  \draw[service] (plh)--(jlh);

  \node[local] (l1) at (-3.6,-1.15) {local server};
  \node[local] (ll) at (3.6,-1.15) {local server};
  \draw[service] (l1)--(j11);
  \draw[service] (l1)--(j1h);
  \draw[service] (ll)--(jl1);
  \draw[service] (ll)--(jlh);

  \node[universal] (u) at (0,3.0)
    {$\lfloor \beta\ell\rfloor$ universal servers};
  \draw[universal edge] (u.west) -| (-6.7,0) -- (-5.8,0);
  \draw[universal edge] (u.east) -| (6.7,0) -- (5.8,0);
  \node[font=\footnotesize,align=center,text=blue!65!black]
    at (-5.25,2.22) {to every job\\in the block};
  \node[font=\footnotesize,align=center,text=blue!65!black]
    at (5.25,2.22) {to every job\\in the block};
\end{tikzpicture}
\caption{The unit-rate instance $G_\ell(h,\beta)$. Circles are jobs.
Each job has a private server; each block has one local server
adjacent to all $h$ jobs. Dashed connections represent complete
adjacency from the universal pool to every job. Intermediate jobs,
their private servers, and intermediate blocks are omitted.}
\label{fig:ih-construction}
\end{figure}
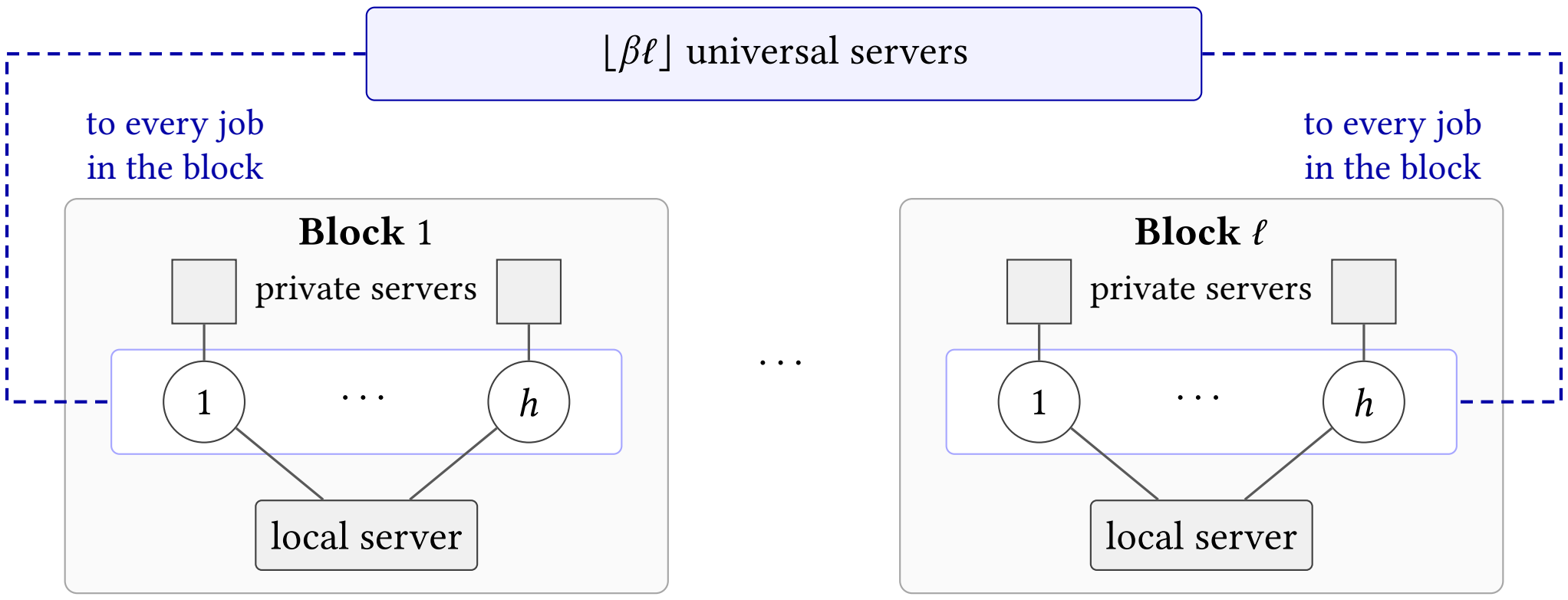

Fix a block size $h\ge1$, a number of blocks $\ell\ge1$, and a
universal-server density $\beta>0$. The graph $G_\ell(h,\beta)$
consists of $\ell$ disjoint blocks of $h$ jobs. Each job has one
private server, and each block has one local server adjacent to
all its jobs. In addition, $\lfloor\beta\ell\rfloor$ universal
servers are adjacent to every job. All servers have unit rate;
Figure~\ref{fig:ih-construction} illustrates the construction.

In one block, the number of jobs with no private arrival has
distribution $\operatorname{Bin}(h,e^{-1})$,\footnote{The binomial
 distribution $\operatorname{Bin}(h,e^{-1})$ counts successes in $h$
 independent trials, each succeeding with probability $e^{-1}$.}
and the independent number of local arrivals has distribution
$\operatorname{Pois}(1)$. Offline, private arrivals can be used
first, followed by local arrivals. We choose the universal density
to match the expected residual demand:
\begin{equation}
 \beta_*(h):=\E[(\operatorname{Bin}(h,e^{-1})
                    -\operatorname{Pois}(1))_+].
 \label{ih:critical-density}
\end{equation}
Here and below, distribution symbols inside expectations denote
independent draws.

\begin{lemma}[Offline benchmark; Appendix~\ref{app:ih-offline}]
\label{ih:offline}
For every fixed $h$ and $\beta>0$,
\begin{equation}
 \lim_{\ell\to\infty}\frac{\nu(G_\ell(h,\beta))}{\ell}
 =h-(\beta_*(h)-\beta)_+.
 \label{ih:offline-limit}
\end{equation}
\end{lemma}

At the critical density $\beta=\beta_*(h)$, the expected offline
optimum per block therefore approaches $h$.

\subsection{The optimal online policy and its deterministic limit}
\label{ih:online}

We describe the policy in the original Poisson matching model:
each job is an offline vertex with unit matching capacity, and each
server is an online type generating arrivals according to an
independent rate-one Poisson process.

The \emph{largest-block-first} policy matches every arrival whenever
possible, directing each universal arrival to a block with the most
unmatched jobs. Ties follow a fixed order of blocks; within a block,
unmatched jobs are interchangeable. Using universal arrivals on the
largest blocks leaves smaller blocks to their local servers and
delays capacity loss.

\begin{lemma}[Optimality of largest-block-first;
Appendix~\ref{app:ih-lbf}]
\label{ih:lbf-optimality}
On every finite instance in the construction, largest-block-first
attains $\OPT(G_\ell(h,\beta))$, the maximum expected matching size
over all admissible online policies, including adaptive randomized
policies that may discard arrivals.
\end{lemma}

A nonempty block with $r$ unmatched jobs loses a job through private
or local arrivals at total rate $r+1$. At time $t$, the
\emph{empirical fraction} at size $r$ is the number of blocks with
exactly $r$ unmatched jobs, divided by $\ell$. As $\ell$ grows, these
random fractions approach deterministic trajectories.

\begin{lemma}[Limit of the finite systems; Appendix~\ref{app:ih-fluid}]
\label{ih:fluid-limit}
For fixed $h$ and $\beta>0$, as $\ell\to\infty$, the empirical
fractions of blocks with $r$ unmatched jobs under largest-block-first
converge uniformly in probability on $[0,1]$ to deterministic
functions $\pi_{r,\beta}(t)$, $r=0,\ldots,h$. Write
$\mu_\beta(t):=\sum_{r=0}^h r\pi_{r,\beta}(t)$ for the limiting mean
number of unmatched jobs per block. Then
\begin{equation}
 \lim_{\ell\to\infty}\frac{\OPT(G_\ell(h,\beta))}{\ell}
 =h-\mu_\beta(1).
 \label{ih:online-limit}
\end{equation}
\end{lemma}

In particular, $\pi_{0,\beta}(t)$ is the limiting fraction of exhausted
blocks, whose local servers can no longer match arrivals.

\subsection{The loss from exhausted local capacity}
\label{ih:local-loss}

While the limiting population is nonempty, private servers provide
useful service at rate $\mu_\beta(t)$ per block, local servers at rate
$1-\pi_{0,\beta}(t)$, and universal servers at rate $\beta$. Hence
\begin{equation}
 \frac{d\mu_\beta(t)}{dt}=-\mu_\beta(t)-1-\beta+\pi_{0,\beta}(t),
 \qquad \mu_\beta(0)=h.
 \label{ih:mean-ode}
\end{equation}
Solving this linear equation discounts a local opportunity lost at
time $t$ by $e^{t-1}$, accounting for possible compensation by later
private arrivals. Define the resulting loss by
\begin{equation}
 \iota_\beta:=\int_0^1 e^{t-1}\pi_{0,\beta}(t)\,dt.
 \label{ih:discounted-loss}
\end{equation}
If the population remains nonempty through time $1$, the limiting
expected matches per block satisfy
\begin{equation}
 h-\mu_\beta(1)=(1-e^{-1})(h+1+\beta)-\iota_\beta.
 \label{ih:online-value}
\end{equation}

Fix $h=981$, the block size used in our certificate, and write
$\beta_*:=\beta_*(h)$ and $\beta_0:=h/e-1$.
Their difference is the expected offline local waste:
\[
 \beta_*-\beta_0
 =\E[(\operatorname{Pois}(1)-\operatorname{Bin}(h,e^{-1}))_+]\ge0.
\]
The limiting population remains nonempty through time $1$ at both
densities; see Appendix~\ref{app:ih-loss}. Since the limiting matched
fraction is $1-\mu_\beta(1)/h$, its gap below $1-e^{-2}$ at the
critical density is
\begin{equation}
 \frac{\mu_{\beta_*}(1)}{h}-e^{-2}
 =\frac{\iota_{\beta_*}-(1-e^{-1})(\beta_*-\beta_0)}{h}.
 \label{ih:critical-gap}
\end{equation}
Strict hardness follows when the online loss $\iota_{\beta_*}$
exceeds the correction $(1-e^{-1})(\beta_*-\beta_0)$ due to offline
local waste.

\begin{lemma}[Monotonicity of local exhaustion;
Appendix~\ref{app:ih-loss}]
\label{ih:monotonicity}
For $\beta_2\ge\beta_1>0$ and every $t\in[0,1]$,
$\pi_{0,\beta_2}(t)\ge\pi_{0,\beta_1}(t)$, and hence
$\iota_{\beta_2}\ge\iota_{\beta_1}$.
\end{lemma}

Since $\beta_*\ge\beta_0$, it suffices to bound the loss at the
simpler density $\beta_0$:
\begin{equation}
 \frac{\mu_{\beta_*}(1)}{h}-e^{-2}
 \ge\frac{\iota_{\beta_0}-(1-e^{-1})(\beta_*-\beta_0)}{h}.
 \label{ih:gap-lower-bound}
\end{equation}

\subsection{Certifying the strict separation}
\label{ih:certificate}

Appendix~\ref{app:ih-certificate} compares the two small losses in
\eqref{ih:gap-lower-bound} through nonnegative expansions, explicit
remainder bounds, and outward rounding. In particular, it evaluates
$\beta_*-\beta_0$ directly as expected offline waste. This gives the
following certified separation.

\begin{lemma}[Certified positive margin;
Appendix~\ref{app:ih-certificate}]
\label{ih:certified-margin}
For $h=981$ and $\beta_0=981/e-1$,
\begin{equation}
 \log\!\left(\frac{\iota_{\beta_0}-(1-e^{-1})(\beta_*-\beta_0)}{h}\right)
 \in[-420.167,-420.166].
 \label{ih:certified-gap}
\end{equation}
In particular, $(\iota_{\beta_0}-(1-e^{-1})(\beta_*-\beta_0))/h>e^{-421}$.
\end{lemma}

\begin{proof}[Proof of Theorem~\ref{thm:main-integral-hardness}]
Take $G_\ell=G_\ell(981,\beta_*(981))$. Lemmas~\ref{ih:offline}
and~\ref{ih:fluid-limit} give
\[
 \lim_{\ell\to\infty}\frac{\OPT(G_\ell)}{\nu(G_\ell)}
 =1-\frac{\mu_{\beta_*(981)}(1)}{981}
 <1-e^{-2}-e^{-421},
\]
where the strict inequality follows from~\eqref{ih:gap-lower-bound}
and Lemma~\ref{ih:certified-margin}. The same upper bound holds for
all sufficiently large finite instances in this sequence.
Every server has unit rate, and Lemma~\ref{ih:lbf-optimality}
compares against all admissible online policies, completing the proof.
\end{proof}

\section{Conclusion and Future Directions}
\label{sec:conclusion}

Our whole-system framework separates the analysis of competitiveness
from the construction of allocation policies. The shortfall
condition~\eqref{eq:intro-shortfall-condition} yields the optimal
general-rate guarantee, while adding full
capacity~\eqref{eq:intro-full-capacity} gives a uniform improvement
for integral rates. $\mathsf{CBF}$ realizes both conditions with
finitely many routing updates and polynomial running time in the
real-arithmetic model. $\mathsf{VPA}$ achieves the same competitiveness
guarantees while additionally establishing instancewise dominance over
$\mathsf{PA}$ in expected matching size. Our unit-rate construction
rules out $1-e^{-2}$ as the optimal integral-rate competitiveness,
and our coupling proof provides a stopping-time interpretation
of the offline identity.

Our work opens several directions for future research. The optimal
integral-rate competitiveness lies in the interval
$[\rho+\delta,\,1-e^{-2}-e^{-421})$, approximately
$[0.821493,\,0.864665)$, leaving a substantial gap.
Can allocation policies better preserve future server activity,
or can hardness constructions with overlapping neighborhoods
force greater unavoidable capacity loss? A closely related question
is to characterize the strongest competitiveness implied by
\eqref{eq:intro-shortfall-condition} and
\eqref{eq:intro-full-capacity} alone. This would clarify how far
our whole-system framework can be pushed without imposing
additional structural conditions on the policies.

Another direction is to extend our results to offline vertex-weighted
matching. While $\mathsf{PA}$ and $\mathsf{VPA}$ already attain
$\rho$ in this setting, can we obtain a uniform improvement for
integral rates and design a polynomial-time balanced-flow policy
attaining $\rho$ for general rates? Extending the whole-system
analysis would require relating server activity not only to the
amount of service delivered but also to the weights of the jobs
receiving it.

\clearpage
\appendix
\section{Other Related Work}
\label{app:related-work}

We discuss related KIID results by arrival-rate assumptions and
weighting model, and explain the connection to earlier aggregate
analyses. For a broader survey of online matching, see Huang, Tang,
and Wajc~\cite{huang2024online}.

\xhdr{Arrival models and benchmarks.}
In the fixed-horizon KIID model, integral rates mean that each type's
expected number of arrivals is an integer; general rates allow
arbitrary nonnegative values. This distinction concerns the arrival
distribution, whereas fractional matching permits an algorithm to
divide an arrival among several offline vertices. Poissonization
facilitates continuous-time analysis: Huang and Shu~\cite{huang2021online}
establish a transfer to fixed-count KIID arrivals under approximate
monotonicity, Yan~\cite{yan2026jaillet} removes this assumption, and
D\"utting et al.~\cite{dfm26} sharpen the transfer loss. These results
relate the two arrival models asymptotically; below, we suppress the
vanishing losses from this transfer. Another distinction is the
benchmark: an LP relaxation may strictly exceed the expected
offline optimum, so a limitation relative to that LP need not be a
hardness bound for the matching problem.

\xhdr{Unweighted and offline vertex-weighted matching.}
Feldman et al.~\cite{bib:Feldman} first surpass $1-1/e$ for
unweighted KIID matching with integral rates, using an offline flow
decomposition to provide multiple candidate matches. Manshadi,
Oveis Gharan, and Saberi~\cite{bib:Manshadi} use statistics of optimal
offline matchings and obtain competitiveness $0.702$ for general
rates. Jaillet and Lu~\cite{bib:Jaillet} strengthen the LP benchmark
and improve the general-rate unweighted guarantee to $0.706$.
Huang and Shu~\cite{huang2021online} introduce the Natural LP,
whose constraints account for the probability of seeing at least
one arrival from a set of types, and obtain $0.711$ for unweighted
matching. Huang, Shu, and Yan~\cite{huang2022power} subsequently
obtain $0.716$ for both unweighted and offline vertex-weighted
matching through Poisson online correlated selection. D\"utting
et al.~\cite{dfm26} obtain the optimal general-rate competitiveness
$\rho \approx 0.8206$ using the exact exponential-scheduling representation and a
jobwise analysis of posterior allocation.

Integral rates support stronger guarantees for several earlier
algorithms. For offline vertex weights, Jaillet and
Lu~\cite{bib:Jaillet} obtain $0.725$, and Brubach
et al.~\cite{brubach2020online} improve this to $0.7299$ through
strengthened LP constraints and randomized rounding.
Xu~\cite{xu2025online} obtains $0.7341$ by analyzing a modified
real-time-boosting policy through systems of ordinary differential
equations. Those systems track joint availability and how completed
matches change subsequent sampling probabilities. The resulting
guarantees are established for individual offline vertices and then
summed with their weights.

\xhdr{Edge-weighted matching.}
With arbitrary edge weights, the value of matching an offline vertex
also depends on the arriving type. Under integral rates, Haeupler,
Mirrokni, and Zadimoghaddam~\cite{bib:Haeupler} obtain $0.667$, and
Brubach et al.~\cite{brubach2020online} obtain $0.705$. For general
rates, Yan~\cite{yan2024edge} surpasses $1-1/e$ with a $0.645$
guarantee, Qiu et al.~\cite{qiu2023improved} obtain $0.650$, and
Yan~\cite{yan2026jaillet} obtains $0.662$ using the Jaillet--Lu LP.
The latter work also gives a $0.663$ upper bound relative to that LP;
this is a limitation of the relaxation as a benchmark, rather than
an upper bound against the expected offline optimum. These results
concern irrevocable matching with unit offline capacities.

\xhdr{Free disposal and whole-match analysis.}
Free disposal allows an offline vertex to accept further assignments,
with only the largest assigned edge weight contributing to the
objective. Huang, Shu, and Yan~\cite{huang2022power} analyze Top
Half Sampling through a second-order differential inequality for
the gap between the LP benchmark and the expected total matching
value. Their \emph{whole-match analysis} treats the unweighted case
first and extends to edge-weighted matching with free disposal,
obtaining competitiveness above $0.7062$. For offline vertex
weights, further assignments to an already matched vertex add no
value, so free disposal gives no additional power.

Our whole-system perspective is motivated by this whole-match
analysis. In our setting, the scheduling representation lets us
formulate conditions on aggregate shortfall and server activity that
apply to several policies. This separates the sufficient conditions
for competitiveness from the construction of a particular policy,
and allows additional server activity to yield the integral-rate
improvement.

\xhdr{Fractional allocations and nonidentical arrival distributions.}
Tang, Wu, and Wu~\cite{tang2022fractional} use fine-grained
statistics of offline optimal matchings to design fractional
algorithms and round them through online correlated selection.
For offline vertex-weighted KIID matching, they obtain $0.731$
with fractional allocations and $0.704$ after rounding to an
integral matching. They also study independent arrivals whose
known distributions may vary over time. For this broader arrival
model, Chen, Huang, and Sun~\cite{chen2024stochastic} develop
stochastic online correlated selection and obtain competitiveness
above $0.69$ for unweighted and offline vertex-weighted matching.
Here, fractional versus integral refers to allocation decisions,
independently of whether arrival rates are integral.

\section{Proofs Omitted from Sections~\ref{sec:introduction} and~\ref{sec:contributions}}
\label{app:posterior-realizations}

\subsection{Integral-rate tightness of posterior allocation}
\label{app:pa-tightness}

\begin{proof}[Proof of Lemma~\ref{lem:pa-integral-tightness}]
For every unfinished job under $\mathsf{PA}$,
\[
 S_i(t)=\E[Y_i(\Z)\mid\cF_t]
 \le\E[Z_i\mid\cF_t]=1+\Gamma_i(t).
\]
After completion, $S_i(t)=0$, so the same upper bound remains valid.
Thus, with probability one, $S_i(t)\le 1+\Gamma_i(t)$ for 
every $t\in[0,1]$. Applying Gronwall's inequality pathwise to
$\Gamma_i(t)=\int_0^t S_i(u)\,du$, we obtain, with probability one,
\[
 \Gamma_i(t)\le e^t-1,\quad \forall t\in[0,1].
\]
Consequently, completion by time $1$ requires $Z_i\le e-1$, and
\[
 \Pr[\chi_i(1)=1]\le\Pr[Z_i\le e-1]=1-e^{1-e}=\rho.
\]
This bound holds for every measurable optimal reference.

Now consider one job and $k$ unit-rate servers, all adjacent to
that job. The offline benchmark is
$\nu=\E[\min\{Z_1,k\}]=1-e^{-k}$. Thus,
\[
 \frac{\alg}{\nu}\le\frac{\rho}{1-e^{-k}}
 \longrightarrow\rho\quad\text{as }k\to\infty.
\]
For every $\varepsilon>0$, choosing $k$ sufficiently large yields
an instance on which $\mathsf{PA}$ has competitiveness at most
$\rho+\varepsilon$.
Conversely, by Lemma~\ref{lem:pa-shortfall},
$\mathsf{PA}$ satisfies~\eqref{eq:intro-shortfall-condition},
and hence Theorem~\ref{thm:sc-general} gives $\alg\ge\rho\nu$.
Therefore, the worst-case competitiveness of $\mathsf{PA}$ on
integral-rate instances is exactly $\rho$.
\end{proof}

\subsection{Posterior allocation satisfies the shortfall condition}
\label{app:pa-shortfall}

\begin{proof}[Proof of Lemma~\ref{lem:pa-shortfall}]
Recall that $m=|I|$. For brevity, write $Y_i:=Y_i(\Z)$.
By the feasibility and optimality of the offline reference,
\[
 0\le Y_i\le Z_i,\quad\forall i\in I,\qquad
 \sum_{i\in I}(Z_i-Y_i)=d_G(\Z),\qquad
 \E[d_G(\Z)]=m-\nu.
\]

Fix a time $t\in[0,1]$. For each unfinished job $i\in U_t$,
by the definition of $\mathsf{PA}$ and the monotonicity of
conditional expectation, we have
\[
 \widehat Z_i(t)-S_i(t)
 =\E[Z_i\mid\cF_t]-\E[Y_i\mid\cF_t]
 =\E[Z_i-Y_i\mid\cF_t]\ge0.
\]
Thus, summing over $D_t$ is equivalent to summing over $U_t$.
Since $U_t$ is $\cF_t$-measurable, we have
\begingroup
\allowdisplaybreaks
\begin{align*}
 Q(t)
 &=\sum_{i\in U_t}(\widehat Z_i(t)-S_i(t))
 =\sum_{i\in U_t}\E[Z_i-Y_i\mid\cF_t]\\
 &=\E\!\left[\sum_{i\in U_t}(Z_i-Y_i)\,\middle|\,\cF_t\right]=\E\!\left[d_G(\Z)-\sum_{i\in I}\chi_i(t)(Z_i-Y_i)
             \,\middle|\,\cF_t\right].
\end{align*}
\endgroup
Taking expectations and applying the tower property, we obtain
\begin{equation}
 \E[Q(t)]
 =m-\nu-\E\!\left[\sum_{i\in I}\chi_i(t)(Z_i-Y_i)\right]
 \le m-\nu,
 \label{eq:pa-shortfall}
\end{equation}
where the inequality follows from $Z_i-Y_i\ge0$.
Thus $\mathsf{PA}$ satisfies~\eqref{eq:intro-shortfall-condition}.
\end{proof}

\subsection{Jobwise posterior dominance implies the shortfall condition}
\label{app:jobwise-sc}
\begin{proof}[Proof of Lemma~\ref{lem:jobwise-sc}]
By Definition~\ref{def:job-class}, every policy in $\cA_{\mathrm{job}}$
satisfies~\eqref{eq:intro-full-capacity} and $S_i(t)\ge P_i(t)$
for all $i\in I$. Since $P_i(t)\le\widehat Z_i(t)$ for all
$i\in U_t$, we have
\[
 Q(t)\le\sum_{i\in U_t}(\widehat Z_i(t)-P_i(t)).
\]
Following the same argument as in the proof of
Lemma~\ref{lem:pa-shortfall}, we obtain $\E[Q(t)]\le m-\nu$,
which establishes~\eqref{eq:intro-shortfall-condition}.
The competitiveness guarantees follow from
Theorems~\ref{thm:sc-general} and~\ref{thm:sc-fc-integral}.
\end{proof}

\section{Proofs Omitted from Section~\ref{sec:sc-fc-integral}}
\label{app:whole-system}

\subsection{Counterfactual service}
\label{app:ws-counterfactual}

To separate a job's service from its demand, run the policy with that
job's completion suppressed. For each $i\in I$, keep all other demands
and the policy's independent random input unchanged, and let $A_i(t)$
be job $i$'s cumulative service in this counterfactual execution.
The total service available to $i$ by time $1$ is at most
$C_i:=\sum_{j\in J_i}\lam_j$. Thus the counterfactual follows the
policy's ordinary execution whenever $Z_i>C_i$, an event of positive
probability; no additional information is revealed to the policy.
Nonanticipation ensures that $A_i(t)$ depends only on the other
demands and the policy's random input, so it is independent of $Z_i$.

The actual and counterfactual histories agree until job $i$ completes.
After completion, actual service remains at $Z_i$, while counterfactual
service is nondecreasing. Consequently,
\begin{equation}
 \Gamma_i(t)=\min\{Z_i,A_i(t)\},\qquad
 \chi_i(t)=\mathbf1_{\{Z_i\le A_i(t)\}}.
 \label{eq:ws-counterfactual-identities}
\end{equation}
We use these identities separately for each job; the different
counterfactual services need not be independent.

\subsection{Aggregate stability}
\label{app:proof-ws-stability}

\begin{proof}[Proof of Lemma~\ref{lem:ws-sc-stability}]
We first show that the surplus controls service beyond the comparison
threshold $a(t)$, then translate this bound into the two estimates
in~\eqref{eq:ws-stability}. We use the weighted comparison
\eqref{eq:ws-weight-bounds} and the surplus drift
\eqref{eq:ws-surplus-derivative} from the general-rate analysis.

\xhdr{The positive-part potential.}
To isolate service beyond $a(t)$, define
\begin{equation}
 \psi(t,g):=1-e^{1-\omega(t)(g+1)},\qquad
 \Theta(t):=\sum_{i\in U_t}e^{\Gamma_i(t)}
                  (\psi(t,\Gamma_i(t))-\rho)_+.
 \label{eq:ws-positive-potential}
\end{equation}
Since $\psi(t,a(t))=\rho$, only unfinished jobs with
$\Gamma_i(t)>a(t)$ contribute to $\Theta(t)$.
On this region, the summand is
$\theta(t,g):=e^g(\psi(t,g)-\rho)$, and differentiation gives
\[
 \frac{\partial\theta}{\partial g}(t,g)-\theta(t,g)=w(t,g),\qquad
 \frac{\partial\theta}{\partial t}(t,g)=-(g+1)w(t,g).
\]
Its continuous drift is
$S_i(t)\frac{\partial\theta}{\partial g}
+\frac{\partial\theta}{\partial t}$, and completion removes the
summand at intensity $S_i(t)$. Combining these contributions gives
\begin{equation}
 \frac{d\E[\Theta(t)]}{dt}
 =\E\!\left[\sum_{i\in U_t:\,\Gamma_i(t)>a(t)}
       w(t,\Gamma_i(t))(S_i(t)-\Gamma_i(t)-1)\right].
 \label{eq:ws-theta-derivative}
\end{equation}
The positive-part chain rule contributes no additional term at a
threshold crossing, where the summand is continuous and zero.
Subtracting~\eqref{eq:ws-theta-derivative} from
\eqref{eq:ws-surplus-derivative} leaves the expression
in~\eqref{eq:ws-weight-bounds} with
$W_i(t)=w(t,\Gamma_i(t))\mathbf1_{\{\Gamma_i(t)\le a(t)\}}$.
Thus $v(t)-\E[\Theta(t)]$ is nondecreasing from zero, and
\begin{equation}
 0\le\E[\Theta(t)]\le v(t).
 \label{eq:ws-theta-bound}
\end{equation}

\xhdr{Two secant inequalities.}
Conditioning on $A_i(t)$ in~\eqref{eq:ws-counterfactual-identities}
gives
\begingroup
\allowdisplaybreaks
\begin{align}
 \E[\Gamma_i(t)]&=\E[1-e^{-A_i(t)}],
 &d_i(t)&=\E[(e^{-a(t)}-e^{-A_i(t)})_+],\nonumber\\
 \E[\Phi(t)]&=\sum_{i\in I}\E[\psi(t,A_i(t))],
 &\E[\Theta(t)]&=\sum_{i\in I}\E[(\psi(t,A_i(t))-\rho)_+].
 \label{eq:ws-counterfactual-potentials}
\end{align}
\endgroup
For example, conditional on $A_i(t)=A$, job $i$'s expected
contribution to $\Phi(t)$ is
$1-e^{-A}+e^{-A}q(t,A)=\psi(t,A)$.
For $\Theta(t)$, the survival probability $e^{-A}$ cancels the
factor $e^A$.

These identities reduce the desired estimates to bounds on
$1-e^{-A}$ in terms of $\psi(t,A)$ and its excess above $\rho$.
Fix $0<t\le1$, and express $1-e^{-A}$ as a function of
$z=\psi(t,A)$:
\[
 h_t(z):=1-\left(e^{\omega(t)-1}(1-z)\right)^{1/\omega(t)},
 \qquad q_0(t)\le z\le1.
\]
Since $\omega(t)\ge1$, this function is convex. Its values at
$q_0(t),\rho,1$ are $0,u(t),1$, respectively, so the consecutive
secant slopes are
\[
 c_1(t):=\frac{u(t)}{\rho-q_0(t)},\qquad
 c_2(t):=\frac{1-u(t)}{1-\rho}=\eta(t),\qquad
 c_1(t)\le c_2(t).
\]
The two secants therefore give, for every $z\in[q_0(t),1]$,
\begingroup
\allowdisplaybreaks
\begin{align}
 h_t(z)&\le c_1(t)(z-q_0(t))
             +(\eta(t)-c_1(t))(z-\rho)_+,\nonumber\\
 (h_t(z)-u(t))_+&\le\eta(t)(z-\rho)_+.
 \label{eq:ws-secants}
\end{align}
\endgroup
By~\eqref{eq:ws-surplus} and~\eqref{eq:ws-counterfactual-potentials},
\[
 \sum_{i\in I}\E[\psi(t,A_i(t))-q_0(t)]
 =v(t)+(\rho-q_0(t))\nu.
\]
Summing the first inequality in~\eqref{eq:ws-secants} and using
\eqref{eq:ws-theta-bound} yields
\[
 \gamma(t)\le u(t)\nu+c_1(t)v(t)
        +(\eta(t)-c_1(t))\E[\Theta(t)]
 \le u(t)\nu+\eta(t)v(t).
\]
The second inequality applies to
$d_i(t)=\E[(h_t(\psi(t,A_i(t)))-u(t))_+]$ and gives
$\sum_{i\in I}d_i(t)\le\eta(t)\E[\Theta(t)]\le\eta(t)v(t)$.
At $t=0$, both estimates hold directly.

\xhdr{The early-service bound.}
Concavity of $q(t,g)$ in $g$ gives
$q(t,g)\le q_0(t)+\frac{\partial q}{\partial g}(t,0)g$,
with $\frac{\partial q}{\partial g}(t,0)\ge0$.
The reward identity~\eqref{eq:intro-reward} gives
$\E[\sum_{i\in I}\chi_i(t)]=\gamma(t)$, while
$\sum_{i\in U_t}\Gamma_i(t)\le\Gamma(t)$. Hence
\[
 \E[\Phi(t)]
 \le\gamma(t)+q_0(t)(m-\gamma(t))
       +\frac{\partial q}{\partial g}(t,0)\gamma(t)
 =q_0(t)m+w_0(t)\gamma(t).
\]
Subtracting $q_0(t)(m-\nu)+\rho\nu$ proves
$v(t)\le w_0(t)\gamma(t)-k(t)\nu$, which is
\eqref{eq:ws-early-service} throughout $[0,1]$.
\end{proof}

\subsection{Truncating balanced server loads}
\label{app:proof-ws-truncation}

\begin{proof}[Proof of Lemma~\ref{lem:ws-capacity-truncation}]
Balancing prevents an augmenting path from recovering flow lost by
truncation: such a path would either improve the original optimum or
transfer load from a more heavily loaded server to a less heavily
loaded one.

Fix a demand realization $\z$, and write
$\y:=\Y^{\mathrm b}(\z)$ and $b_j:=\sum_{i\in I_j}y_{ij}$.
Reduce each server's load to $\min\{t,b_j\}$ without increasing
any edge allocation, and call the result $\widetilde\y$.
This allocation is feasible under server capacities $t$ and has
value $\sum_{j\in J}\min\{t,b_j\}$. We show that it is optimal.

Otherwise, a simple residual augmenting path for $\widetilde\y$
starts at a server $j_0$ with $b_{j_0}<t$ and ends at a job with
unused demand. Every reversed allocation edge has positive flow under
$\widetilde\y$ and hence under $\y$.
If the terminal job also has unused demand under $\y$, the same
path augments $\y$ under the original unit capacities, contradicting
its optimality.

The remaining case is that the terminal job was saturated under
$\y$ and lost flow from some server $j_1$ with $b_{j_1}>t$.
Append the reverse of that original positive-flow edge to the path.
If $j_1$ already occurs on the path, keep the prefix ending at its
first occurrence. The resulting alternating path transfers load from
$j_1$ to $j_0$, preserving every job total and every other server
total. For sufficiently small $\varepsilon>0$, the transfer is
feasible and changes the squared-load objective by
\[
 (b_{j_0}+\varepsilon)^2+(b_{j_1}-\varepsilon)^2-b_{j_0}^2-b_{j_1}^2
 =2\varepsilon(b_{j_0}-b_{j_1})+2\varepsilon^2<0,
\]
because $b_{j_0}<t<b_{j_1}$. This contradicts the choice of
$\Y^{\mathrm b}$, proving optimality of the truncated allocation.

Cumulative online service through time $t$ is feasible for demands
$\Z$ and server capacities $t$: each server supplies at most $t$,
and each job receives at most its demand because it receives no
service after completion. Thus
\[
 \Gamma(t)\le\sum_{j\in J}\min\{t,B_j\},\qquad
 \gamma(t)\le\sum_{j\in J}\E[\min\{t,B_j\}]
 \le\sum_{j\in J}\min\{t,p_j\}.
\]
The last inequality follows from concavity of $b\mapsto\min\{t,b\}$,
and proves~\eqref{eq:ws-capacity-profile}.
\end{proof}

\subsection{Witnesses for server activity}
\label{app:proof-ws-witness}

\begin{proof}[Proof of Lemma~\ref{lem:ws-witness}]
We first obtain enough total inclusion probability, then realize it
using subsets of two adjacent sizes. This controls the probability
that a witness contains a large-demand job while limiting how much
each job is charged across servers.

\xhdr{Available inclusion probabilities.}
For $A\subseteq I_j$ with $|A|=\ell$, offline feasibility gives
\[
 \sum_{i\in A}Y^{\mathrm b}_{ij}(\Z)
 \le\min\left\{1,\sum_{i\in A}Z_i\right\},\qquad
 \sum_{i\in A}p_{ij}\le b_\ell.
\]
For $\ell\ge1$, integrating the survival probability of the sum of
$\ell$ independent exponential demands yields
\[
 b_\ell=\int_0^1 e^{-x}\sum_{r=0}^{\ell-1}\frac{x^r}{r!}\,dx.
\]
This gives the stated values of $b_1,b_2,b_3$; the empty-set case
is $b_0=0$.

Fix $c$ as in the lemma and a server $j$, and put
$r_i:=\min\{1,cp_{ij}\}$ for $i\in I_j$.
Let $A:=\{i\in I_j:cp_{ij}\ge1\}$ and $\ell:=|A|$.
If $\ell\le3$, then
\[
 \sum_{i\in I_j}r_i
 =\ell+c\left(p_j-\sum_{i\in A}p_{ij}\right)
 \ge\ell+c(p_j-b_\ell)_+\ge\kappa(p_j,c).
\]
If $\ell\ge4$, the sum is at least $4>\kappa(p_j,c)$.

\xhdr{Constructing the witness.}
Trim $\mathbf r$ coordinatewise to $\mathbf x$ with
$\sum_{i\in I_j}x_i=\kappa$, where $\kappa:=\kappa(p_j,c)$.
The polytope
\[
 \left\{\mathbf x\in[0,1]^{I_j}:
       \lfloor\kappa\rfloor\le\sum_{i\in I_j}x_i
       \le\lceil\kappa\rceil\right\}
\]
has integral vertices. Indeed, two fractional coordinates admit a
small sum-preserving perturbation. With exactly one fractional
coordinate, the total is nonintegral and lies strictly between the
integer bounds, again permitting a perturbation.
Thus $\mathbf x$ is a convex combination of incidence vectors of
subsets of the two specified sizes.
Draw $\mathcal W_j$ from this combination independently of the
demands and the policy's internal randomization. Then
\[
 \Pr[i\in\mathcal W_j]=x_i\le r_i\le cp_{ij}
 \quad\forall i\in I_j,\qquad
 \E[|\mathcal W_j|]=\kappa.
\]

\xhdr{From witnesses to activity.}
Recall that $\ell_t(0)=0$ and $\ell_t(k)=1-u(t)^k$ at positive
integers $k$. Its interpolation is
\begin{equation}
 \ell_t(x)=(k+1-x)\ell_t(k)+(x-k)\ell_t(k+1),
 \qquad k\le x\le k+1,\quad k\in\mathbb Z_{\ge0}.
 \label{eq:ws-interpolation}
\end{equation}
The successive slopes are
$1-u(t),u(t)(1-u(t)),u(t)^2(1-u(t)),\ldots$,
so $\ell_t$ is nondecreasing and concave.
Conditioning on the witness and using independent demands gives
\[
 \Pr[\exists i\in\mathcal W_j:Z_i>a(t)]
 =\E[\ell_t(|\mathcal W_j|)]=\ell_t(\kappa).
\]
The last equality uses the two adjacent witness sizes and their
mean $\kappa$; the identity also covers the empty witness.

If this event occurs but server $j$ is inactive, a selected job
with demand above $a(t)$ has already completed.
The union bound and independence of the witness from the policy's
execution therefore give
\[
 \Pr[I_j\cap U_t\ne\varnothing]
 \ge\ell_t(\kappa)-\sum_{i\in I_j}x_i d_i(t)
 \ge\ell_t(\kappa)-c\sum_{i\in I_j}p_{ij}d_i(t).
\]
Summing over servers, the total subtracted term is at most
\[
 c\sum_{j\in J}\sum_{i\in I_j}p_{ij}d_i(t)
 =c\sum_{i\in I}p_i d_i(t)
 \le c\sum_{i\in I}d_i(t)\le c\eta(t)v(t).
\]
Here $p_i\le1$ follows from offline feasibility in expectation,
and the final inequality is~\eqref{eq:ws-stability}.
Under~\eqref{eq:intro-full-capacity}, the activity identity
\eqref{eq:ws-activity-identity} now proves
\eqref{eq:ws-witness-activity}.
\end{proof}

\subsection{Finite reduction and certified evaluation}
\label{app:ws-certificate}

The scalar comparison~\eqref{eq:ws-scalar-certificate} reduces
Theorem~\ref{thm:ws-activity} to a lower bound on
$\inf_{0<p\le1}f(p)/p$. We reduce this continuum of values to five
evaluations and one uniform estimate near zero, then certify the
result using interval arithmetic.

Use the following coefficient on $[0,T]$, where $T=0.768731$ and
$t_0=0.033037$. All displayed terminating decimals denote exact
rational values.
\begin{center}
\begin{tabular}{@{}cc@{}}
\toprule
Time interval & $c(t)$\\
\midrule
$[0,0.061177)$ & $2.718282$\\
$[0.061177,0.245227)$ & $3.784422$\\
$[0.245227,0.400578)$ & $9.648940$\\
$[0.400578,0.703137)$ & $12.453083$\\
$[0.703137,0.768731]$ & $42.850544$\\
\bottomrule
\end{tabular}
\end{center}
Each listed coefficient satisfies $3+c(t)(1-b_3)<4$, so
$\kappa(p,c(t))<4$ for every $p\in[0,1]$.
Write
\[
 f_0(p):=\int_0^T\ell_t(\kappa(p,c(t)))\,dt,
\]
and retain $r(t)=c(t)\eta(t)$, $f$, and $d_\star$ from
Section~\ref{subsec:ws-certificate}.
Servers with $p_j=0$ contribute $f(0)=0$ and require no division.

\xhdr{Reduction to finitely many values.}
On each interval with consecutive endpoints in
$\{0,b_1,b_2,b_3,1\}$, every function
$\ell+c(p-b_\ell)_+$, $\ell\in\{0,1,2,3\}$, is affine in $p$.
Their minimum $\kappa(p,c)$ is therefore concave on that interval.
Since $\ell_t$ is concave and nondecreasing, composition and
integration show that $f_0$ is concave on each such interval.
Define
\[
 y_0:=\int_0^{t_0}r(t)w_0(t)\,dt,\qquad
 j_0:=\int_0^{t_0}t r(t)w_0(t)\,dt,\qquad
 z_0:=\int_0^{t_0}r(t)k(t)\,dt.
\]
For $p\ge t_0$, the early-service correction is affine:
$f(p)=f_0(p)-j_0+z_0p$.
Thus $f$ is concave between consecutive points in
$\{t_0,b_1,b_2,b_3,1\}$. A lower bound $f(p)\ge bp$ at both
endpoints extends throughout each interval by concavity.

For $0<p\le t_0<b_1$, concavity of $f_0$ and $f_0(0)=0$ give
$f_0(p)\ge p f_0(t_0)/t_0$. Since $\min\{t,p\}\le p$,
\[
 \frac{f(p)}p\ge\frac{f_0(t_0)}{t_0}-y_0+z_0.
\]
Consequently, a valid lower bound on $\inf_{0<p\le1}f(p)/p$ is
\begin{equation}
 b_\star:=\min\left\{
   \frac{f_0(t_0)}{t_0}-y_0+z_0,\quad
   \min_{p\in\{t_0,b_1,b_2,b_3,1\}}
       \left(\frac{f_0(p)-j_0}{p}+z_0\right)
                  \right\}.
 \label{eq:ws-finite-certificate}
\end{equation}

\xhdr{Certified integration.}
The accompanying program \texttt{certify\_profile\_gain.py}, run with
\texttt{--grid 16384}, evaluates~\eqref{eq:ws-finite-certificate}
using interval arithmetic with $60$ decimal digits. The interval
endpoints and coefficients are parsed as exact rational inputs and
enclosed with outward rounding. We describe the integration bounds
to make the certificate reproducible.

On a coefficient interval $[\alpha,\beta]$, $c$ and
$\kappa(p,c)$ are constant. By the binomial formula, the integrals
of $1-u(t)^k$ for $1\le k\le4$ reduce to integrals of
$e^{-n e^t}$ for $1\le n\le4$. A Taylor expansion of degree $100$
gives
\begingroup
\allowdisplaybreaks
\begin{align*}
 \int_\alpha^\beta e^{-n e^t}\,dt
 &=(\beta-\alpha)
   +\sum_{h=1}^{100}\frac{(-n)^h(e^{h\beta}-e^{h\alpha})}{h!\,h}
   +\varepsilon_{n,\alpha,\beta},\\
 |\varepsilon_{n,\alpha,\beta}|
 &\le\frac{(\beta-\alpha)(n e^\beta)^{101}}{101!}.
\end{align*}
\endgroup
The error bound follows from the Lagrange remainder for $e^{-x}$
on $x\ge0$.
The concave interpolation $\ell_t$ is the minimum of its extended
segment lines. Since $\kappa(p,c)$ is constant on each coefficient
interval, the active segment is the same throughout the integral.
Interval enclosures of the minima of the integrated lines therefore
enclose $f_0(p)$, including when an interval overlaps a segment
boundary. Since $r(t)=c(t)e^e e^{-e^t}$, the same integration bounds
also enclose $d_\star$.

For the early integrals, $c(t)$ is constant on $[0,t_0]$.
The logarithmic derivative of $r(t)w_0(t)$ is
$e^{1-t}-e^t-1>0$ there, so both $r(t)w_0(t)$ and
$t r(t)w_0(t)$ are increasing. Since $w_0$ is increasing and
$k(t)=\int_0^t w_0(s)\,ds$, we have $k(t)\le t_0w_0(t_0)$.
The inequality $w_0(0)>e^{t_0}t_0w_0(t_0)$ then gives
\[
 \frac{d(r(t)k(t))}{dt}=r(t)(w_0(t)-e^t k(t))>0,
\]
so left and right endpoint sums on $16384$ equal subintervals
give rigorous lower and upper bounds for $y_0,j_0,z_0$.

\xhdr{Certified gain.}
The resulting enclosures, widened outward for display, are
\begin{center}
\begin{tabular}{@{}lll@{}}
\toprule
Quantity & Lower endpoint & Upper endpoint\\
\midrule
$b_\star$ & $0.7086025467158759$ & $0.7086035392511563$\\
$u(T)$ & $0.6855805161062978$ & $0.6855805161062979$\\
$d_\star$ & $26.55240724543765$ & $26.55240724543766$\\
$(b_\star-u(T))/d_\star$ & $0.0008670411837530$ & $0.0008670785639903$\\
\bottomrule
\end{tabular}
\end{center}
The certified lower endpoint exceeds $0.00086704118$.
Substitution into~\eqref{eq:ws-scalar-certificate} proves the gain
in Theorem~\ref{thm:ws-activity}.
\section{Proofs Omitted from Section~\ref{sec:balanced-flow}}
\label{app:balanced-flow}

\subsection{Nested tight sets}
\label{app:cbf-nested}

\begin{proof}[Proof of Lemma~\ref{lem:cbf-nested}]
The normalized rate $r_i=y_i/b_i$ is the marginal cost of allocating
service to job $i$. Optimality therefore requires each server to
serve neighbors of minimum marginal cost.

For necessity, suppose $y_{ij}>0$ and $r_i>r_k$ for some
$k\in U_j$. Moving a sufficiently small amount of server $j$'s
allocation from $i$ to $k$ preserves feasibility and has directional
derivative $r_k-r_i<0$, contradicting optimality.

For sufficiency, suppose~\eqref{eq:cbf-min-ratio} holds, and let
$\widetilde{\y}$ be any feasible routing. Each server's current
allocation minimizes its contribution to the linearized objective,
so
\[
 \sum_{i\in U}r_i(\widetilde y_i-y_i)
 =\sum_{j\in J(U)}\sum_{i\in U_j}
       r_i(\widetilde y_{ij}-y_{ij})\ge0.
\]
Convexity of the objective implies that $\y$ is optimal.

Finally, every server in $J(L_c)$ has a neighbor with normalized
rate below $c$. By~\eqref{eq:cbf-min-ratio}, all its positive
allocations go to jobs in $L_c$. Hence it devotes its entire
capacity to $L_c$, giving $y(L_c)=\lam(J(L_c))$.
\end{proof}

\subsection{The shortfall and full-capacity conditions}
\label{app:cbf-sc}

\begin{proof}[Proof of Lemma~\ref{lem:cbf-sc}]
At each update, the fixed measurable routing rule uses only the
observed unfinished set and cumulative service. The resulting rates
are nonnegative and feasible, and completed jobs receive no further
service. There are finitely many updates, so these constant routings
define an admissible execution. The server equalities
in~\eqref{eq:cbf-program} ensure~\eqref{eq:intro-full-capacity}
throughout each phase, during which the unfinished set is unchanged.

To verify~\eqref{eq:intro-shortfall-condition}, we use the fact that
the evolving positive-shortfall set remains tight.
Fix $t\in[\tau,\sigma)$ within a phase and put $h:=t-\tau<1$.
Constant service gives $\widehat Z_i(t)=b_i+hy_i$ for $i\in U$.
Thus $\widehat Z_i(t)>y_i$ is equivalent to
$r_i<1/(1-h)$, proving~\eqref{eq:cbf-phase-sublevel}.
Lemma~\ref{lem:cbf-nested} makes $D_t$ tight, so the offline deficit
formula~\eqref{eq:intro-deficit} gives
\[
 Q(t)=\sum_{i\in D_t}\widehat Z_i(t)-y(D_t)
 =\sum_{i\in D_t}\widehat Z_i(t)-\lam(J(D_t))
 \le d_G(\widehat{\Z}(t)).
\]
If no job remains, the same inequality holds because $Q(t)=0$.

The function $d_G$ is convex, being a maximum of affine functions.
Moreover, $\widehat{\Z}(t)=\E[\Z\mid\cF_t]$ is the full posterior
mean vector; its completed coordinates equal the observed demands.
Conditional Jensen therefore gives
$d_G(\widehat{\Z}(t))\le\E[d_G(\Z)\mid\cF_t]$.
Taking expectations proves
$\E[Q(t)]\le\E[d_G(\Z)]=m-\nu$, which is
\eqref{eq:intro-shortfall-condition}.
\end{proof}

\subsection{Exact balanced-flow computation}
\label{app:cbf-proofs}

Fix a nonempty unfinished set $U$ and positive weights
$(b_i)_{i\in U}$. The feasible set in~\eqref{eq:cbf-program} is
nonempty because every active server has an unfinished neighbor.
It is compact because each edge rate lies between zero and its
server's capacity. An optimum therefore exists. The feasible
job-rate vectors form a convex set, and strict convexity of the
objective in $(y_i)_{i\in U}$ makes the optimal job-rate vector unique.

To compute a routing, we build groups in increasing order of their
normalized rates. The first group has the smallest ratio of available
neighboring capacity to total weight. Removing this group and its
servers exposes the next ratio. This construction enforces the
minimum-ratio property of Lemma~\ref{lem:cbf-nested}.

\xhdr{Finding a minimum-density group.}
Work on the remaining graph, with job set $R$, server set $K$, and
the original weights $b_i$. Initially $R=U$ and $K=J(U)$. Write
\[
 b(A):=\sum_{i\in A}b_i,\qquad
 f(A):=\sum_{j\in K:\,I_j\cap A\ne\varnothing}\lam_j
 \qquad(A\subseteq R).
\]
The coverage function $f$ is submodular. We seek the inclusionwise
largest nonempty set minimizing $f(A)/b(A)$.

Start with $q=f(R)/b(R)$. Minimize $f(A)-qb(A)$ over
$A\subseteq R$, choosing the inclusionwise largest minimizer $A$.
One min-cut computation suffices: use source-to-job capacities
$qb_i$, job-to-server capacities $qb(R)+f(R)+1$, and
server-to-sink capacities $\lam_j$. No minimum cut crosses a
job-to-server arc. For source-side job set $A$, the minimum possible
cut value is
\[
 qb(R\setminus A)+f(A)=qb(R)+f(A)-qb(A).
\]
The largest source-side minimum cut is the complement of the
vertices that can reach the sink in a maximum-flow residual graph.
Its job set is the required largest minimizer.

If the minimum is zero, stop. Otherwise it is negative; replace
$q$ by $f(A)/b(A)$ and repeat. Every trial ratio is the density of
a nonempty set, so some nonempty set has objective zero and the
minimum is always nonpositive. Thus the stopping rule returns a
nonempty minimum-density set, while every update decreases $q$
strictly.

\xhdr{Bounding the number of min cuts.}
The minimizing sets shrink as $q$ decreases. To see this, let
$q>\widetilde q$, and let $A$ and $B$ minimize $f-qb$ and
$f-\widetilde q\,b$, respectively. Submodularity gives
\begingroup
\allowdisplaybreaks
\begin{align*}
 &[f(A)-qb(A)]+[f(B)-\widetilde q\,b(B)]\\
 &\qquad{}-[f(A\cup B)-qb(A\cup B)]
           -[f(A\cap B)-\widetilde q\,b(A\cap B)]
 \ge(q-\widetilde q)b(B\setminus A).
\end{align*}
\endgroup
Optimality makes the left side nonpositive. Since all weights are
positive, $B\subseteq A$. After a ratio update, the preceding set
has objective zero, so a subsequent negative minimizer is a proper
subset. Therefore at most $|R|+1$ min-cut computations are needed.

\xhdr{Routing and removing a group.}
At termination, $f(B)\ge qb(B)$ for every $B\subseteq R$, and the
selected set $A$ satisfies $f(A)=qb(A)$. Hence
$q=\min_{B\ne\varnothing}f(B)/b(B)$.
The inequalities $qb(B)\le f(B)$ for $B\subseteq A$ are precisely
the flow feasibility conditions for giving each $i\in A$ rate
$qb_i$ from its remaining neighboring servers. Equality in total
exhausts every such server. Compute this routing by a maximum flow,
then remove $A$ and all its incident servers and repeat until no job
remains. If $q=0$, the group has zero available neighboring capacity
and receives no service.

For a nonempty set $B\subseteq R\setminus A$, its remaining
neighboring capacity is
\[
 \widetilde f(B)=f(A\cup B)-f(A)>qb(B).
\]
A smaller value would contradict the minimality of $q$, and equality
would make $A\cup B$ a larger minimum-density set. Thus successive
groups have strictly increasing normalized rates. A server removed
with a group has no neighbor in an earlier group and allocates
service only within its own group. Its positive allocations
therefore go to minimum-ratio neighbors in the complete routing.
Lemma~\ref{lem:cbf-nested} proves optimality.

\xhdr{Running time and routing selection.}
There are at most $m$ groups, each requiring at most $m+1$ min cuts
and one routing flow. Thus one balanced-flow solve uses $O(m^2)$
max-flow/min-cut computations on networks with $O(m+n)$ vertices
and $O(|E|+m+n)$ arcs. This gives polynomial running time in the
real-arithmetic model.
Fix vertex and edge orders and use deterministic shortest-augmenting-path
flow computations. The resulting finite construction uses only
comparisons and continuous operations, so its selected routing is
a measurable function of the input weights. This supplies the fixed
routing rule used by $\mathsf{CBF}$.

\section{Proofs Omitted from Section~\ref{sec:virtual-posterior}}
\label{app:virtual-posterior}

\subsection{Full capacity and a shortfall counterexample}
\label{app:vpa-sc-counterexample}

\begin{proof}[Proof of Lemma~\ref{lem:vpa-scope}]
\xhdr{Part (1): feasibility and full capacity.}
For each active physical server, offline feasibility gives
\[
 0\le B_j(t)\le\sum_{i\in I_j}P_{ij}^{\mathrm v}(t)
 \le\E\!\left[\sum_{i\in I_j}Y_{ij}(\Z)
                    \,\middle|\,\cF_t^{\mathrm v}\right]
 \le\lam_j.
\]
The nonnegative top-up has total $\lam_j-B_j(t)$ and is supported
on physically unfinished jobs. Thus physical rates are feasible and
satisfy~\eqref{eq:intro-full-capacity}.

\xhdr{Part (2): a shortfall counterexample.}
We give one job extra physical service and then withdraw its top-up.
If the job remains unfinished, its physical history implies a larger
posterior mean demand, while its rate falls back to the virtual
posterior. We first explain the resulting rates and then show that
the discrepancy violates~\eqref{eq:intro-shortfall-condition}.

Consider two jobs, each adjacent to the same four unit-rate servers.
At every server, assign all spare capacity to job $1$ before
$t_\star:=1/4$ and to job $2$ from $t_\star$ onward. If the preferred job is
physically complete, assign the spare capacity to the other
unfinished job. The choice of recipient uses only the time and
physical completion history, so this is an admissible top-up rule.

\begin{figure}[htbp]
\centering
\begin{minipage}[c]{0.28\linewidth}
\centering
\begin{tikzpicture}[x=0.95cm,y=0.95cm,
  every node/.style={font=\small},
  vpasrv/.style={draw,rectangle,fill=black!5,minimum size=5.5mm,inner sep=1pt},
  vpajob/.style={draw,circle,minimum size=6mm,inner sep=1pt}]
\node at (1.2,2.35) {Unit-rate servers};
\foreach \x/\j in {0/1,0.8/2,1.6/3,2.4/4}
  \node[vpasrv] (s\j) at (\x,1.8) {$j_{\j}$};
\node[vpajob] (i1) at (0.45,0) {$1$};
\node[vpajob] (i2) at (1.95,0) {$2$};
\foreach \j in {1,2,3,4}{
  \draw[thin] (s\j) -- (i1);
  \draw[thin] (s\j) -- (i2);
}
\node at (1.2,-0.55) {Jobs};
\end{tikzpicture}
\end{minipage}\hfill
\begin{minipage}[c]{0.69\linewidth}
\centering
\small
\setlength{\tabcolsep}{5pt}
\renewcommand{\arraystretch}{1.3}
\begin{tabular}{@{}lcc@{}}
\toprule
Rates from server $j$ & To job $1$ & To job $2$\\
\midrule
Virtual & $P_{1j}^{\mathrm v}$ & $P_{2j}^{\mathrm v}$\\
Physical, $t<t_\star$ & $1-P_{2j}^{\mathrm v}$ & $P_{2j}^{\mathrm v}$\\
Physical, $t\ge t_\star$ & $P_{1j}^{\mathrm v}$ & $1-P_{1j}^{\mathrm v}$\\
\bottomrule
\end{tabular}
\end{minipage}
\caption{The two-job example and its service rates before each 
physical completion. All posterior rates in the table are evaluated
at time $t$. Each server preserves both virtual rates and gives its
spare capacity to job $1$ before $t_\star=1/4$, then to job $2$.}
\label{fig:vpa-counterexample}
\end{figure}

\xhdr{Virtual and physical rates.}
Before either physical completion, neither virtual job has completed,
by Theorem~\ref{thm:vpa-dominance}. Put
$g_i=\Gamma_i^{\mathrm v}(t)$ for $i=1,2$.
Conditional on $\cF_t^{\mathrm v}$, the demands are $g_i+X_i$,
where $X_1,X_2$ are independent $\operatorname{Exp}(1)$ variables.
Thus the actual virtual edge rates are
$S_{ij}^{\mathrm v}(t)=P_{ij}^{\mathrm v}(t)$, with
\begin{equation}
 P_{ij}^{\mathrm v}(t)
 =\int_0^\infty\!\int_0^\infty
   Y_{ij}(g_1+x_1,g_2+x_2)e^{-x_1-x_2}\,dx_1\,dx_2.
 \label{eq:vpa-example-posterior}
\end{equation}
These expectations use virtual attained service, even though the
physical controller has additional observations.

At each server $j$, the spare capacity is
$1-P_{1j}^{\mathrm v}(t)-P_{2j}^{\mathrm v}(t)\ge0$.
Adding it to job $1$ before the switch gives
$P_{1j}^{\mathrm v}(t)+(1-P_{1j}^{\mathrm v}(t)-P_{2j}^{\mathrm v}(t))
=1-P_{2j}^{\mathrm v}(t)$, while job $2$ keeps its virtual rate.
After the switch, the roles reverse, giving the physical rates in
Figure~\ref{fig:vpa-counterexample}.

When a job completes physically, its physical service stops; if the
other job remains unfinished, every server serves it at unit rate.
The simulator stores the revealed demand. If the completed job is
still virtually unfinished, its copy continues receiving service,
and the virtual controller is notified only when virtual service
reaches that demand. This illustrates why the two histories differ.

\xhdr{A bound on virtual service.}
For a virtually unfinished job, feasibility and memorylessness give
$P_i^{\mathrm v}(t)\le\E[Z_i\mid\cF_t^{\mathrm v}]
=1+\Gamma_i^{\mathrm v}(t)$.
The same rate bound holds after completion because
$P_i^{\mathrm v}(t)=0$. Gronwall's inequality therefore gives
\begin{equation}
 \Gamma_i^{\mathrm v}(t)\le e^t-1,\qquad
 P_i^{\mathrm v}(t)\le e^t
 \quad\forall i\in I,\quad\forall t\in[0,1].
 \label{eq:vpa-reference-envelope}
\end{equation}
These bounds use only feasibility of the virtual reference and also
hold on general-rate instances.

\xhdr{Physical shortfall after the switch.}
Let $\mathcal E_t$ be the event that neither job has completed
physically by time $t$. Until the first physical completion, all four
servers remain active and total completion intensity is $4$, so
$\Pr[\mathcal E_t]=e^{-4t}$.
For $t\ge t_\star$, summing the edge rates on $\mathcal E_t$ gives
\[
 S_1^{\mathrm{ph}}(u)=4-P_2^{\mathrm v}(u),\qquad
 S_2^{\mathrm{ph}}(u)=P_2^{\mathrm v}(u)
 \quad\text{for }0\le u<t_\star.
\]
Consequently,
\[
 \Gamma_1^{\mathrm{ph}}(t_\star)
 =1-\Gamma_2^{\mathrm v}(t_\star)\ge2-e^{1/4}.
\]
After the switch, job $1$ receives no top-up on $\mathcal E_t$,
so $S_1^{\mathrm{ph}}(t)=P_1^{\mathrm v}(t)\le e^t$.
Its cumulative service is nondecreasing, giving
\[
 1+\Gamma_1^{\mathrm{ph}}(t)-S_1^{\mathrm{ph}}(t)
 \ge3-e^{1/4}-e^t.
\]
The physical posterior mean of this unfinished job is
$1+\Gamma_1^{\mathrm{ph}}(t)$, conditional on
$\cF_t^{\mathrm{ph}}$. Hence
\begin{equation}
 \E[Q^{\mathrm{ph}}(t)]
 \ge e^{-4t}\bigl(3-e^{1/4}-e^t\bigr)_+
 \quad\forall t\in[t_\star,1].
 \label{eq:vpa-sc-violation-bound}
\end{equation}

\xhdr{Comparison with the offline deficit.}
On this graph $V_G(\Z)=\min\{Z_1+Z_2,4\}$, and $Z_1+Z_2$ has
survival function $e^{-z}(1+z)$. Thus
\begin{equation}
 m-\nu=\E[(Z_1+Z_2-4)_+]
       =\int_4^\infty e^{-z}(1+z)\,dz=6e^{-4}.
 \label{eq:vpa-counterexample-deficit}
\end{equation}
At $t=t_\star$, the lower bound
in~\eqref{eq:vpa-sc-violation-bound} is strictly larger:
\[
 e^{-1}(3-2e^{1/4})>\frac1{3e}>6e^{-4}.
\]
The first inequality uses $e^{1/4}<4/3$; the second uses
$e>8/3$, which implies $e^3>18$.
By continuity, the lower bound exceeds $m-\nu$ throughout a
nonempty interval immediately after $t_\star$. Thus
\eqref{eq:intro-shortfall-condition} fails on that interval.

The calculation used only reference feasibility and the offline
optimum value, proving part~(2) for any optimal virtual reference.
\end{proof}


\subsection{Admissibility and instancewise dominance}
\label{app:proof-vpa-dominance}

\begin{proof}[Proof of Theorem~\ref{thm:vpa-dominance}]
We first compare the two executions on a common demand vector, then
show how the physical controller can generate every virtual
completion notification. Feasibility and full capacity were verified
in part~(1) of Lemma~\ref{lem:vpa-scope}.

Construct an ordinary virtual $\mathsf{PA}$ execution on $\Z$,
restricted to its own history, and the physical execution with the
same demands. While job $i$ is physically unfinished,
\[
 S_i^{\mathrm{ph}}(t)=P_i^{\mathrm v}(t)+\sum_{j\in J_i}R_{ij}(t)
 \ge P_i^{\mathrm v}(t).
\]
Thus $\Gamma_i^{\mathrm{ph}}-\Gamma_i^{\mathrm v}$ is nondecreasing
from zero up to physical completion. Thereafter,
$\Gamma_i^{\mathrm{ph}}=Z_i\ge\Gamma_i^{\mathrm v}$.
This proves cumulative-service dominance throughout the horizon and
implies that physical completion occurs no later than virtual
completion, establishing~\eqref{eq:vpa-pathwise}.

At a physical completion, the simulator learns
$Z_i=\Gamma_i^{\mathrm{ph}}$ and stores it. A virtually unfinished
job whose physical counterpart remains unfinished cannot complete
first. For a physically completed job, the simulator knows its demand
and releases the virtual completion when virtual service reaches that
value. The virtual controller receives neither the earlier physical
completion time nor the revealed demand before this notification.
Every notification can therefore be generated from physical
observations. Together with the admissible top-up rule and zero
service after physical completion, this proves admissibility.

The simulated virtual process uses precisely the reference, rates,
and completion thresholds of ordinary $\mathsf{PA}$ on $\Z$, so it
has the same law. Taking expectations in~\eqref{eq:vpa-pathwise}
proves instancewise reward dominance in scheduling. The online
correspondence preserves each policy's expected reward and therefore
transfers this comparison to Poisson matching.
\end{proof}

\subsection{Completion-gap stability}
\label{app:proof-vpa-gap}

\begin{proof}[Proof of Lemma~\ref{lem:vpa-gap}]
Only virtual service devoted to jobs already completed physically
can reduce the expected completion lead. We bound this loss using
the virtual rate bound~\eqref{eq:vpa-reference-envelope}.

Let
\[
 K_t:=\{i\in I:\chi_i^{\mathrm{ph}}(t)=1,\ \chi_i^{\mathrm v}(t)=0\}.
\]
Dominance gives $U_t^{\mathrm v}=U_t^{\mathrm{ph}}\mathbin{\dot\cup}K_t$
and $N_{\mathrm{gap}}(t)=|K_t|$.
Since expected cumulative service equals expected completions for
each process, $n_{\mathrm{gap}}=\gamma^{\mathrm{ph}}-\gamma^{\mathrm v}$.
Differentiating these expected service integrals gives
\begingroup
\allowdisplaybreaks
\begin{align*}
 \frac{d n_{\mathrm{gap}}(t)}{dt}
 &=\E\!\left[\sum_{i\in I}S_i^{\mathrm{ph}}(t)
                     -\sum_{i\in I}P_i^{\mathrm v}(t)\right]\\
 &=\E\!\left[\sum_{i\in U_t^{\mathrm{ph}}}
            \bigl(S_i^{\mathrm{ph}}(t)-P_i^{\mathrm v}(t)\bigr)
                 -\sum_{i\in K_t}P_i^{\mathrm v}(t)\right]
 \ge-e^t\E[|K_t|]=-e^t n_{\mathrm{gap}}(t).
\end{align*}
\endgroup
The first sum in the second line consists of nonnegative top-up
rates, and each job in $K_t$ has virtual rate at most $e^t$.
Since $\frac{d\eta(t)}{dt}=-e^t\eta(t)$, the displayed inequality
makes $n_{\mathrm{gap}}/\eta$ nondecreasing.
Here~\eqref{eq:intro-reward} is applied separately to each
execution, and we subtract only unconditional expected rates.
We do not condition virtual completion intensities on the physical
history, which already reveals the demands of jobs in $K_t$.

A virtually completed job satisfies
$Z_i=\Gamma_i^{\mathrm v}(t)\le a(t)$. Therefore
\[
 \mathbf1_{\{\chi_i^{\mathrm{ph}}(t)=1,\ Z_i>a(t)\}}
 \le\chi_i^{\mathrm{ph}}(t)-\chi_i^{\mathrm v}(t).
\]
Summing over jobs and taking expectations proves
\eqref{eq:vpa-large-completions}.
\end{proof}

\subsection{The physical comparison surplus}
\label{app:proof-ws-vpa-surplus}

\begin{proof}[Proof of Lemma~\ref{lem:ws-vpa-surplus}]
The same expected completion gap accounts for both additional
physical service and physical completions above the comparison
threshold. We verify that its discounted value transfers each
required bound.

\xhdr{Monotonicity and endpoint.}
Virtual $\mathsf{PA}$ satisfies~\eqref{eq:intro-shortfall-condition}
on its own history by Lemma~\ref{lem:pa-shortfall}. Hence its
surplus $v^{\mathrm v}$ is nondecreasing, starts at zero, and
satisfies Lemma~\ref{lem:ws-sc-stability}.
Lemma~\ref{lem:vpa-gap} makes $n_{\mathrm{gap}}/\eta$ nondecreasing
as well. Both terms in~\eqref{eq:vpa-surplus} start at zero, so
$v^{\mathrm{ph}}$ is nondecreasing and starts at zero.
Using $\eta(1)=1$ gives
\[
 v^{\mathrm{ph}}(1)
 =\gamma^{\mathrm v}(1)-\rho\nu+n_{\mathrm{gap}}(1)
 =\gamma^{\mathrm{ph}}(1)-\rho\nu.
\]

\xhdr{Service and completions.}
The virtual service estimate yields
\[
 \gamma^{\mathrm{ph}}(t)=\gamma^{\mathrm v}(t)+n_{\mathrm{gap}}(t)
 \le u(t)\nu+\eta(t)v^{\mathrm v}(t)+n_{\mathrm{gap}}(t)
 =u(t)\nu+\eta(t)v^{\mathrm{ph}}(t).
\]
Moreover, Lemma~\ref{lem:vpa-gap} and $v^{\mathrm v}(t)\ge0$ give
\[
 \sum_{i\in I}\Pr[\chi_i^{\mathrm{ph}}(t)=1,\ Z_i>a(t)]
 \le n_{\mathrm{gap}}(t)\le\eta(t)v^{\mathrm{ph}}(t).
\]
These are the two inequalities in~\eqref{eq:ws-stability} for the
physical process.

\xhdr{The early-service bound.}
The function
\[
 \log(\eta(t)w_0(t))=2-t+e-e^t-e^{1-t}
\]
is concave on $[0,1]$ and has endpoint values $1$ and $0$.
It is therefore at least $1-t\ge0$, giving $1/\eta(t)\le w_0(t)$.
The virtual early-service estimate and $n_{\mathrm{gap}}(t)\ge0$
now imply
\begingroup
\allowdisplaybreaks
\begin{align*}
 v^{\mathrm{ph}}(t)
 &\le w_0(t)\gamma^{\mathrm v}(t)-k(t)\nu
       +\frac{n_{\mathrm{gap}}(t)}{\eta(t)}
 \le w_0(t)\gamma^{\mathrm{ph}}(t)-k(t)\nu.
\end{align*}
\endgroup
This proves~\eqref{eq:ws-early-service}. The argument uses
\eqref{eq:intro-shortfall-condition} only for the virtual process.
\end{proof}

\section{Proofs Omitted from Section~\ref{sec:integral-hardness}}
\label{app:integral-hardness}

\subsection{The offline benchmark}
\label{app:ih-offline}

\begin{proof}[Proof of Lemma~\ref{ih:offline}]
An offline optimum can reserve the more flexible arrivals for jobs
that cannot be served privately or locally. Indeed, if a job has a
private arrival but is matched to a local or universal arrival,
replace that match by the private arrival. If it is unmatched, use
the private arrival directly. After matching every such job, apply
the same exchange within each block to use local arrivals before
universal arrivals. These exchanges never decrease the matching size.

Let $D_b$ count the jobs in block $b$ not covered by private or local
arrivals.
These counts are independent, each distributed as
$(\operatorname{Bin}(h,e^{-1})-\operatorname{Pois}(1))_+$ with
independent binomial and Poisson terms. The universal arrival count
$N_{\mathrm u}\sim\Pois(\lfloor\beta\ell\rfloor)$ is independent of
the residuals, so the maximum matching size is
\[
 h\ell-\left(\sum_{b=1}^{\ell}D_b-N_{\mathrm u}\right)_+.
\]
The averages $\ell^{-1}\sum_bD_b$ and $N_{\mathrm u}/\ell$
converge in $L^1$ to $\beta_*(h)$ and $\beta$, respectively. Since the
positive-part map is $1$-Lipschitz, taking expectations proves
\eqref{ih:offline-limit}.
\end{proof}

\subsection{Optimality of largest-block-first}
\label{app:ih-lbf}

\begin{proof}[Proof of Lemma~\ref{ih:lbf-optimality}]
We compare remaining-count vectors in an order that favors balanced
blocks. A universal arrival assigned to a largest block makes the
greatest possible improvement in this order, and the private and local
arrivals preserve it.

The numbers of unmatched jobs in the blocks form a sufficient control
state. Future Poisson arrivals are independent of the observed history;
within a block, unmatched jobs have interchangeable private arrival
processes and the same local and universal neighbors.
In a block with $r>0$ unmatched jobs, useful private opportunities
arrive at rate $r$, and local opportunities arrive at rate one.
Universal opportunities have total rate $\lfloor\beta\ell\rfloor$.

\xhdr{The comparison order.}
For $\mathbf x\in\mathbb Z_{\ge0}^{\ell}$ and
$c\in\mathbb Z_{\ge0}$, put
$H_c(\mathbf x):=\sum_b(x_b-c)_+$, the number of jobs above
level $c$ across all blocks. Write $\mathbf x\preceq\mathbf y$ if
$H_c(\mathbf x)\le H_c(\mathbf y)$ for every $c$.
Equivalently, the sum of the largest $s$ coordinates of $\mathbf x$
is at most that of $\mathbf y$ for every $s$; this is weak
majorization.
Let $\mathsf D\mathbf x$ delete one unit from a largest positive
coordinate, with $\mathsf D\mathbf0=\mathbf0$. Then
\begin{equation}
 H_c(\mathsf D\mathbf x)=(H_c(\mathbf x)-1)_+.
 \label{ih:hinge-deletion}
\end{equation}
Any single coordinate deletion reduces $H_c$ by at most one.
Thus, whenever $\mathbf x\preceq\mathbf y$,
$\mathsf D\mathbf x\preceq\widetilde{\mathbf y}$ for every
$\widetilde{\mathbf y}$ obtained from $\mathbf y$ by a feasible
single deletion or by no deletion.

\xhdr{Private and local transitions.}
We first consider the kernels that accept every useful private or
local arrival. Integer weak majorization is generated by permutations,
coordinate decreases, and balancing moves
\[
 \mathbf x=(r-1,s+1,\ldots),\qquad
 \mathbf y=(r,s,\ldots),\qquad r\ge s+2.
\]
To verify this, sort $\mathbf x,\mathbf y$ in decreasing order and
delete units from the smallest positive coordinates of $\mathbf y$
until its total agrees with that of $\mathbf x$. Its largest-$s$
prefix then has sum $\min\{\sum_{b=1}^s y_b,\sum_bx_b\}$, which is at least
$\sum_{b=1}^s x_b$. For equal totals, transfer one unit from the
first coordinate above its target to the first later coordinate
below its target. The two values differ by at least two, and every
affected prefix has surplus at least one. Sorting and repeating
reaches $\mathbf x$: each transfer preserves majorization and
strictly decreases the sum of squares.

Permutations have identical kernels up to relabeling.
A coordinate decrease admits a coordinatewise coupling: pair common
live private slots and common active blocks; an extra deletion in
the larger coordinate cannot reverse integer coordinatewise order.

For a balancing move, pair $r-1$ common live private slots in the
first coordinate and $s$ in the second. Pair the remaining slot in
the second coordinate of $\mathbf x$ with the remaining slot in the
first coordinate of $\mathbf y$. Deleting this exceptional pair
makes the vectors equal, and deleting any common pair preserves
weak majorization. For local arrivals, choose the same block in
both vectors. A deletion from either affected coordinate preserves
the order when both coordinates are positive. If $s=0$, a local
arrival at the second block deletes only from $\mathbf x$, which
also preserves the order. Couple other blocks identically.
Composing these elementary couplings proves order preservation
for arbitrary ordered vectors.

\xhdr{Comparison with an arbitrary policy.}
Uniformize all opportunities at rate
$h\ell+\ell+\lfloor\beta\ell\rfloor$, including null transitions.
At a universal mark, use~\eqref{ih:hinge-deletion}; at a private
or local mark, use the order-preserving coupling above.
If the competing policy rejects a proposed match, its count vector
only increases relative to accepting that match, so the order
continues to hold. The coupling can be chosen conditional on both
complete past histories and therefore permits adaptive randomized
decisions.

Starting from the same vector, largest-block-first has a
remaining-count vector weakly majorized by the competing policy's
at every time. The inequality for $H_0$ compares their total numbers
of unmatched jobs. Thus largest-block-first attains the optimal
expected matching size. The online correspondence gives the same
optimal expected number of completions in exponential scheduling,
including fractional service allocations.
\end{proof}

\subsection{The deterministic phase limit}
\label{app:ih-fluid}

The limiting fractions of block sizes evolve through finitely many
phases. Private and local service move a nonempty block of size $r$
to size $r-1$ at rate $r+1$. Universal service acts on the largest
remaining block size until that level disappears.

Let $\mathsf L$ be the column generator on $\{0,\ldots,h\}$ with
\[
 \mathsf L_{r-1,r}=r+1,\qquad \mathsf L_{r,r}=-(r+1)
 \quad\forall r\in\{1,\ldots,h\},
\]
and all other entries zero. State zero is absorbing.
Write $\mathbf e_r$ for the $r$th coordinate vector.
Starting from $\boldsymbol\pi_\beta(0)=\mathbf e_h$, define
$\boldsymbol\pi_\beta(t)=(\pi_{r,\beta}(t))_{r=0}^h$ as follows.
In a phase whose highest positive coordinate is $r\ge1$,
\begin{equation}
 \frac{d\boldsymbol\pi_\beta(t)}{dt}
 =\mathsf L\boldsymbol\pi_\beta(t)+\beta(\mathbf e_{r-1}-\mathbf e_r),
 \qquad
 \frac{d\pi_{r,\beta}(t)}{dt}=-(r+1)\pi_{r,\beta}(t)-\beta.
 \label{ih:phase-ode}
\end{equation}
The phase ends when its top coordinate reaches zero, and the next
phase uses level $r-1$. Once all mass reaches state zero, it stays
there. There are at most $h$ nonempty phases.

\begin{proof}[Proof of Lemma~\ref{ih:fluid-limit}]
For fixed $h,\beta$, each empirical coordinate has jumps of size at
most $1/\ell$ and total transition rate $O(\ell)$. Its compensated
martingale therefore has predictable quadratic variation
$O(1/\ell)$ on $[0,1]$. Doob's inequality makes these martingale
errors uniformly negligible. While the largest finite block size
is $r$, the drift is the right side of~\eqref{ih:phase-ode}, with
$\beta$ replaced by $\lfloor\beta\ell\rfloor/\ell$. This drift is affine
and Lipschitz, so a stopped Gronwall comparison proves convergence
within the first phase.

It remains to control transitions between phases. The limiting
top coordinate reaches zero with derivative $-\beta<0$.
Convergence before that endpoint excludes a substantially earlier
finite hitting time. Once at most $\varepsilon\ell$ top-level blocks
remain, universal arrivals alone remove them in an additional time
converging to at most $\varepsilon/\beta$. Thus there is no nonvanishing
delay, and the finite phase endpoint converges to its limiting
counterpart.

At the end of a phase with $r\ge2$, the next coordinate has positive
mass: during a positive interval before the endpoint, it receives
flow at least $\beta$ and loses mass at rate $r\pi_{r-1,\beta}$.
The next phase therefore starts with positive top mass.
Induction over at most $h$ phases proves uniform convergence on
$[0,1]$, including any final empty phase. The empirical coordinates
are bounded, so their expectations also converge. This proves
\eqref{ih:online-limit}.
\end{proof}

\subsection{Nonextinction and monotonicity of local exhaustion}
\label{app:ih-loss}

\xhdr{Nonextinction at the two densities.}
We verify the condition used in~\eqref{ih:online-value} for $h=981$.
The expected local waste is at most the expected number of local
arrivals, so $0\le\beta_*-\beta_0\le1$. Dropping
$\pi_{0,\beta_*}(t)\ge0$ from~\eqref{ih:mean-ode} and integrating
gives, for $t\le1$ before any first extinction,
\[
 \mu_{\beta_*}(t)
 \ge h[(1+e^{-1})e^{-t}-e^{-1}]
       -(\beta_*-\beta_0)(1-e^{-t})
 \ge he^{-2}-(1-e^{-1})>0.
\]
Continuity rules out extinction by time one. At density $\beta_0$,
the same bound omits the nonpositive correction term, so this
population also remains nonempty.

\begin{proof}[Proof of Lemma~\ref{ih:monotonicity}]
We couple two finite systems so that adding universal capacity
can only reduce each block's remaining count.
With a fixed priority order for ties, the deletion map $\mathsf D$
from Appendix~\ref{app:ih-lbf} is coordinatewise monotone.
Indeed, suppose $\mathbf x\le\mathbf y$. A violation of
$\mathsf D\mathbf x\le\mathsf D\mathbf y$ would require
$\mathsf D$ to delete coordinate $j$ from $\mathbf y$ and a
different coordinate $i$ from $\mathbf x$, with $x_j=y_j$.
Then
$y_i\ge x_i\ge x_j=y_j=\max_b y_b$, so all these quantities
are equal. Coordinate $i$ has higher priority than $j$ in
$\mathbf x$, forcing the same choice in $\mathbf y$, a contradiction.

For $\beta_2\ge \beta_1>0$, couple the universal arrivals at common rate
$\lfloor \beta_1\ell\rfloor$, with extra arrivals only in the
larger-pool system. At common arrivals, apply $\mathsf D$ in
both systems. For each corresponding pair of blocks, couple
private and local transitions with a common dominating clock and
thinning variable. Equal counts then have equal transitions, and
a single deletion cannot reverse unequal integer counts.
Starting from equal vectors, the larger-pool system remains
coordinatewise smaller. It therefore has at least as many empty
blocks at every time.

Lemma~\ref{ih:fluid-limit} transfers this ordering to
$\pi_{0,\beta_2}(t)\ge\pi_{0,\beta_1}(t)$. Integrating with the
nonnegative weight in~\eqref{ih:discounted-loss} gives
$\iota_{\beta_2}\ge\iota_{\beta_1}$.
\end{proof}

\subsection{The finite certificate}
\label{app:ih-certificate}

\begin{proof}[Proof of Lemma~\ref{ih:certified-margin}]
Set $h=981$ and $\beta=\beta_0=h/e-1$ throughout this proof.
Appendix~\ref{app:ih-loss} excludes extinction before time one.
We evaluate the local-capacity loss and the offline waste through
positive expressions, with explicit bounds on all omitted tails.
Their difference is formed only after both quantities have been
enclosed at full precision.

\xhdr{A positive expression for the local-capacity loss.}
Let $r_\beta(t)$ be the highest occupied level and put
$F_\beta(z,t)=\sum_{r=0}^h\pi_{r,\beta}(t)z^r$.
Within a phase, \eqref{ih:phase-ode} gives
\[
 \frac{\partial F_\beta}{\partial t}
 =(1-z)\frac{\partial F_\beta}{\partial z}
 +\frac{1-z}{z}(F_\beta-\pi_{0,\beta})
 +\beta(1-z)z^{r_\beta(t)-1}.
\]
Along $z(t)=1-e^{t-1}$ for $0\le t<1$, the private-service term
cancels, leaving
\[
 \frac{d}{dt}\bigl(z(t)F_\beta(z(t),t)\bigr)
 =-e^{t-1}\pi_{0,\beta}(t)
   +\beta e^{t-1}(1-e^{t-1})^{r_\beta(t)}.
\]
The product starts at $(1-e^{-1})^{h+1}$ and approaches zero at time one.
Let $0=t_0<t_1<\cdots<t_s=1$ be the complete or truncated phase
endpoints, with top levels $r_1,\ldots,r_s$.
Integrating phase by phase yields
\begin{equation}
 \iota_\beta=(1-e^{-1})^{h+1}
 +\beta\sum_{j=1}^s
 \frac{(1-e^{t_{j-1}-1})^{r_j+1}
       -(1-e^{t_j-1})^{r_j+1}}{r_j+1}.
 \label{ih:positive-loss}
\end{equation}
Every summand is nonnegative.

\xhdr{Phase transitions and certified tails.}
Suppose a phase starts at time $t$ with highest occupied level $r$.
Solving its top-coordinate equation gives the untruncated duration
\begin{equation}
 \Delta=\frac{1}{r+1}\log\!\left(
  1+\frac{(r+1)\pi_{r,\beta}(t)}{\beta}\right).
 \label{ih:phase-duration}
\end{equation}
Let $\mathsf L_r$ be the restriction of $\mathsf L$ to
$\{0,\ldots,r\}$, and identify the current probability vector with
its restriction to these coordinates; all higher coordinates are
zero. For $0\le\tau\le\Delta$, the exact phase transition is
\begin{equation}
 \boldsymbol\pi_\beta(t+\tau)
 =e^{\mathsf L_r\tau}
   \left(\boldsymbol\pi_\beta(t)+\frac{\beta}{r+1}\mathbf e_r\right)
       -\frac{\beta}{r+1}\mathbf e_r.
 \label{ih:phase-transition}
\end{equation}
At the end of a complete phase, set the top coordinate to its known
exact value zero. Every lower coordinate comes from the nonnegative
first term, avoiding cancellation in the propagated probabilities.

Put $\mathsf T_r=\mathsf I+\mathsf L_r/(r+1)$,
$\boldsymbol\xi=\boldsymbol\pi_\beta(t)+(\beta/(r+1))\mathbf e_r$, and
$x=(r+1)\tau$. The matrix $\mathsf T_r$ is nonnegative and
column-stochastic, so
\begin{equation}
 e^{\mathsf L_r\tau}\boldsymbol\xi
 =e^{-x}\sum_{n=0}^{\infty}\frac{x^n}{n!}
                       \mathsf T_r^n\boldsymbol\xi,
 \qquad
 \|\mathsf T_r^n\boldsymbol\xi\|_1=1+\frac{\beta}{r+1}.
 \label{ih:uniformization}
\end{equation}
Truncating at $n=n_{\max}$ leaves each coordinate with a
nonnegative remainder of at most
\begin{equation}
 \left(1+\frac{\beta}{r+1}\right)e^{-x}
 \frac{x^{n_{\max}+1}}{(n_{\max}+1)!}
 \frac{1}{1-x/(n_{\max}+2)},
 \qquad x<n_{\max}+2.
 \label{ih:uniformization-tail}
\end{equation}
Successive omitted Poisson terms have ratio at most
$x/(n_{\max}+2)$, which proves this bound.
Since $\pi_{r,\beta}(t)\le1$, we have
$x\le\log(1+(h+1)/\beta_0)<2$.
Equations~\eqref{ih:phase-duration}--\eqref{ih:uniformization-tail}
therefore provide interval enclosures for every phase endpoint and
every term in~\eqref{ih:positive-loss}.

\xhdr{The offline waste.}
Condition on the number of jobs with no private arrival. The expected
number of unused local arrivals is
\begin{equation}
 \beta_*-\beta_0
 =\sum_{b=0}^h\binom hb e^{-b}(1-e^{-1})^{h-b}
   \E[(\operatorname{Pois}(1)-b)_+].
 \label{ih:offline-waste}
\end{equation}
We evaluate this positive sum directly, rather than subtracting the
two nearly equal densities. The expectation is one when $b=0$;
for $b\ge1$,
\begin{equation}
 \E[(\operatorname{Pois}(1)-b)_+]
 =e^{-1}\sum_{n=0}^{\infty}\frac{n+1}{(b+1+n)!}.
 \label{ih:offline-series}
\end{equation}
Successive summands have ratio $(n+2)/((n+1)(b+n+2))$.
After retaining $n=0,\ldots,80$, the omitted inner sum is at most
$82/((b+82)!(1-2/(b+82)))$; its denominator is positive for $b\ge1$.

\xhdr{Interval enclosures.}
Evaluate the phase recurrences with $n_{\max}=200$, using directed
interval arithmetic with 1536-bit endpoints. Complete a phase only
when the upper endpoint of its candidate endpoint interval is below
one; truncate it at one only when the lower endpoint is at least
one. A comparison whose interval straddles one requires refinement.
Every phase comparison resolves at the stated precision.
Substitute the endpoint intervals in~\eqref{ih:positive-loss}, and
evaluate~\eqref{ih:offline-waste} using~\eqref{ih:offline-series}
with the cutoff and tail bound above. The outward-rounded
enclosures are
\begingroup
\allowdisplaybreaks
\begin{align*}
 \log\iota_{\beta_0}&\in[-409.816,-409.815],\\
 \log((1-e^{-1})(\beta_*-\beta_0))&\in[-409.848,-409.847],\\
 \log\!\left(\frac{\iota_{\beta_0}-(1-e^{-1})(\beta_*-\beta_0)}{h}\right)
   &\in[-420.167,-420.166].
\end{align*}
\endgroup
Every phase update includes~\eqref{ih:uniformization-tail}, and
the offline series includes its geometric tail bound.
The final gap is computed from the full-precision intervals before
rounding the displayed logarithms. Thus both truncation
and rounding errors are included in~\eqref{ih:certified-gap},
whose lower endpoint exceeds $-421$. 

The accompanying program \href{https://drive.google.com/drive/folders/1lTPguQHi6Gzo208wU8UFvhG-cvEC__cU?usp=drive_link}{\color{blue}\texttt{certify\_critical\_phases.cpp}}
implements the interval certificate with block size $981$,
uniformization cutoff $200$, and endpoint precision of $1536$ bits.
\end{proof}

\section{A Coupling Proof of the Offline Poisson--Exponential Identity}
\label{sec:oi}

We prove Theorem~\ref{thm:main-offline-identity} by representing the
scheduling optimum as elapsed time in a stopped Poisson process and
the matching optimum as its arrival count. Optional stopping then
equates their expectations. The elapsed-time representation comes
from a sequential exploration of an optimal allocation. Identifying
the arrival-count distribution is the main combinatorial step: we
first establish a finite matching correspondence, then pass to a
Poisson limit.

\subsection{Capacitated allocations and sequential exploration}
\label{subsec:oi-setup}

Fix a job order $I=[m]$. For a vector $\mathbf a$ and an index set
$A$, write $a(A):=\sum_{i\in A}a_i$. Given nonnegative job bounds
$\mathbf a$ and server capacities $\mathbf b$, define
\begin{equation}
\begin{aligned}
 F_G(\mathbf a,\mathbf b):=\max_{\mathbf y\ge0}\quad
 &\sum_{(i,j)\in E}y_{ij}\\
 \text{subject to}\quad
 &\sum_{j\in J_i}y_{ij}\le a_i &&\forall i\in I,\\
 &\sum_{i\in I_j}y_{ij}\le b_j &&\forall j\in J.
\end{aligned}
\label{eq:oi-value}
\end{equation}
Max-flow/min-cut gives
\begin{equation}
 F_G(\mathbf a,\mathbf b)
 =\min_{A\subseteq I}\{a(I\setminus A)+b(J(A))\}.
 \label{eq:oi-cut}
\end{equation}
Each cut separates the job bounds outside $A$ from the capacities
of servers incident to $A$. In particular, the value is continuous:
\begin{equation}
 |F_G(\mathbf a,\mathbf b)-F_G(\widetilde{\mathbf a},\widetilde{\mathbf b})|
 \le \|\mathbf a-\widetilde{\mathbf a}\|_1
       +\|\mathbf b-\widetilde{\mathbf b}\|_1.
 \label{eq:oi-lipschitz}
\end{equation}

For finite rates $\lam_j\ge0$, let $N_j\sim\operatorname{Pois}(\lam_j)$ and
$Z_i\sim\operatorname{Exp}(1)$, with independent coordinates within
each family. The two offline values are
\begingroup
\allowdisplaybreaks
\begin{align}
 H_G(\mathbf N)&:=F_G(\mathbf1,\mathbf N),
 \label{eq:oi-H}\\
 V_G(\Z)&:=F_G(\Z,\boldsymbol\lambda).
 \label{eq:oi-V}
\end{align}
\endgroup
The first is the maximum matching size when type $j$ has $N_j$
copies; integrality follows from the flow formulation. The second
is the maximum work allocated under demands $\Z$. Writing
$\Lambda:=\sum_{j\in J}\lam_j$, we have
$0\le H_G(\mathbf N)\le m$ and $0\le V_G(\Z)\le\Lambda$.

\xhdr{Sequential allocation with rerouting.}
We process jobs in order, maximizing each job's allocation subject
to preserving the totals assigned earlier. Server assignments may
be rerouted throughout this procedure.

The feasible aggregate allocations with capacities $\mathbf b$
and no job bounds form the region
\begin{equation}
 \mathcal Q_G(\mathbf b)
 =\{\mathbf q\in\mathbb R_+^I:
       q(A)\le b(J(A))\text{ for every }A\subseteq I\}.
 \label{eq:oi-region}
\end{equation}
These are exactly the cut inequalities needed to route every
amount $q_i$ to its job. The region is compact and downward closed.
Given feasible preceding amounts $\mathbf q_{<i}$, the largest
feasible amount for job $i$ is
\begin{equation}
 \mathcal B_i(\mathbf b;\mathbf q_{<i})
 :=\min_{\substack{A\subseteq I\\i\in A}}
    \left\{b(J(A))-\sum_{\substack{r<i\\r\in A}}q_r\right\}.
 \label{eq:oi-threshold}
\end{equation}
This follows by setting all later coordinates to zero in
\eqref{eq:oi-region}. The budget is nonnegative and continuous in
the capacities and preceding amounts.

For deterministic demands $\mathbf d\ge0$, define the sequential
allocation recursively by
\begin{equation}
 \vartheta_i:=\mathcal B_i(\mathbf b;\mathbf q_{<i}),\qquad
 q_i:=\min\{d_i,\vartheta_i\},\qquad i=1,\ldots,m.
 \label{eq:oi-greedy}
\end{equation}
Rerouting is what allows this sequential procedure to attain the
global optimum.

\begin{lemma}[Optimality of sequential allocation]
\label{lem:oi-greedy-optimal}
The vector in~\eqref{eq:oi-greedy} satisfies
$\sum_{i=1}^m q_i=F_G(\mathbf d,\mathbf b)$.
If $\mathbf b$ and $\mathbf d$ are integral, all budgets and
allocations are integral.
\end{lemma}
\begin{proof}
Feasibility follows inductively. If a flow realizing $\mathbf q$
were not maximum under job bounds $\mathbf d$, a residual
augmenting path would increase the total at its final job $i$
while preserving every other job total. Thus, for some
$\varepsilon>0$,
\[
 q_i<d_i,\qquad
 \mathbf q+\varepsilon\mathbf e_i\in\mathcal Q_G(\mathbf b).
\]
The first inequality implies $q_i=\vartheta_i$. By downward closure,
setting all coordinates after $i$ to zero preserves feasibility,
contradicting the definition of $\vartheta_i$. Hence the flow is
maximum. Integrality follows from~\eqref{eq:oi-threshold} and
induction.
\end{proof}

\subsection{The Poisson coupling and optional stopping}
\label{subsec:oi-stopping}

\xhdr{A two-job illustration.}
Consider edges $(1,a),(1,b),(2,b)$, with total capacity
$\Lambda=\lam_a+\lam_b$. Let $\mathcal N$ be a unit-rate Poisson
process with first two interarrival times $E_1,E_2$.
Sequential allocation produces the stopping time
\[
 T=\min\{E_1+E_2,\ E_1+\lam_b,\ \Lambda\},
\]
which has the law of $V_G(\Z)$. For the matching value, put
$N_b=\mathcal N(\lam_b)$ and
$N_a=\mathcal N(\Lambda)-\mathcal N(\lam_b)$.
These are independent Poisson counts with the required means, and
$H_G(\mathbf N)=\min\{2,1+N_b,N_a+N_b\}$.
Both $H_G(\mathbf N)$ and $\mathcal N(T)$ are at least one exactly
when $E_1\le\Lambda$, whereas
\begingroup
\allowdisplaybreaks
\begin{align*}
 H_G(\mathbf N)\ge2
 &\quad\Longleftrightarrow\quad
 E_1\le\lam_b,\quad E_1+E_2\le\Lambda,\\
 \mathcal N(T)\ge2
 &\quad\Longleftrightarrow\quad
 E_2\le\lam_b,\quad E_1+E_2\le\Lambda.
\end{align*}
\endgroup
Exchangeability of $E_1,E_2$ gives
$\mathcal N(T)\overset d=H_G(\mathbf N)$.
The counts can differ on the same path. The general proof must
therefore identify their distributions.

\xhdr{The general exploration.}
For independent unit-exponential demands, let
\begin{equation}
 B_i:=\mathcal B_i(\boldsymbol\lambda;\boldsymbol\Delta_{<i}),\qquad
 \Delta_i:=\min\{Z_i,B_i\},\qquad
 K_G^{\mathrm{exp}}(\Z):=\sum_{i=1}^m\mathbf1\{Z_i\le B_i\}.
 \label{eq:oi-K-cont}
\end{equation}
The variable $\Delta_i$ is the work allocated in phase $i$, and
$K_G^{\mathrm{exp}}$ counts successful phases.
Lemma~\ref{lem:oi-greedy-optimal} gives
$\sum_i\Delta_i=V_G(\Z)$.

We realize these phase data on one unit-rate Poisson process
$\mathcal N(t)$, counting arrivals in $(0,t]$, with its usual
natural filtration. This is an auxiliary offline exploration:
its clock measures total allocated work, and its budgets allow
rerouting of earlier assignments.

Set $\sigma_0=0$. At phase $i$, compute
$B_i=\mathcal B_i(\boldsymbol\lambda;\boldsymbol\Delta_{<i})$
from the preceding amounts and put
\begin{equation}
 \tau_i:=\inf\{t>\sigma_{i-1}:
                    \mathcal N(t)>\mathcal N(\sigma_{i-1})\},\qquad
 \sigma_i:=\min\{\tau_i,\sigma_{i-1}+B_i\},\qquad
 \Delta_i:=\sigma_i-\sigma_{i-1}.
 \label{eq:oi-sigma}
\end{equation}
Phase $i$ succeeds exactly when $\sigma_i=\tau_i$.
A zero-budget phase consumes no time and is unsuccessful.
The strict inequality in the definition of $\tau_i$ prevents
double counting. An arrival at a positive phase deadline is
included; such ties have probability zero.

Each $\sigma_i$ is a stopping time: its budget is known at
$\sigma_{i-1}$, and it stops at the earlier of that deadline
and the next arrival. Feasibility gives
\begin{equation}
 T:=\sigma_m=\sum_i\Delta_i\le\Lambda,\qquad
 \mathcal N(T)=\text{number of successful phases}\le m.
 \label{eq:oi-Tbounds}
\end{equation}
By the strong Markov property, conditional on the history at
$\sigma_{i-1}$, the next wait is a fresh unit exponential.
The phase's elapsed work and success indicator therefore have law
\[
 \bigl(\min\{Z_i,B_i\},\ \mathbf1\{Z_i\le B_i\}\bigr)
\]
for a new independent $Z_i\sim\operatorname{Exp}(1)$.
Induction identifies the joint law of the observed phase data with
\eqref{eq:oi-K-cont}, yielding
\begin{equation}
 T\overset d=V_G(\Z),\qquad
 \mathcal N(T)\overset d=K_G^{\mathrm{exp}}(\Z).
 \label{eq:oi-final-distributions}
\end{equation}
This compares censored phase data; untruncated waits on a common
Poisson path need not be independent after earlier phases stop
at their deadlines.

The remaining step connects successful phases to maximum matching.
The finite correspondence below establishes this for arbitrary
overlapping neighborhoods.

\begin{lemma}[Matching marginal; Section~\ref{subsec:oi-limit}]
\label{lem:oi-matching-marginal}
The successful-phase count satisfies
\begin{equation}
 K_G^{\mathrm{exp}}(\Z)\overset d=H_G(\mathbf N).
 \label{eq:oi-K-H}
\end{equation}
\end{lemma}

\begin{proof}[Proof of Theorem~\ref{thm:main-offline-identity}]
Equation~\eqref{eq:oi-final-distributions} and
Lemma~\ref{lem:oi-matching-marginal} identify the two marginal laws.
Since $\mathcal N(t)-t$ is a martingale and $T\le\Lambda$ is bounded,
Doob's optional stopping theorem gives
\begin{equation}
 \E[H_G(\mathbf N)]=\E[\mathcal N(T)]
 =\E[T]=\E[V_G(\Z)].
 \label{eq:oi-final}
\end{equation}
\end{proof}
\subsection{A finite correspondence between exploration and matching}
\label{subsec:oi-finite}

A binary word can describe either the outcomes inspected by an
exploration or the slots available to a matching. We construct a
one-to-one transformation between these descriptions that preserves
the number of ones and makes the maximum matching size equal the
number of successful phases. Count preservation will then transfer
the common Bernoulli law.

Let $\mathsf B=(I,\mathcal S,E_{\mathsf B})$ be a finite bipartite
graph with ordered jobs $I=[m]$ and unit-capacity slots
$\mathcal S=[n_{\mathrm s}]$. All neighborhoods and allocation
regions in this subsection refer to this graph. Isolated vertices
are allowed. The case $n_{\mathrm s}=0$ is immediate, so assume
$n_{\mathrm s}\ge1$. All orders and auxiliary weights are fixed
before the input is given.

\xhdr{Binary exploration.}
Given $\mathbf w=(w_1,\ldots,w_{n_{\mathrm s}})\in\{0,1\}^{n_{\mathrm s}}$,
process the jobs in order. At phase $i$, compute the integer budget
$\vartheta_i=\mathcal B_i(\mathbf1;\mathbf q_{<i})$ and read the
next bits until a $1$ appears or $\vartheta_i$ bits have been read.
Let $q_i$ be the number read, and put $i$ in $C$ if the phase ends
with a $1$, including a $1$ in position $\vartheta_i$.
A zero-budget phase reads no bits and is unsuccessful.
There are enough bits because
$\sum_{h<i}q_h+\vartheta_i\le n_{\mathrm s}$.

Write $\operatorname{len}(\mathbf w):=\sum_iq_i$,
$K_{\mathsf B}(\mathbf w):=|C|$, and let $\mathbf u$ be the
unconsumed suffix. The data $(\mathbf q,C,\mathbf u)$ determine
the input: its phase-$i$ block is
\begin{equation}
 \begin{cases}
  0^{q_i-1}1,&i\in C,\\
  0^{q_i},&i\notin C.
 \end{cases}
 \label{eq:oi-blocks}
\end{equation}
For $\boldsymbol\xi\in\{0,1\}^{n_{\mathrm s}}$, let
$H_{\mathsf B}(\boldsymbol\xi)$ be the maximum matching size
using slots $\{j:\xi_j=1\}$, and write
$|\boldsymbol\xi|_1:=\sum_j\xi_j$.

\begin{theorem}[A count-preserving matching correspondence]
\label{thm:oi-bijection}
For every ordered finite slot graph $\mathsf B$, there is a
bijection
$\varphi_{\mathsf B}:\{0,1\}^{n_{\mathrm s}}\to\{0,1\}^{n_{\mathrm s}}$
such that, for every input $\mathbf w$,
\begin{equation}
 |\varphi_{\mathsf B}(\mathbf w)|_1=|\mathbf w|_1,\qquad
 H_{\mathsf B}(\varphi_{\mathsf B}(\mathbf w))=K_{\mathsf B}(\mathbf w).
 \label{eq:oi-bijection}
\end{equation}
The map and its inverse are computable in polynomial time in the
finite slot graph.
\end{theorem}

We encode each successful phase by one distinguished slot.
A canonical assignment identifies these slots, and reassignment
prices certify their matching size. The same prices let us recover
the assignment from the output, which is the key to invertibility.

\subsubsection*{Canonical assignments}

Introduce a dummy job $0$ adjacent to every slot; assigning a slot
to $0$ means leaving it unused. An assignment is a map
$f:\mathcal S\to I\cup\{0\}$ with $f(j)\in I_j\cup\{0\}$.
We choose fixed profits that first prioritize job totals in the
exploration order and then distinguish every assignment.

Fix an enumeration
$r:E_{\mathsf B}\to\{0,\ldots,|E_{\mathsf B}|-1\}$ and put
$c_\star:=2^{|E_{\mathsf B}|+1}$. Define
\begin{equation}
 c_{ij}:=c_\star(n_{\mathrm s}+2)^{m-i}+2^{r(i,j)}
 \quad\forall(i,j)\in E_{\mathsf B},\qquad c_{0j}:=0.
 \label{eq:oi-costs}
\end{equation}
The profit of $f$ is $\sum_jc_{f(j),j}$.
Its leading terms compare real-job totals lexicographically,
with job $1$ first: a unit at the first differing coordinate
dominates all lower coordinates because
\[
 n_{\mathrm s}\sum_{h>i}(n_{\mathrm s}+2)^{m-h}
 <(n_{\mathrm s}+2)^{m-i}.
\]
The difference of all perturbation terms is smaller than
$2^{|E_{\mathsf B}|}<c_\star$. Among assignments with the same
totals, distinct sets of powers of two give distinct profits.
Thus every two distinct assignments have different profits.

These profits also make every maximum-profit matching a maximum
matching. Otherwise, an augmenting path preserves all previously
matched jobs and adds one new job. Its leading-term gain is at
least $c_\star$, exceeding any perturbation loss. Matching profits
are distinct because a matching extends uniquely to an assignment
by sending unused slots to $0$.

For the exploration data $(\mathbf q,C,\mathbf u)$, let $f$ be the
unique maximum-profit assignment subject to
\begin{equation}
 |f^{-1}(i)|\le q_i\qquad\forall i\in C.
 \label{eq:oi-caps}
\end{equation}
Unsuccessful jobs and the dummy job are uncapped.

\begin{lemma}[The canonical assignment recovers the phase amounts]
\label{lem:oi-totals}
For every real job $i$, the assignment satisfies $|f^{-1}(i)|=q_i$.
\end{lemma}
\begin{proof}
The vector $\mathbf q$ is feasible and is the lexicographically
greatest feasible vector satisfying~\eqref{eq:oi-caps}.
Indeed, fix the first $i-1$ amounts inductively. If $i\in C$, its
cap is $q_i$. If $i\notin C$, the phase exhausted its budget, so
$q_i=\vartheta_i$ is already the largest feasible amount with the
earlier amounts fixed. By downward closure, allowing positive
amounts at later jobs cannot increase it. The priority terms
therefore force $f$ to realize $\mathbf q$.
\end{proof}

\subsubsection*{Reassignment paths and prices}

For each successful job, we identify the least expensive way to
release one of its slots while respecting the other caps.
The resulting reassignment prices will identify slot owners.

Let $\mathcal T:=\{0\}\cup(I\setminus C)$ be the terminal jobs.
Construct a directed multigraph $\mathsf R_f$ on $\{0\}\cup I$.
For every $i\in C$, every slot $j$ owned by $i$, and every
$h\in(I_j\cup\{0\})\setminus\{i\}$, include the arc
\begin{equation}
 i\longrightarrow h\quad\text{labelled by }j,
 \qquad\text{of length }c_{ij}-c_{hj}.
 \label{eq:oi-arc}
\end{equation}
Terminals have no outgoing arcs, and parallel arcs retain their
slot labels. An arc reassigns its labelled slot from tail to head.
A simple terminal path decreases the starting job's total by one,
preserves intermediate totals, and increases an uncapped terminal's
total by one; a simple cycle preserves all totals. Both
reassignments are feasible under~\eqref{eq:oi-caps}.

\begin{lemma}[Unique positive reassignment distances]
\label{lem:oi-paths}
Every directed cycle of $\mathsf R_f$ and every path from a
successful job to a terminal has positive length. Each $i\in C$
has a unique shortest terminal path, with distance $\varpi_i>0$.
Set $\varpi_h=0$ for $h\in\mathcal T$.
\end{lemma}
\begin{proof}
A simple cycle or terminal path produces a distinct feasible
assignment. Its length is the profit lost, which is positive
because $f$ is the unique optimum. Removing cycles therefore
strictly shortens a walk.
Every successful job owns at least one slot and has a direct arc
to $0$, so a shortest terminal path exists and is simple.
Different labelled simple paths from the same starting job
produce different assignments: some slot is reassigned differently.
Equal path lengths would give those assignments equal profits.
Thus the shortest path is unique and has positive length.
\end{proof}

For each $i\in C$, let $j_i$ label the first arc of its shortest
terminal path. These slots are distinct because $f(j_i)=i$.
Define
\begin{equation}
 \mathcal S_\star:=\{j_i:i\in C\},\qquad
 \mathcal S_0:=f^{-1}(0).
 \label{eq:oi-markers}
\end{equation}
Lemma~\ref{lem:oi-totals} gives
$|\mathcal S_0|=n_{\mathrm s}-\operatorname{len}(\mathbf w)=|\mathbf u|$.
For a slot $j$, the reduced score of an eligible job $h$ is
$c_{hj}-\varpi_h$. Its maximum is
\begin{equation}
 \upsilon_j:=\max_{h\in I_j\cup\{0\}}(c_{hj}-\varpi_h)\ge0,
 \label{eq:oi-scores}
\end{equation}
where nonnegativity follows from the dummy job's score zero.

\begin{lemma}[Unique owners except at distinguished slots]
\label{lem:oi-owner}
The owner $f(j)$ maximizes the reduced score of slot $j$.
The maximizer is unique for $j\notin\mathcal S_\star$.
For $j=j_i$, job $i$ ties with exactly one alternative, the next
vertex on its shortest terminal path. In particular, each
$j\in\mathcal S_0$ has the dummy job as its unique maximizer
and satisfies $\upsilon_j=0$.
\end{lemma}
\begin{proof}
Suppose first that $f(j)=i\in C$. For every alternative eligible
job $h$, the shortest-path inequality gives
\[
 \varpi_i\le c_{ij}-c_{hj}+\varpi_h,
 \qquad\text{equivalently}\qquad
 c_{ij}-\varpi_i\ge c_{hj}-\varpi_h.
\]
If equality holds, append a shortest terminal path from $h$ to
the arc $i\to h$ labelled by $j$; use the empty suffix when
$h\in\mathcal T$. The resulting walk has length $\varpi_i$.
A cycle could be removed to produce a shorter terminal path,
contradicting shortestness. The walk is therefore the unique
shortest path from $i$. Thus an alternative tie occurs exactly
at its first arc, proving the claim for successful owners.

Now suppose $f(j)=h\in\mathcal T$. Moving $j$ to another eligible
terminal $\widetilde h$ is feasible, so uniqueness of $f$ gives
$c_{hj}>c_{\widetilde h,j}$. For an eligible successful job $i$,
reassign $j$ to $i$ and simultaneously perform the shortest
terminal path from $i$. That path cannot use $j$, since its labels
are slots originally owned by successful jobs.
The combined reassignment is distinct and feasible: capped-job
totals are unchanged, and terminal totals may change.
Its profit gain is $c_{ij}-c_{hj}-\varpi_i<0$.
Hence $c_{hj}>c_{ij}-\varpi_i$, proving strict maximality of the
terminal owner. Taking $h=0$ gives the claim for unused slots.
\end{proof}

\subsubsection*{Encoding the successful phases}

Define $\boldsymbol\xi=\varphi_{\mathsf B}(\mathbf w)$ by selecting
every distinguished slot in $\mathcal S_\star$, selecting no other
slot assigned to a real job, and copying $\mathbf u$ to
$\mathcal S_0$ in increasing slot order.
Each successful phase consumed exactly one $1$, and every other
consumed bit was zero. Consequently,
\begin{equation}
 |\boldsymbol\xi|_1=|C|+|\mathbf u|_1=|\mathbf w|_1.
 \label{eq:oi-weight-preserve}
\end{equation}
The selected slots contain the matching
\begin{equation}
 M_*:=\{(i,j_i):i\in C\},
 \label{eq:oi-marker-matching}
\end{equation}
of size $|C|$. The reassignment prices certify that no larger
matching is possible and identify $M_*$ uniquely.

\begin{lemma}[The output identifies the distinguished matching]
\label{lem:oi-output-matching}
The matching $M_*$ is the unique maximum-profit matching on the
slots selected by $\boldsymbol\xi$. In particular,
$H_{\mathsf B}(\boldsymbol\xi)=|C|$.
\end{lemma}
\begin{proof}
For every eligible edge, $\varpi_i+\upsilon_j\ge c_{ij}$, and
both prices are nonnegative. Every matching $M$ on the selected
slots therefore satisfies
\[
 \sum_{(i,j)\in M}c_{ij}
 \le\sum_{i\in I}\varpi_i+\sum_{j:\xi_j=1}\upsilon_j
 =\sum_{i\in C}c_{i,j_i}.
\]
For the equality, every edge of $M_*$ is tight by
Lemma~\ref{lem:oi-owner}, $\varpi_i=0$ outside $C$, and every
selected slot outside $\mathcal S_\star$ belongs to
$\mathcal S_0$, where $\upsilon_j=0$.
Thus $M_*$ attains the upper bound. Distinct matching profits
give uniqueness, and the weights~\eqref{eq:oi-costs} make a
maximum-profit matching maximum in cardinality.
\end{proof}

\subsubsection*{Recovering the input}

Given an output $\boldsymbol\xi$ in the image, compute its unique
maximum-profit matching. Lemma~\ref{lem:oi-output-matching}
recovers $M_*$ and hence $C$, $\mathcal S_\star$, and every
pair $i\leftrightarrow j_i$.

To recover the prices, use the same terminal set $\mathcal T$
and keep only arcs labelled by $j_i$ out of each $i\in C$:
\[
 i\longrightarrow h,\qquad
 h\in(I_{j_i}\cup\{0\})\setminus\{i\},\qquad
 \text{length }c_{i,j_i}-c_{h,j_i}.
\]
This graph is determined by the recovered matching.
It is a subgraph of $\mathsf R_f$, so its shortest terminal
distances cannot decrease. Every original shortest path remains:
its first arc uses $j_i$, and each suffix is the unique shortest
path from its starting vertex. Thus the distances cannot increase
either, and the recovered prices are exactly $\varpi_i$.

Keep each distinguished slot $j_i$ assigned to its matched job
$i$. Assign every other slot, selected or unselected, to its unique
reduced-score maximizer. Lemma~\ref{lem:oi-owner} recovers $f$
exactly. Its job totals recover $\mathbf q$, while reading
$\boldsymbol\xi$ on $\mathcal S_0=f^{-1}(0)$ in increasing order
recovers $\mathbf u$. Concatenating the phase blocks
in~\eqref{eq:oi-blocks} and then $\mathbf u$ recovers $\mathbf w$.

\begin{proof}[Proof of Theorem~\ref{thm:oi-bijection}]
Equation~\eqref{eq:oi-weight-preserve} preserves the number of
ones, and Lemma~\ref{lem:oi-output-matching} identifies the
matching size with the successful-phase count.
The inverse construction recovers every input, so the map is
injective. Its domain and codomain both have size
$2^{n_{\mathrm s}}$; hence it is bijective, and the inverse applies
to every output.

The phase budgets are computable by bipartite flows. The canonical
assignment and the inverse's maximum-profit matching reduce to
minimum-cost flow. Reassignment prices are shortest-path distances
in a graph with no negative cycles. Each weight
in~\eqref{eq:oi-costs} has
$O(|E_{\mathsf B}|+m\log(n_{\mathrm s}+2))$ bits, and path lengths
also have polynomial bit length. These operations give the claimed
polynomial-time forward and inverse maps.
\end{proof}
\subsection{Bernoulli thinning and geometric exploration}
\label{subsec:oi-discrete-law}

The finite correspondence preserves the number of ones in a word.
Under independent Bernoulli bits, words with the same number of ones
have the same probability, so this property transfers the entire law.

Fix $\varepsilon\in(0,1)$ and let
$\mathbf W=(W_1,\ldots,W_{n_{\mathrm s}})$ have independent
$\operatorname{Bernoulli}(\varepsilon)$ coordinates. Then
\[
 \Pr[\mathbf W=\mathbf w]
 =\varepsilon^{|\mathbf w|_1}
       (1-\varepsilon)^{n_{\mathrm s}-|\mathbf w|_1}.
\]
Theorem~\ref{thm:oi-bijection} therefore implies
\begin{equation}
 \varphi_{\mathsf B}(\mathbf W)\overset d=\mathbf W,\qquad
 K_{\mathsf B}(\mathbf W)\overset d=H_{\mathsf B}(\mathbf W).
 \label{eq:oi-Bernoulli-law}
\end{equation}
The retention probability is common to all slots. We will encode
unequal Poisson rates through different numbers of identical slots.

Let $G_1,\ldots,G_m$ be independent geometric variables on
$\{1,2,\ldots\}$, with
$\Pr[G_i=n]=\varepsilon(1-\varepsilon)^{n-1}$ for $n\ge1$.
Run the sequential allocation with these demands, writing $B_i$
for its random budget and $\Delta_i$ for its allocation.
Conditional on a binary exploration's preceding observations,
the unread bits are fresh independent Bernoulli bits. The consumed
length and success indicator in its next phase consequently have law
\[
 \bigl(\min\{G_i,B_i\},\ \mathbf1\{G_i\le B_i\}\bigr).
\]
Induction identifies the joint phase data in the two constructions.
As in the Poisson exploration, this argument compares censored data
without identifying the unobserved tails of successive phases.

Write $K^{\mathrm{geom}}_{\mathsf B,\varepsilon}$ for the successful-phase
count under independent geometric demands. By
Lemma~\ref{lem:oi-greedy-optimal}, the total allocation is
$F_{\mathsf B}(\mathbf G,\mathbf1)$, and hence
\begin{equation}
 K^{\mathrm{geom}}_{\mathsf B,\varepsilon}
       \overset d=H_{\mathsf B}(\mathbf W),\qquad
 \operatorname{len}(\mathbf W)
       \overset d=F_{\mathsf B}(\mathbf G,\mathbf1).
 \label{eq:oi-geometric-law}
\end{equation}

\subsection{Identifying the matching marginal}
\label{subsec:oi-limit}

\begin{proof}[Proof of Lemma~\ref{lem:oi-matching-marginal}]
We approximate each server by many small slots. Bernoulli thinning
approaches Poisson arrivals, and scaled geometric demands approach
unit exponentials. The finite correspondence identifies the two
distributions at every resolution; we pass this equality to the limit.

For an integer $r\ge2$, replace type $j$ by
$n_j^{(r)}:=\lfloor r\lam_j\rfloor$ identical slots, obtaining
$\mathsf B_r$, and retain each slot independently with probability $1/r$.
The retained counts are independent, with
$N_j^{(r)}\sim\operatorname{Bin}(n_j^{(r)},1/r)$.
Set
\[
 \lam_j^{(r)}:=n_j^{(r)}/r,\qquad
 D_i^{(r)}:=G_i^{(r)}/r,\qquad
 G_i^{(r)}\overset{\mathrm{ind}}{\sim}\operatorname{Geom}(1/r).
\]
Grouping identical slots and scaling allocations by $1/r$ gives
sequential allocation on $G$ with capacities
$\boldsymbol\lambda^{(r)}$ and demands $\mathbf D^{(r)}$.
The budgets scale by the same factor, so the successful-phase count
$K^{(r)}$ is unchanged. Equation~\eqref{eq:oi-geometric-law} gives
\begin{equation}
 K^{(r)}\overset d=H_G(\mathbf N^{(r)}).
 \label{eq:oi-approximating-marginals}
\end{equation}

For each type and $s\in[0,1]$,
\[
 \E[s^{N_j^{(r)}}]
 =\left(1+\frac{s-1}{r}\right)^{\lfloor r\lam_j\rfloor}
 \longrightarrow \exp(\lam_j(s-1)).
\]
Thus $\mathbf N^{(r)}\Rightarrow\mathbf N$ with independent
Poisson coordinates. Similarly, for $t\ge0$,
\[
 \Pr[D_i^{(r)}>t]
 =(1-1/r)^{\lfloor rt\rfloor}\longrightarrow e^{-t},
\]
so $\mathbf D^{(r)}\Rightarrow\Z$ with independent unit-exponential
coordinates, while
$\boldsymbol\lambda^{(r)}\to\boldsymbol\lambda$ deterministically.

By~\eqref{eq:oi-threshold} and induction, every budget and allocation
is continuous in the capacities and demands. Success indicators
can be discontinuous only at demand-budget ties. In the limiting
exploration, $B_i$ depends only on $Z_1,\ldots,Z_{i-1}$ and is
independent of the continuous $Z_i$. Hence $\Pr[Z_i=B_i]=0$.
The continuous mapping theorem yields
$K^{(r)}\Rightarrow K_G^{\mathrm{exp}}(\Z)$.
Continuity of the flow value in~\eqref{eq:oi-lipschitz} also gives
$H_G(\mathbf N^{(r)})\Rightarrow H_G(\mathbf N)$.
Taking limits in~\eqref{eq:oi-approximating-marginals}
proves~\eqref{eq:oi-K-H}.
\end{proof}



\newpage
\bibliographystyle{alpha} 
\bibliography{EC_21}

@InProceedings{icalp25,
  author =	{Chierichetti, Flavio and Giacchini, Mirko and Panconesi, Alessandro and Vattani, Andrea},
  title =	{{A New Impossibility Result for Online Bipartite Matching Problems}},
  booktitle =	{52nd International Colloquium on Automata, Languages, and Programming (ICALP 2025)},
  pages =	{58:1--58:20},
  series =	{Leibniz International Proceedings in Informatics (LIPIcs)},
  ISBN =	{978-3-95977-372-0},
  ISSN =	{1868-8969},
  year =	{2025},
  volume =	{334},
  editor =	{Censor-Hillel, Keren and Grandoni, Fabrizio and Ouaknine, Jo\"{e}l and Puppis, Gabriele},
  publisher =	{Schloss Dagstuhl -- Leibniz-Zentrum f{\"u}r Informatik},
  address =	{Dagstuhl, Germany},
  URL =		{https://drops.dagstuhl.de/entities/document/10.4230/LIPIcs.ICALP.2025.58},
  URN =		{urn:nbn:de:0030-drops-234354},
  doi =		{10.4230/LIPIcs.ICALP.2025.58}
}

@article{xu2025online,
  title={Online Matching under {KIID}: Enhanced Competitive Analysis through Ordinary Differential Equation Systems},
  author={Xu, Pan},
  journal={arXiv preprint arXiv:2503.15399},
  year={2025}
}

@article{dfm26,
  title={Optimal Online Stochastic Matching},
  author={Duetting, Paul and Feldman, Michal and Molina, Mathieu},
  journal={arXiv preprint arXiv:2610.19866},
  year={2026}
}

@inproceedings{chen2024stochastic,
  title={Stochastic online correlated selection},
  author={Chen, Ziyun and Huang, Zhiyi and Sun, Enze},
  booktitle={2024 IEEE 65th Annual Symposium on Foundations of Computer Science (FOCS)},
  pages={2275--2294},
  year={2024},
  organization={IEEE}
}

@article{huang2024online,
  title={Online matching: A brief survey},
  author={Huang, Zhiyi and Tang, Zhihao Gavin and Wajc, David},
  journal={ACM SIGecom Exchanges},
  volume={22},
  number={1},
  pages={135--158},
  year={2024},
  publisher={ACM New York, NY, USA}
}

@inproceedings{qiu2023improved,
  title={Improved Competitive Ratio for Edge-Weighted Online Stochastic Matching},
  author={Qiu, Guoliang and Feng, Yilong and Zhou, Shengwei and Wu, Xiaowei},
  booktitle={International Conference on Web and Internet Economics},
  pages={527--544},
  year={2023},
  organization={Springer}
}

@inproceedings{tang2022fractional,
  title={(Fractional) online stochastic matching via fine-grained offline statistics},
  author={Tang, Zhihao Gavin and Wu, Jinzhao and Wu, Hongxun},
  booktitle={Proceedings of the 54th Annual ACM SIGACT Symposium on Theory of Computing},
  pages={77--90},
  year={2022}
}

@inproceedings{yan2024edge,
  title={Edge-weighted Online Stochastic Matching: Beating {$1-1/e$}},
  author={Yan, Shuyi},
  booktitle={Proceedings of the 2024 Annual ACM-SIAM Symposium on Discrete Algorithms (SODA)},
  pages={4631--4640},
  year={2024},
  organization={SIAM},
  doi={10.1137/1.9781611977912.165}
}

@inproceedings{huang2022power,
  title={The power of multiple choices in online stochastic matching},
  author={Huang, Zhiyi and Shu, Xinkai and Yan, Shuyi},
  booktitle={Proceedings of the 54th Annual ACM SIGACT Symposium on Theory of Computing},
  pages={91--103},
  year={2022}
}

@inproceedings{huang2021online,
  title={Online stochastic matching, poisson arrivals, and the natural linear program},
  author={Huang, Zhiyi and Shu, Xinkai},
  booktitle={Proceedings of the 53rd Annual ACM SIGACT Symposium on Theory of Computing},
  pages={682--693},
  year={2021}
}

@article{brubach2020online,
  title={Online stochastic matching: New algorithms and bounds},
  author={Brubach, Brian and Sankararaman, Karthik Abinav and Srinivasan, Aravind and Xu, Pan},
  journal={Algorithmica},
  volume    = {82},
  number    = {10},
  pages     = {2737--2783},
  year={2020},
  publisher={Springer}
}

@incollection{bib:Haeupler,
year={2011},
isbn={978-3-642-25509-0},
booktitle={Internet and Network Economics},
volume={7090},
series={Lecture Notes in Computer Science},

title={Online Stochastic Weighted Matching: Improved Approximation Algorithms},

publisher={Springer Berlin Heidelberg},
author={Haeupler, Bernhard and Mirrokni, Vahab S. and Zadimoghaddam, Morteza},
pages={170-181},
language={English}
}

@inproceedings{bib:Feldman,
	title={Online stochastic matching: Beating 1-1/e},
	author={Feldman, Jon and Mehta, Aranyak and Mirrokni, Vahab and Muthukrishnan, S},
	booktitle={Foundations of Computer Science, 2009. FOCS'09. 50th Annual IEEE Symposium on},
	pages={117--126},
	year={2009},
	organization={IEEE}
}

@article{bib:Jaillet,
	title={Online stochastic matching: New algorithms with better bounds},
	author={Jaillet, Patrick and Lu, Xin},
	journal={Mathematics of Operations Research},
	volume={39},
	number={3},
	pages={624--646},
	year={2014},
	publisher={INFORMS},
	doi={10.1287/moor.2013.0621}
}

@article{bib:Manshadi,
	title={Online stochastic matching: Online actions based on offline statistics},
	author={Manshadi, Vahideh H and Oveis Gharan, Shayan and Saberi, Amin},
	journal={Mathematics of Operations Research},
	volume={37},
	number={4},
	pages={559--573},
	year={2012},
	publisher={INFORMS}
}

@inproceedings{yan2026jaillet,
  author    = {Yan, Shuyi},
  title     = {Edge-Weighted Online Stochastic Matching Under {Jaillet--Lu} {LP}},
  booktitle = {53rd International Colloquium on Automata, Languages, and Programming (ICALP 2026)},
  series    = {Leibniz International Proceedings in Informatics (LIPIcs)},
  volume    = {374},
  pages     = {156:1--156:18},
  year      = {2026},
  publisher = {Schloss Dagstuhl -- Leibniz-Zentrum f{\"u}r Informatik},
  doi       = {10.4230/LIPIcs.ICALP.2026.156},
  url       = {https://drops.dagstuhl.de/entities/document/10.4230/LIPIcs.ICALP.2026.156}
}
\end{document}